\pdfoutput=1
\documentclass[twoside,12pt]{article}
\usepackage[utf8]{inputenc}

\usepackage{blindtext}
\usepackage{float}
\usepackage{multirow}
\usepackage[nohyperref]{jmlr2e}
\usepackage{array,longtable}

\usepackage{centernot}

\usepackage{pifont}

\usepackage{mathtools}

\DeclareRobustCommand{\mb}[1]{\ensuremath{\mathbf{\boldsymbol{#1}}}}

\DeclareMathOperator{\Prob}{\mathbb{P}}

\newtheorem{thm}{Theorem} 

\newtheorem{assumption}[thm]{Assumption}

\renewcommand{\mid}{~\vert~}

\newcommand{\mbx}{\mb{x}}
\newcommand{\mbX}{\mb{X}}

\newcommand{\mbZ}{\mb{Z}}

\newcommand{\mbphi}{\mb{\phi}}

\newcommand{\mbbeta}{\mb{\beta}}

\newcommand{\mbeta}{\mb{\eta}}
\newcommand{\mbmu}{\mb{\mu}}

\newcommand{\s}{\, ; \,}

\usepackage{booktabs,arydshln}
\makeatletter
\def\adl@drawiv#1#2#3{%
        \hskip.5\tabcolsep
        \xleaders#3{#2.5\@tempdimb #1{1}#2.5\@tempdimb}%
                #2\z@ plus1fil minus1fil\relax
        \hskip.5\tabcolsep}
\newcommand{\cdashlinelr}[1]{%
  \noalign{\vskip\aboverulesep
           \global\let\@dashdrawstore\adl@draw
           \global\let\adl@draw\adl@drawiv}
  \cdashline{#1}
  \noalign{\global\let\adl@draw\@dashdrawstore
           \vskip\belowrulesep}}
\makeatother

\newcommand{\E}{\mathbb{E}}

\newcommand{\ignore}[1]{}

\def\Prob{\mathbb{P}}

\makeatletter
\newcommand{\dotfrac}[2]{
\mathchoice
{\ooalign{$\genfrac{}{}{0pt}{0}{#1}{#2}$\cr\leavevmode\cleaders\hb@xt@ .22em{\hss $\displaystyle\cdot$\hss}\hfill\kern\z@\cr}}
{\ooalign{$\genfrac{}{}{0pt}{1}{#1}{#2}$\cr\leavevmode\cleaders\hb@xt@ .22em{\hss $\textstyle\cdot$\hss}\hfill\kern\z@\cr}}
{\ooalign{$\genfrac{}{}{0pt}{2}{#1}{#2}$\cr\leavevmode\cleaders\hb@xt@ .22em{\hss $\scriptstyle\cdot$\hss}\hfill\kern\z@\cr}}
{\ooalign{$\genfrac{}{}{0pt}{3}{#1}{#2}$\cr\leavevmode\cleaders\hb@xt@ .22em{\hss $\scriptscriptstyle\cdot$\hss}\hfill\kern\z@\cr}}
}
\makeatother

\providecommand{\mbpsi}{\mb{\psi}}
\providecommand{\mbB}{\mb{B}}
\providecommand{\mbR}{\mb{R}}
\providecommand{\mbXt}{\tilde{\mb{X}}}
\AtBeginDocument{%
  }
\makeatletter\@preprinttrue\makeatother
\usepackage{titletoc} 
\usepackage{titlesec}
\titleformat{\section}{\normalfont\normalsize\bfseries\raggedright}{\thesection}{1em}{\MakeUppercase}
\titleformat{\subsection}{\normalfont\normalsize\bfseries\raggedright}{\thesubsection}{1em}{}
\titleformat{\subsubsection}{\normalfont\normalsize\raggedright}{\thesubsubsection}{1em}{}
\titleformat{\paragraph}[runin]{\normalfont\normalsize\itshape}{\theparagraph}{1em}{}
\titlespacing*{\section}{0pt}{0.24in}{0.10in}
\titlespacing*{\subsection}{0pt}{0.20in}{0.08in}
\titlespacing*{\subsubsection}{0pt}{0.18in}{0.08in}
\titlespacing*{\paragraph}{0pt}{1.5ex plus 0.5ex minus 0.2ex}{1em}

\usepackage[colorlinks=true,citecolor=red,linkcolor=black,urlcolor=blue]{hyperref}
\makeatletter
\def\FR@labelprefix#1:#2\@nil{#1}
\def\FR@app{app}
\newcommand*{\FR@autoref}[2]{
  \edef\FR@pre{\FR@labelprefix#2:\@nil}%
  \ifx\FR@pre\FR@app
    \ifx\relax#1\relax\hyperref[#2]{Appendix~\ref*{#2}}\else Appendix~\ref*{#2}\fi
  \else
    \FR@origautoref#1{#2}%
  \fi}
\AtBeginDocument{%
  \NewCommandCopy{\FR@origautoref}{\autoref}%
  \RenewDocumentCommand{\autoref}{s m}{%
    \IfBooleanTF{#1}{\FR@autoref*{#2}}{\FR@autoref{}{#2}}}}
\makeatother

\usepackage{setspace}
\usepackage[margin=1in]{geometry}
 
\usepackage{amsmath, amssymb, bm}
\usepackage[super,sort&compress]{natbib}
\setcitestyle{citesep={,}}
\usepackage{graphicx}
\usepackage{booktabs}
\usepackage{algorithm}
\usepackage[noend]{algpseudocode}
\usepackage{amsfonts}
\usepackage{caption}
\usepackage{subcaption}
\usepackage{float}
\usepackage{xcolor}
\usepackage{listings}
\usepackage{rotating}
\usepackage[section]{placeins} 
\usepackage{multirow}
\usepackage{enumitem}
\usepackage{tikz}
\usetikzlibrary{shapes.geometric,arrows.meta,positioning,fit,backgrounds,calc,patterns,decorations.pathreplacing}

\setlist[enumerate,1]{label=\textup{(\roman*)},ref=\textup{(\roman*)}}

\usepackage{lastpage}

\firstpageno{1}

\begin{document}
\newcommand{\papertitle}{Federated R-Learner for Heterogeneous Treatment Effect Estimation on Uncensored and Censored Outcomes}
\newcommand{\paperauthors}{Linying Zhang, Runyan Xin, Yiqiao Jin, Nan Lin}
\begingroup\setlength{\parindent}{0pt}\setlength{\parskip}{6pt}%
{\bfseries \papertitle\par}
\vspace{6pt}
\textbf{Linying~Zhang,~PhD,$^{1,2,*}$ Runyan~Xin,$^{3}$ Yiqiao~Jin,$^{3}$ Nan~Lin,~PhD$^{3,*}$}

\vspace{6pt}
$^{1}$Institute for Informatics, Data Science and Biostatistics, Washington University School of Medicine in St.\ Louis, St.\ Louis, MO, USA

$^{2}$Department of Medicine, Washington University School of Medicine in St.\ Louis, St.\ Louis, MO, USA

$^{3}$Department of Statistics and Data Science, Washington University in St.\ Louis, St.\ Louis, MO, USA

$^{*}$Co-corresponding authors

\vspace{6pt}
\textbf{Corresponding author(s):} Linying Zhang, PhD, Institute for Informatics, Data Science and Biostatistics, Washington University School of Medicine in St.\ Louis, 660 S.\ Euclid Ave., St.\ Louis, MO 63110, USA. Tel: 314-273-9024; Email: linyingz@wustl.edu

Nan Lin, PhD, Department of Statistics and Data Science, Washington University in St.\ Louis, One Brookings Drive, St.\ Louis, MO 63130, USA. Tel: 314-489-8482; Email: nlin@wustl.edu

\vspace{6pt}
\textbf{Word count:} 4{,}349

\par\endgroup

\newpage
\begin{abstract}

\textbf{Objective:} To develop communication-efficient federated algorithms for estimating heterogeneous treatment effects across distributed real-world datasets.

\textbf{Materials and Methods:} We developed the \emph{Federated R-learner (FedR)} for uncensored outcomes and \emph{FedRSurv} for right-censored outcomes. Both methods require one round of communication to estimate the conditional average treatment effect (CATE) and an additional round to estimate its confidence intervals. First, sites fit nuisance models locally and share summary statistics with a
coordinating center, which estimates and broadcasts the network-level CATE parameters. Sites then share score covariance matrices to construct federated sandwich confidence intervals. We compared both methods with their centralized counterparts in simulations and evaluated FedRSurv in two real-world studies using electronic health records from 15 care sites.

\textbf{Results:} In simulations, FedR and FedRSurv were about as accurate as their centralized counterparts, with slightly higher variance from fitting the nuisance models at each site, and their confidence intervals had nominal coverage. Covariate shift modestly widened the gap between the federated and centralized estimators, while poor treatment or censoring overlap did not. Furthermore, FedRSurv was robust to the censoring mechanism, including treatment-dependent informative censoring, and its gap grew only modestly with the censoring rate. In two real-world studies, FedRSurv's patient-level estimates were highly correlated with the centralized estimates (Pearson's $r=0.98$ in both) and recovered the expected protective effect of angiotensin-converting enzyme inhibitors versus thiazides on hypokalemia.

\textbf{Conclusion:} FedR and FedRSurv estimate heterogeneous treatment effects from federated health datasets with two rounds of communication and accuracy close to centralized analyses.

\end{abstract}
\vspace{6pt}
{\leftskip 12pt\rightskip 12pt\small\noindent\textbf{Abstract word count:} 249\par}

\newpage
\section{Introduction}

Electronic health records (EHRs) and other sources of real-world data
(RWD) enable real-world evidence (RWE) generation across large and diverse patient populations. Federated health data networks, such as Observational Health Data Sciences and
Informatics (OHDSI)\citep{hripcsak2015observational} and PCORnet,\citep{fleurence2014launching} bring together data from multiple health
systems to generate evidence on the effectiveness and safety of medical
interventions.

Most RWE studies focus on the average treatment effect (ATE), which may obscure clinically important inter-individual heterogeneity in treatment response. Estimating the conditional average treatment effect (CATE), also known as the heterogeneous treatment effect, allows investigators to identify patient subpopulations that are more likely to benefit from or be harmed by a treatment, thereby improving both the effectiveness and safety of care in personalized medicine.

Recent methodological advances for CATE estimation combine the causal inference framework with flexible machine learning models, including causal forests\citep{athey2019generalized,wager2018estimation} and meta-learners.\citep{kunzel2019metalearners, cui2023estimating, xu2023treatment} The R-learner is a meta-learner; it inherits the flexibility of meta-learners in nuisance model fitting but is more robust to model misspecification.\citep{nie2021quasioracle} Reliable CATE estimation requires larger and more diverse populations than
are typically available in a single real-world database. Federated health data networks can provide access to such populations, but existing CATE methods are generally not designed to accommodate settings where data are distributed across multiple sites.

Methods for RWE generation from federated health data networks have advanced rapidly in recent years.\citep{li2026federated} Many are built on federated learning algorithms such as FedAvg\citep{mcmahan2017communicationefficient} and FedProx,\citep{li2020federated} which rely on iterative model updates (e.g., gradients or model parameters) between a central server and the sites. Such methods have been developed to estimate the ATE,\citep{guo2024collaborative, khellaf2026federated} including for censored outcomes.\citep{ogierduterrail2025fedeca, li2025federatedb, huang2023covariate} For CATE estimation, federated Gaussian-process, kernel, and neural-network learners are similarly trained through repeated exchange of gradients or model parameters.\citep{vo2022bayesian, vo2022adaptive, almodovar2024propensity, yin2026federated, makhija2024federated} However, the infrastructure needed for repeated, synchronized communication is
not yet widely available across health systems, limiting the practical
adoption of these communication-intensive methods.

To reduce the communication burden in federated learning, methods that exchange summary statistics in one or a few rounds have been developed, including doubly robust, multiply robust, efficient and surrogate-likelihood estimators for uncensored outcomes,\citep{xiong2023federated, khellaf2025federated, hu2024collaborative, han2025federated, han2023multiply, han2024privacypreserving, li2026efficient, jordan2019communicationefficient, tong2025disc2ohd} and censored outcomes.\citep{shu2020inverse, schuemie2022combining, liu2026privacyprotected} However, communication-efficient methods for estimating CATE are fewer still. 

We propose the \textit{Federated R-Learner (FedR)}, a
communication-efficient algorithm that estimates a CATE common to all sites. Assuming a common CATE has practical benefits. Only the pooled matrix of sufficient statistics must be invertible, so sites with few patients, few events, or rare covariates still contribute; the CATE model can use a richer basis than any single site could fit; and estimates and confidence intervals draw on the whole network rather than on each site alone, in one closed-form step. FedR extends the R-learner by combining local
cross-fitted nuisance estimation with aggregation of local sufficient
statistics, enabling a closed-form global estimator without sharing patient-level data. Building on asymptotic linearity and influence-function theory, our proposed methods
further support valid pointwise inference for the CATE function through federated
aggregation of site-level score covariance matrices, without sharing individual-level
data or iterative communication. We further extend FedR to
right-censored time-to-event outcomes, which we call \textit{FedRSurv}, by
substituting a censoring-corrected pseudo-outcome with inverse probability of censoring weighting (IPCW). Through extensive simulations and two real-world studies using
EHR data from a 15-hospital health system, this work
provides practical and statistically rigorous algorithms for estimating
CATE across federated health datasets.

\section{Methods}

This section defines the estimands (Section~\ref{sec:notations}) and the conditions that identify them (Section~\ref{sec:identification}), presents FedR (Section~\ref{sec:fedr}) and its extension to right-censored outcomes, FedRSurv (Section~\ref{sec:survival}), and describes the simulation studies (Section~\ref{sec:sim}) and real-world studies (Section~\ref{sec:ehr}) used to evaluate them.

\subsection{Data, estimands, and the common-CATE model}\label{sec:notations}

We consider data distributed across $K$ participating sites, indexed by $k = 1, \ldots, K$. Site $k$ contains $n_k$ independent and identically distributed individuals with data $(\mbX_i^{(k)},\, Y_i^{(k)},\, W_i^{(k)}) \in \mathcal{X}_k \times \mathbb{R} \times \{0,1\}$, $i = 1, \ldots, n_k$, drawn from a site-specific joint distribution $\Prob^{(k)}$, where $\mbX_i^{(k)}$ is a vector of observed covariates, $W_i^{(k)}$ a binary treatment assignment, and $Y_i^{(k)}$ the observed outcome. Let $N=\sum_{k=1}^K n_k$ denote the total number of individuals across sites. Let $m^{(k)}(\mbx)=\mathbb{E}[Y^{(k)}\mid \mbX^{(k)} = \mbx]$ and $e^{(k)}(\mbx)=\Prob(W^{(k)}=1\mid \mbX^{(k)}= \mbx)$ denote the outcome and propensity functions at site $k$, respectively; we refer to them as the \emph{nuisance functions}. \autoref{app:notation} lists all notation.

Let $Y_i^{(k)}(1)$ and $Y_i^{(k)}(0)$ denote the potential outcomes\citep{splawa-neyman1990application, rubin1974estimating} for individual $i$ at site $k$ under treatment and control, respectively. The site-$k$ CATE is
\[
\tau^{(k)}(\mbx) = \mathbb{E}[Y^{(k)}(1) - Y^{(k)}(0)\mid \mbX^{(k)}=\mbx].
\]
For survival outcomes, let $T$ be the event time, $C$ the censoring time, and $T(1)$ and $T(0)$ the potential event times under treatment and control. We observe the follow-up time $U = \min(T,C)$ and the event indicator $\Delta=\mathbf{1}\{T\le C\}$, together with $(\mbX,W)$. For a fixed horizon $s_L$, let $Y=\mathbf{1}\{U \le s_L,\Delta=1\}$ indicate an observed event by $s_L$. Write $S(s \mid \mbx,w)=\Prob(T>s \mid \mbX=\mbx,W=w)$ for the conditional event survival function and $F(s \mid \mbx, w)=1-S(s \mid \mbx, w)$ for the event cumulative incidence, and $G(s\mid \mbx,w)=\Prob(C>s\mid \mbX=\mbx,W=w)$ for the conditional censoring survival function, with cumulative censoring hazard $\Lambda_C(s \mid \mbx,w)$; $G(s ^-)$ denotes the left limit of $G$ at $s$. The site-$k$ CATE is then the difference in cumulative incidence by the horizon $s_L$,
\[
\tau^{(k)}(\mbx) \;=\; \Prob\{T^{(k)}(1)\le s_L \mid \mbX^{(k)}=\mbx\} \;-\; \Prob\{T^{(k)}(0)\le s_L\mid \mbX^{(k)}=\mbx\}.
\]

Our goal is to estimate a global CATE function $\tau(\mbx)$, assumed common to all sites, while the nuisance functions $m^{(k)}$ and $e^{(k)}$ may differ across sites due to heterogeneity in covariate distributions and treatment policies:

\begin{assumption}[Common CATE]\label{ass:common}
$\tau^{(1)}(\mbx) = \cdots = \tau^{(K)}(\mbx) = \tau(\mbx)$ for all $\mbx$.
\end{assumption}

\subsection{Identification}\label{sec:identification}

The site-specific CATE is identified from each site's data under the following local conditions:

\begin{assumption}[Consistency]\label{ass:consist}
   $Y_i^{(k)} = W_i^{(k)}Y_i^{(k)}(1) + (1-W_i^{(k)})Y_i^{(k)}(0), \quad \text{for } k=1,\dots,K.$
\end{assumption}
\begin{assumption}[Local unconfoundedness]\label{ass:unconf}
    $(Y_i^{(k)}(1),Y_i^{(k)}(0)) \perp W_i^{(k)} \mid \mbX_i^{(k)}, \quad \text{for } k=1,\dots,K.$
\end{assumption}

\begin{assumption}[Local positivity of the treatment]\label{ass:overlap} $0 < e^{(k)}(\mbx) < 1, \quad \text{for all } \mbx \in \mathcal{X}_k \text{ and } k=1,\dots,K.$
\end{assumption}
These conditions are standard in pooled analyses;\citep{rosenbaum1983central,hernan2020causal} here we require them to hold within each site. For $w\in\{0,1\}$ and $\mbx\in\mathcal X_k$,
\[
\E[Y^{(k)}(w)\mid\mbX^{(k)}=\mbx]=\E[Y^{(k)}(w)\mid\mbX^{(k)}=\mbx,W^{(k)}=w]=\E[Y^{(k)}\mid\mbX^{(k)}=\mbx,W^{(k)}=w],
\]
where the first equality uses Assumption~\ref{ass:unconf}, the second uses Assumption~\ref{ass:consist}, and Assumption~\ref{ass:overlap} ensures that both conditional expectations are defined. Hence $\tau^{(k)}(\mbx)=\E[Y^{(k)}\mid\mbX^{(k)}=\mbx,W^{(k)}=1]-\E[Y^{(k)}\mid\mbX^{(k)}=\mbx,W^{(k)}=0]$ is identified. For survival outcomes, Assumptions~\ref{ass:consist}--\ref{ass:overlap} are required with the potential event time $T^{(k)}(w)$ in place of the potential outcome $Y^{(k)}(w)$, together with two further local conditions on the censoring mechanism:

\begin{assumption}[Local conditionally independent censoring]\label{ass:cens-indep}
Censoring is independent of the event given the observed covariates and the treatment:
$C_i^{(k)} \perp T_i^{(k)} \mid \mbX_i^{(k)}, W_i^{(k)}, \quad \text{for } k=1,\dots,K.$
\end{assumption}

\begin{assumption}[Local positivity of censoring]\label{ass:cens-pos}
$G^{(k)}(s_L \mid \mbx,w)>0,
\quad \text{for all } \mbx\in\mathcal X_k,\ w\in\{0,1\} \text{ and } k=1,\dots,K.$
\end{assumption}
The same argument with $T$ in place of $Y$ gives $\Prob\{T^{(k)}(w)\le s_L\mid\mbX^{(k)}=\mbx\}=F^{(k)}(s_L\mid\mbx,w)$. Because $T^{(k)}$ is censored, $F^{(k)}$ cannot be estimated directly. Given $T^{(k)}=t\le s_L$ and $(\mbX^{(k)},W^{(k)})=(\mbx,w)$, the event is observed ($C^{(k)}\ge t$) with probability $G^{(k)}(t^-\mid\mbx,w)\ge G^{(k)}(s_L\mid\mbx,w)>0$ by Assumptions~\ref{ass:cens-indep} and~\ref{ass:cens-pos}. Therefore
\begin{align*}
&\E\Big[\frac{Y^{(k)}}{G^{(k)}(U^{(k)-}\mid\mbX^{(k)},W^{(k)})}\,\Big|\,\mbX^{(k)}=\mbx,W^{(k)}=w\Big]\\
&\qquad=\E\Big[\frac{\mathbf 1\{T^{(k)}\le s_L\}\,\mathbf 1\{C^{(k)}\ge T^{(k)}\}}{G^{(k)}(T^{(k)-}\mid\mbx,w)}\,\Big|\,\mbX^{(k)}=\mbx,W^{(k)}=w\Big]
=F^{(k)}(s_L\mid\mbx,w),
\end{align*}
where the first equality uses $U^{(k)}=T^{(k)}$ when $\Delta^{(k)}=1$, and the second conditions on $T^{(k)}$ and uses Assumption~\ref{ass:cens-indep}. Since $G^{(k)}$ is identified from $(U^{(k)},\Delta^{(k)},\mbX^{(k)},W^{(k)})$, $\tau^{(k)}(\mbx)=F^{(k)}(s_L\mid\mbx,1)-F^{(k)}(s_L\mid\mbx,0)$ is identified.

\subsection{Federated R-learner}\label{sec:fedr}

FedR integrates two key components: (1) local, cross-fitted estimation of the nuisance functions at each site, and (2) communication-efficient aggregation of local sufficient statistics into a closed-form global CATE estimator. \autoref{fig:overview}(a) shows the four stages below schematically.

\paragraph{Stage 1: Local nuisance estimation with cross-fitting.}
At each site $k$, we estimate $m^{(k)}$ and $e^{(k)}$ by $Q$-fold cross-fitting, so that each individual's predictions $\hat m^{(k)}(\mbX^{(k)}_i)$ and $\hat e^{(k)}(\mbX^{(k)}_i)$ come from models fitted without the fold containing that individual, and form the outcome and treatment residuals
\[
R^{(k)}_i = Y^{(k)}_i - \hat m^{(k)}\!\left(\mbX^{(k)}_i\right),
\qquad
D^{(k)}_i = W^{(k)}_i - \hat e^{(k)}\!\left(\mbX^{(k)}_i\right).
\]
With the true $m^{(k)}$ and $e^{(k)}$ in place of their estimates, these residuals satisfy $R^{(k)}_i=D^{(k)}_i\tau(\mbX^{(k)}_i)+\xi^{(k)}_i$ with $\mathbb{E}[\xi^{(k)}_i\mid \mbX^{(k)}_i,W^{(k)}_i]=0$, so $\tau$ can be estimated by regressing $R^{(k)}_i$ on $D^{(k)}_i$. Approximating the CATE by a polynomial basis expansion $\tau(\mbx) = \mbphi(\mbx)^\top \mbbeta$, with a fixed $p$-dimensional basis $\mbphi$ shared by all sites, gives the residualized working model
\[
R^{(k)}_i = D^{(k)}_i \, \mbphi\!\left(\mbX^{(k)}_i\right)^\top \mbbeta + \varepsilon^{(k)}_i,
\]
a linear regression of $R^{(k)}_i$ on the transformed covariate $\mbXt^{(k)}_i = D^{(k)}_i\, \mbphi(\mbX^{(k)}_i)\in\mathbb{R}^p$ with error $\varepsilon^{(k)}_i$. Let $\tilde X^{(k)}$ be the $n_k\times p$ matrix with rows $\mbXt^{(k)\top}_i$, and $\mbR^{(k)}$ be the vector of the $n_k$ outcome residuals at site $k$.

\paragraph{Stage 2: Local sufficient statistics.}\label{sec:stage2}
The site-$k$ least-squares objective
\[\ell_k(\mbbeta)=n_k^{-1}\sum_{i=1}^{n_k}\{R^{(k)}_i-\mbXt^{(k)\top}_i\mbbeta\}^2
\]
is quadratic in $\mbbeta$, and its minimizer depends on the data only through two local \emph{sufficient statistics},
\[
A^{(k)}=\frac{1}{n_k}\tilde X^{(k)\top} \tilde X^{(k)},
\qquad
\mbB^{(k)}=\frac{1}{n_k}\tilde X^{(k)\top} \mbR^{(k)}.
\]
Each site transmits $A^{(k)}$ and $\mbB^{(k)}$, together with $n_k$, to the coordinating center (the coordinator).

\paragraph{Stage 3: Closed-form aggregation.}\label{sec:stage3}
The coordinator forms the sample-size weights $w_k=n_k/N$ and the sample-size-weighted global sufficient statistics
\[
A_{\mathrm{fed}}=\sum_{k=1}^K w_k A^{(k)},
\qquad
\mbB_{\mathrm{fed}}=\sum_{k=1}^K w_k \mbB^{(k)},
\]
and solves in closed form for the federated estimate
\[
\hat\mbbeta_{\mathrm{fed}} = A_{\mathrm{fed}}^{-1} \mbB_{\mathrm{fed}}.
\]

\paragraph{Stage 4: Inference for CATE.}\label{sec:stage4-inference}
The coordinator broadcasts $\hat\mbbeta_{\mathrm{fed}}$ back to every site, and the CATE estimate at a query point $\mbx$ is $\hat{\tau}(\mbx)=\mbphi(\mbx)^\top\hat\mbbeta_{\mathrm{fed}}$. To form a sandwich confidence interval for $\tau(\mbx)$, each site computes every individual's score $\mbpsi_i^{(k)}(\hat\mbbeta_{\mathrm{fed}}) = \mbXt_i^{(k)}\{R_i^{(k)} - \mbXt_i^{(k)\top}\hat\mbbeta_{\mathrm{fed}}\}$ and, from these, the empirical score covariance matrix $\Psi^{(k)} = \frac{1}{n_k}\sum_{i=1}^{n_k} \mbpsi_i^{(k)}(\hat\mbbeta_{\mathrm{fed}})\,\mbpsi_i^{(k)}(\hat\mbbeta_{\mathrm{fed}})^\top$; only $\Psi^{(k)}$ is transmitted to the coordinator. The coordinator forms the sample-size-weighted global empirical score covariance matrix $\Psi_{\mathrm{fed}} = \sum_{k=1}^K w_k \Psi^{(k)}$ and the sandwich covariance $\hat{V}_{\mathrm{fed}} = A_{\mathrm{fed}}^{-1}\,\Psi_{\mathrm{fed}}\,A_{\mathrm{fed}}^{-1}$. For confidence level $1-\alpha$, the resulting Wald interval at $\mbx$ is
\begin{equation}\label{eq:wald-ci}
\hat\tau(\mbx) \pm z_{1-\alpha/2}\,\widehat{\mathrm{SE}}\{\hat\tau(\mbx)\},
\qquad
\widehat{\mathrm{SE}}\{\hat\tau(\mbx)\} = \sqrt{\mbphi(\mbx)^\top \hat V_{\mathrm{fed}} \mbphi(\mbx)/N},
\end{equation}
where $z_{1-\alpha/2}$ is the $(1-\alpha/2)$ quantile of the standard normal distribution.

\paragraph{Statistical properties.} The FedR score is Neyman orthogonal: errors in the local nuisance estimates affect $\hat\mbbeta_{\mathrm{fed}}$ only through products of two errors, so it suffices that each site's nuisance estimates converge faster than $n_k^{-1/4}$. Under this condition, a correctly specified basis and standard regularity conditions, $\hat\mbbeta_{\mathrm{fed}}$ is asymptotically normal at the rate $N^{-1/2}$, $\hat V_{\mathrm{fed}}$ consistently estimates its asymptotic covariance, and the interval \eqref{eq:wald-ci} has asymptotic coverage $1-\alpha$ for $\tau(\mbx)$ (\autoref{app:asymptotics}).

\subsection{FedRSurv: federated R-learner for survival outcomes}\label{sec:survival}

Survival outcomes are ubiquitous in comparative effectiveness and safety studies. This section develops FedRSurv by extending FedR to right-censored survival outcomes. The federated structure of FedR is based on the fact that the loss is quadratic in $\mbbeta$ with additive sufficient statistics. Therefore, the federated structure can be preserved by replacing $Y$ with a censoring-corrected pseudo-outcome. FedRSurv follows Stages 1--4 of FedR with Stage 1 modified as described below; Stages 2--4 are unchanged, with the pseudo-outcome in place of $Y$.

\paragraph{Stage 1a: Pseudo-outcome construction.} The pseudo-outcome $Y^*$ must satisfy
\begin{equation}\label{eq:pseudo-mean}
\E[Y^* \mid \mbX, W] \;=\; m(\mbX) + \{W-e(\mbX)\}\,\tau(\mbX),
\end{equation}
where $m(\mbx)=\Prob(T\le s_L\mid \mbX=\mbx)$ is now the event risk by $s_L$ and $e(\mbx)$ is the same propensity function as in Section~\ref{sec:notations}. FedRSurv uses the augmented inverse-probability-of-censoring-weighted (AIPCW) to construct pseudo-outcome\citep{rubin2007doubly}
\begin{equation}\label{eq:aipcw}
Y^*_{\mathrm{AIPCW}} \;=\; \frac{Y}{\hat G(U^-\mid \mbX,W)}
\;+\;\int_0^{U\wedge s_L}
\frac{\hat F(s_L\mid \mbX,W)-\hat F(s\mid \mbX,W)}{\hat S(s \mid \mbX,W)\,\hat G(s^-\mid \mbX,W)}\;
d\hat M_C(s),
\end{equation}
where $\hat S$, $\hat F$, $\hat G$ and $\hat\Lambda_C$ are local estimates, $N_C(s)=\mathbf{1}\{U\le s,\Delta=0\}$ counts an observed censoring by time $s$, and $d\hat M_C(s)=dN_C(s)-\mathbf{1}\{U\ge s\}\,d\hat\Lambda_C(s\mid \mbX,W)$. The first term of \eqref{eq:aipcw} is an IPCW term and the second is a censoring-martingale augmentation term.

\paragraph{Stage 1b: Local nuisance estimation with nested cross-fitting.} Unlike an observed outcome, the pseudo-outcome is itself a model prediction, so it too must be cross-fitted; FedRSurv therefore adds an inner layer of cross-fitting within that of Stage~1. \autoref{fig:overview}(b) shows FedRSurv's nested cross-fitting. Briefly, at each site, each of the $Q$ outer folds serves in turn as the validation fold and is excluded from all nuisance-model training. The event, censoring, and propensity models are fitted on the outer training complement (the other $Q-1$ folds), within which inner $L$-fold cross-fitting generates the pseudo-outcomes used to fit $\hat m^{(k)}$. All nuisance predictions are then evaluated on the validation fold, so validation observations do not enter nuisance training, and the residuals $R^{(k)}_i=Y^*_{\mathrm{AIPCW},i}-\hat m^{(k)}(\mbX^{(k)}_i)$ and $D^{(k)}_i=W^{(k)}_i-\hat e^{(k)}(\mbX^{(k)}_i)$ enter Stage~2 as in FedR. Algorithm~\ref{alg:fedrsurv} in \autoref{app:algorithms} lists each step.

\paragraph{Statistical properties.} The IPCW term alone satisfies \eqref{eq:pseudo-mean} when $\hat G$ is correctly specified, but its score is orthogonal (insensitive to first-order nuisance error) in $m$ and $e$ only, not in $G$. The augmentation restores orthogonality in $G$ and is additionally doubly robust, that is, \eqref{eq:pseudo-mean} holds if either the censoring function $\hat G$ or the event function $\hat S$ is correctly specified. With these properties, the asymptotic results for FedR extend to FedRSurv under analogous rate conditions on the event and censoring estimates. See detailed proofs in \autoref{app:asymptotics}.

\subsection{Simulation study}\label{sec:sim}

We compare these federated algorithms with their centralized counterparts: the centralized R-learner (CenR) and its survival variant, CenRSurv. Both centralized methods use the same training procedures as their federated counterparts but are trained on pooled data. The goal is to measure the cost of federation: because each pair uses the same models, any difference between them reflects fitting the nuisance models locally rather than on pooled data.

\subsubsection{Simulation study for FedR}
\paragraph{Data generating process.} We simulated $K=6$ sites with $n_k=1000$ datapoints and $d=5$ covariates per site. We simulate four scenarios to assess model performance under covariate shift and varying degree of treatment positivity: S1 (no covariate shift, good overlap), S2 (no covariate shift, poor overlap), S3 (covariate shift, good overlap), and S4 (covariate shift, poor overlap). \autoref{app:sim-spec-cont} gives the full specification. All sites share the propensity score and outcome model
\[
e(\mbx)=\sigma\{\kappa(0.5x_1+0.2x_2)\},\qquad
Y = m(\mbX) + \{W-e(\mbX)\}\tau(\mbX) + \xi,\quad \xi\sim N(0,1),
\]
with $\kappa=0.70$ for good treatment overlap and $\kappa=3.50$ for poor overlap,
\[
m(\mbx) = 0.6x_1-0.5x_2+0.4x_3-0.3x_4+0.2x_5,\qquad
\tau(\mbx) = x_1x_2 + 2(x_3-0.5)^2 + x_4 + 0.5x_5.
\]
This CATE combines an interaction ($x_1x_2$), a non-monotone term ($x_3$) and linear terms ($x_4$, $x_5$), so the simulation checks that FedR recovers effect modification of each form. Because $x_1$ and $x_2$ also drive treatment, the effect is most extreme where overlap is poorest, and under covariate shift each site observes only part of the range of the CATE.

\paragraph{Model training.}
We parameterize the CATE using a second-order polynomial basis with interaction terms, $\tau(\mbx) = \mbphi(\mbx)^\top \mbbeta$. The nuisance function $m(\mbx)$ is estimated by ordinary least squares and $e(\mbx)$ by logistic regression. We use $Q=5$-fold cross-fitting to estimate both nuisance functions. Propensity scores are truncated to $[0.01,0.99]$ for stabilization. A ridge term $\gamma$ is added to the Stage~3 for numerical stability: $\hat{\mbbeta}_{\mathrm{fed}} = \left( A_{\mathrm{fed}} + \gamma I \right)^{-1} \mbB_{\mathrm{fed}}$, where $\gamma=10^{-8}$ for the continuous outcome and $\gamma=10^{-6}\cdot\mathrm{mean}(\mathrm{diag}\,A_{\mathrm{fed}})$ for the censored outcome, both small enough that their effect on the estimates is negligible. The same training procedure is used in CenR but solved on the pooled data.

\subsubsection{Simulation study for FedRSurv}\label{sec:sim-survival}

\paragraph{Data generating process.} We use the same four scenarios to evaluate FedRSurv, adding right censoring as follows. The control-arm risk by horizon $s_L=1$ is
\[
F(1\mid\mbx,0) = \sigma(-0.40+0.30x_1+0.20x_3-0.15x_5),
\]
and the treated-arm risk is $F(1\mid\mbx,1)=F(1\mid\mbx,0)+\tau_{\mathrm{surv}}(\mbx)$ with
\[
\tau_{\mathrm{surv}}(\mbx) = 0.045\,x_1x_2 + 0.020(x_3-0.5)^2+0.040x_4+0.025x_5,
\]
inside the span of the working polynomial basis; treatment assignment and the scenarios (S1--S4) are unchanged (\autoref{app:sim-spec-surv} gives the full generative mechanism).

Each scenario is crossed with three censoring mechanisms: uninformative, informative (loading on $x_3,x_4$, the covariates driving $\tau_{\mathrm{surv}}$), and arm-dependent informative (informative censoring plus treatment-dependent dropout). Each censoring mechanism is tested at three censoring rates ($5\%$, $25\%$, $50\%$), each calibrated separately per mechanism so that any difference between estimators at a given censoring rate reflects informativeness rather than data loss (\autoref{app:sim-spec-surv}). 

\paragraph{Model training.} We fit FedRSurv with $Y^*_{\mathrm{AIPCW}}$ of \eqref{eq:aipcw}, both centralized and federated: CenRSurv fits $\hat S$, $\hat G$ and $\hat e$ on the pooled training data, and FedRSurv fits all three within each site. $\hat S$ and $\hat G$ are cross-fitted Cox proportional-hazards models within arm, and the outcome regression $\hat m$ is fitted by ordinary least squares to AIPCW pseudo-outcomes generated by the nested cross-fitting, with $Q=5$ outer and $L=5$ inner folds (\autoref{fig:overview}(b)). We implement two stabilizers for small local samples: a floor on $\hat G$ and a Kaplan--Meier fallback for Cox fits with fewer than $10$ events per covariate, both of which are described in \autoref{app:sim-spec-surv}. The censoring and propensity models are correctly specified for this design; the event-time distribution does not satisfy proportional hazards, so the Cox event model is a working model. Because the pseudo-outcome is doubly robust\citep{rubin2007doubly} and the censoring and propensity models are correctly specified in the simulation, the estimator remains consistent, but the product-rate conditions of \autoref{thm:fedrsurv-inference} do not hold for the misspecified event model, so the reported coverage is an empirical assessment rather than a check of that theorem.

\subsubsection{Evaluation}\label{sec:sim-eval}
Data are regenerated independently for every Monte Carlo replication, with $500$ replications for each simulation.
Within each replication, the data at each site are randomly split into training and test sets ($80/20$), and the 20\% test sets are pooled across sites for method evaluation. For each method, we compare the estimated and true CATE on the pooled test set using the root mean squared error (RMSE)
\[
\mathrm{RMSE}
=
\sqrt{\frac{1}{n_{\mathrm{test}}}
\sum_{i=1}^{n_{\mathrm{test}}}
\left\{\hat\tau(\mbX_i)-\tau(\mbX_i)\right\}^2},
\]
computed both across all test samples and stratified by decile of the true CATE $\tau(\mbX_i)$ within each replication, then averaged across replications (\autoref{fig:sim_main}(a) and \autoref{fig:sim_surv_main}(a), where the whole-test-set value is the dashed line), so estimation error is evaluated across the full range of the CATE rather than only on average.

We similarly evaluate the pointwise sandwich confidence interval by decile of the true CATE within each replication, averaging each decile's confidence interval coverage and length across replications and reporting Monte Carlo uncertainty ($\pm1.96$ Monte Carlo standard errors) as error bars in Figures~\ref{fig:sim_main} and~\ref{fig:sim_surv_main}.

\subsection{Real-world studies with EHR data}\label{sec:ehr}

We evaluated FedRSurv in two real-world studies based on the Large-scale Evidence Generation and Evaluation across a Network of Databases (LEGEND) study designs,\citep{suchard2019comprehensive} executed against the Washington University EHR database, which includes patient records from 15 hospitals within the BJC HealthCare system spreading across Missouri and southern Illinois. Although these records are centralized within the health system, we treat each care site as a separate node in a federated data network, enabling direct comparison of federated and centralized algorithms. The two studies are as follows. 

\paragraph{Study 1: antihypertensive therapies for hypokalemia.} New-user, active-comparator, intent-to-treat cohort of patients with hypertension (HTN) initiating angiotensin-converting enzyme inhibitors (ACEi, the target, $W=1$) versus thiazide/thiazide-like diuretics (THZ, the comparator, $W=0$) as true monotherapy, across 15 sites ($n=111{,}180$). We analyzed hypokalemia, a pharmacologically established adverse effect of thiazides that serves as a positive control since the direction of the contrast is known in advance.

\paragraph{Study 2: antihypertensive therapies for AMI.} We evaluated the same treatments as in Study 1, with acute myocardial infarction (AMI) as the effectiveness outcome. Unlike hypokalemia, this outcome has no established expected direction of association.

\paragraph{Outcome definition, censoring, and covariates.} All outcomes were analyzed as time-to-event outcomes over a 365-day follow-up period. Individuals were censored at the end of observation or at 365 days, whichever occurred first. Covariates were ascertained during the 365 days before treatment initiation and included demographic, condition, drug, procedure, measurement, and observation domains, as well as four comorbidity indices. We retained all continuous covariates (age and the four indices) and all binary covariates with prevalence of at least 5\%, yielding $1{,}614$ covariates. Each site can retain their own covariates that pass the 5\% threshold in fitting the nuisance functions, though the 5\% covariates in our studies were determined on the pooled data and are shared across all sites. Full details of the cohort definitions, outcome definitions, and covariate-selection procedures are provided in \autoref{app:rw-design}.

\paragraph{Model training and evaluation.} The nuisance functions are estimated from all retained covariates by random forests: a random forest classifier for the propensity score, random survival forests fitted within each arm for the event and censoring survival functions, and a random forest regressor for the outcome regression. The working CATE basis $\mbphi$ is built by including all conditions rolled up to three-character ICD-10-CM categories, recorded smoking and alcohol use, the continuous covariates and their squares, and demographics. The basis has $p=78$ terms (\autoref{app:rw-design}). The Stage~3 ridge penalty is fixed at $\gamma=10^{-6}\cdot\mathrm{mean}(\mathrm{diag}\,A_{\mathrm{fed}})$, as in the censored-outcome simulation. 

To evaluate how closely the federated method tracks the centralized method, we report (1) patient-level CATE agreement between CenRSurv and FedRSurv using Pearson correlation and fitted slope and (2) the distribution of the estimated CATE across subgroups defined by its strongest covariate drivers in CATE. \autoref{app:rw-design} gives the remaining implementation details.

\section{Results}
\subsection{Simulation results}

\begin{figure}[htbp]
\centering
\includegraphics[width=\linewidth]{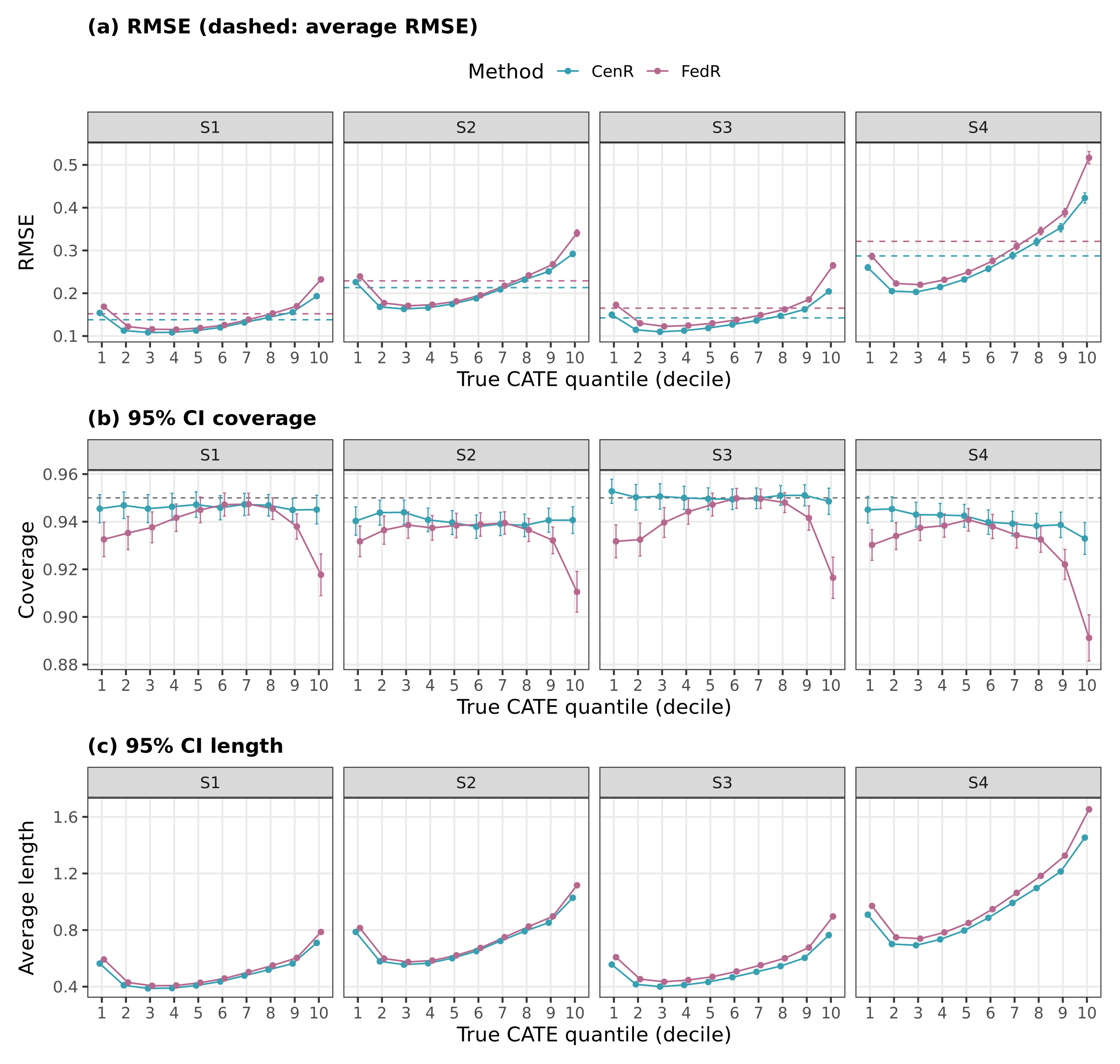}
\caption{FedR versus CenR in the continuous-outcome simulation, by decile of the true CATE in scenarios S1 (no covariate shift, good overlap), S2 (no shift, poor overlap), S3 (shift, good overlap) and S4 (shift, poor overlap). (a)~CATE RMSE (dashed: whole test set). (b)~Coverage of pointwise 95\% sandwich confidence intervals (dashed: nominal level). (c)~Average interval length. Means with 95\% Monte Carlo intervals over 500 replications.}
\label{fig:sim_main}
\end{figure}

\paragraph{Accuracy, variance and coverage.} Across all four simulation scenarios, FedR produced CATE estimates close to those from CenR (\autoref{fig:sim_main}(a)), with RMSEs of 0.152 versus 0.138 in S1 (no covariate shift, good overlap), 0.229 versus 0.213 in S2 (no shift, poor overlap), 0.165 versus 0.142 in S3 (covariate shift, good overlap), and 0.321 versus 0.287 in S4 (covariate shift, poor overlap). Thus, FedR’s RMSE was 1.07--1.16 times CenR’s across scenarios. FedR intervals were modestly wider than CenR intervals, by 5\%--11\% across scenarios, reflecting the extra variability of nuisance models fitted at each site. Pointwise 95\% CI coverage was close to nominal for both estimators (\autoref{fig:sim_main}(b)): averaged across CATE deciles, coverage ranged from 0.941 to 0.950 for CenR and from 0.930 to 0.940 for FedR. The lowest coverage occurred in the highest CATE decile of S4 (0.933 for CenR and 0.891 for FedR).

For censored outcomes, FedRSurv closely tracked CenRSurv under both informative and arm-dependent informative censoring (\autoref{fig:sim_surv_main}). For example, under informative censoring with 25\% censoring rate, CenRSurv’s RMSE ranged from 0.073 in S1 to 0.159 in S4, whereas FedRSurv’s RMSE ranged from 0.076 to 0.162, corresponding to FedRSurv/CenRSurv RMSE ratios of 1.02--1.04 across scenarios. Pointwise 95\% CI coverage ranged from 0.938 to 0.948 for both methods, with no CATE decile below 0.931; FedRSurv intervals were 2\%--3\% wider.

\paragraph{Covariate shift and overlap.} Covariate shift modestly widened the gap between FedR and CenR: the RMSE ratio rose from 1.10 to 1.16 under good overlap (S1 to S3) and from 1.07 to 1.12 under poor overlap (S2 to S4), and the interval-length ratio from 1.06 to 1.11 and from 1.05 to 1.08 (\autoref{tab:sim_fed_vs_cen}). Poor treatment overlap increased RMSE for both methods, particularly in S4, but did not widen the overall gap; FedR’s relative error was greatest in the extreme deciles of the true CATE, where limited overlap was most consequential. 

For FedRSurv, neither covariate shift nor poor treatment overlap widened the gap at 5\% or 25\% censoring: the RMSE ratio varied by at most 0.03 across S1--S4 at each censoring rate and censoring mechanism. At 50\% censoring, the RMSE ratio rose only when covariate shift and poor overlap occurred together (1.13--1.14 in S4, versus 1.08--1.11 in S1--S3). Censoring overlap (Assumption~\ref{ass:cens-pos}) held in practice at 5\% and 25\% censoring (no patient had a probability below 0.05 of remaining uncensored). At 50\% censoring under arm-dependent informative censoring, however, 9\%--22\% of treated patients had a true probability of remaining uncensored below 0.05 (\autoref{fig:cens_positivity_50}); even there, the RMSE ratio was no larger than under informative censoring (1.08 versus 1.11 in S3, and 1.13 versus 1.14 in S4). Pointwise 95\% CI coverage ranged from 0.936 to 0.950 for both methods across all censoring rates and mechanisms (\autoref{tab:sim_fed_vs_cen}).

\subsection{Real-world study results}\label{sec:rw-results}

\begin{figure}[htbp]
\centering
\includegraphics[width=\linewidth]{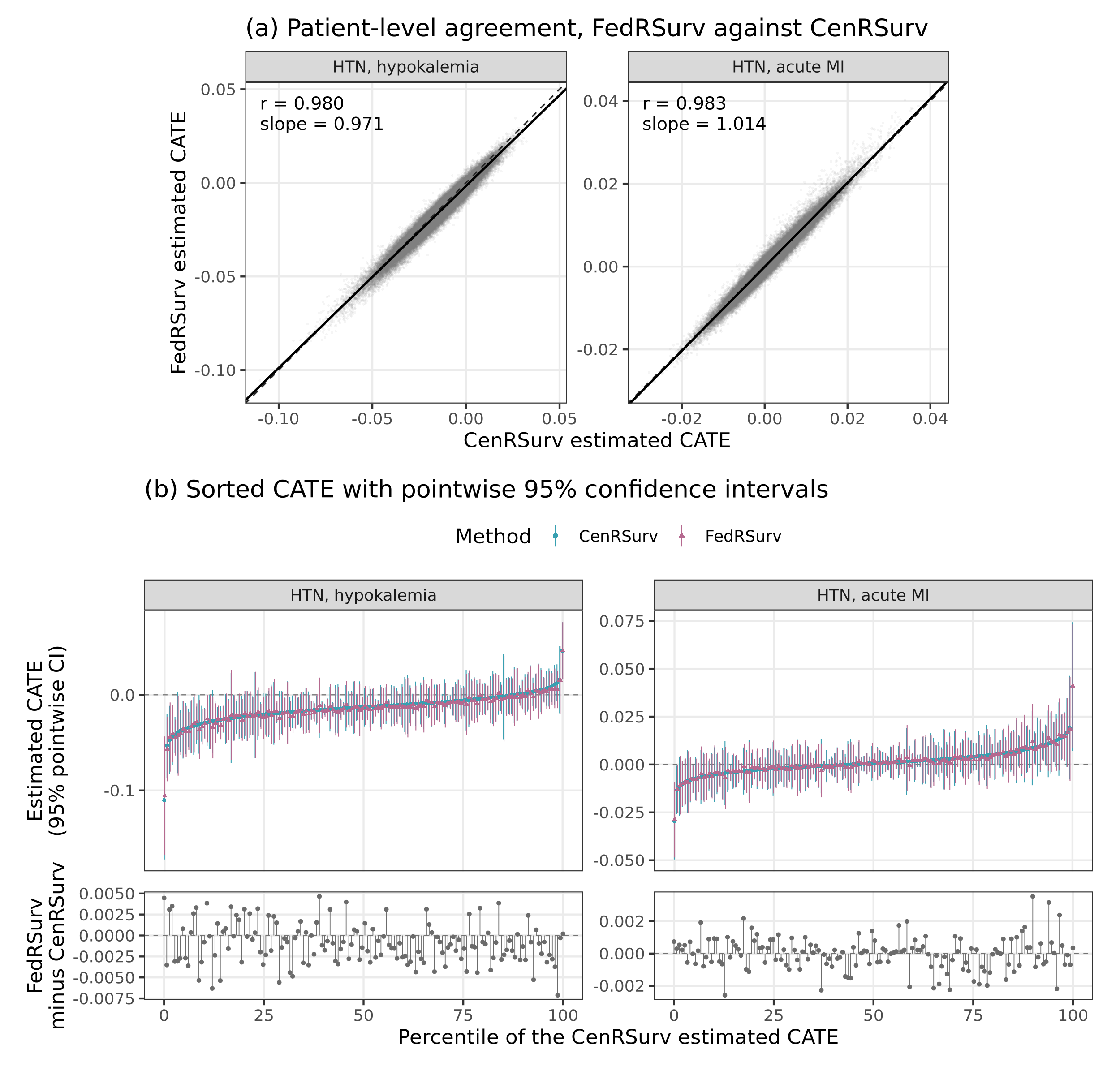}
\caption{FedRSurv versus CenRSurv CATE estimates in the two real-world studies. (a)~Patient-level estimates, with the identity line (dashed) and the least-squares fit (solid); $r$, Pearson correlation. (b)~Estimates with pointwise 95\% sandwich confidence intervals for $150$ patients per study, spaced evenly in the CenRSurv ranking (top), and the FedRSurv$-$CenRSurv difference (bottom).}
\label{fig:sorted_cate}
\end{figure}

\paragraph{Agreement between FedRSurv and CenRSurv.} Patient-level estimates from FedRSurv agree closely with CenRSurv in both real-world studies (\autoref{fig:sorted_cate}(a)): the Pearson correlation is $r=0.980$ with a fitted slope of $0.971$ for Study 1 and $r=0.983$ with slope $1.014$ for Study 2.

\autoref{fig:sorted_cate}(b) shows the patient-level estimates with pointwise 95\% CIs.
Study 1 (HTN hypokalemia) is a positive control: because thiazides lower serum potassium, patients initiating ACEi were expected to have a lower risk of hypokalemia than those initiating THZ,\citep{alderman2012clinical} that is, a negative CATE. Both methods recover this effect: the ATE is $-0.0137$ (95\% CI $-0.0159$ to $-0.0114$) for CenRSurv and $-0.0150$ ($-0.0172$ to $-0.0127$) for FedRSurv, and the median CATE is $-0.0128$ [IQR $-0.0203$, $-0.0058$] for CenRSurv and $-0.0140$ [$-0.0215$, $-0.0072$] for FedRSurv. The pointwise interval lies entirely below zero for $33\%$ (CenRSurv) and $36\%$ (FedRSurv) of patients and entirely above zero for fewer than $1\%$. For Study 2 (HTN AMI), the ATE is $+0.0012$ ($+0.00005$ to $+0.0023$) for CenRSurv and $+0.0011$ ($+0.00001$ to $+0.0022$) for FedRSurv, and the median CATE is $+0.0006$ [$-0.0021$, $+0.0040$] and $+0.0006$ [$-0.0023$, $+0.0040$]. The two treatments thus have similar average effects, and the pointwise interval excludes zero for $6\%$ (CenRSurv) and $7\%$ (FedRSurv) of patients, close to the $5\%$ expected by chance.

\paragraph{Drivers of effect heterogeneity.} \autoref{fig:drivers} shows the estimated CATE against age, the Charlson index, and across the three binary covariates with the largest contrast in estimated CATE between patients who carry them and those who do not. In Study 1, the protective effect of ACEi is between $-0.015$ and $-0.014$ from age $30$ to $79$, weakens to $-0.009$ at $80$ or older, and strengthens with comorbidity, from $-0.011$ at a Charlson index of $0$ to $-0.030$ at $8$ or higher (CenRSurv). The strongest binary drivers are abdominal pain ($-0.026$ versus $-0.013$), micronutrient deficiency and gastroesophageal reflux disease without esophagitis. Women also have a larger protective effect than men ($-0.016$ versus $-0.011$), in line with a large antihypertensive trial in which hypokalemia, mostly in the thiazide-like diuretic arm, was more common among women.\citep{alderman2012clinical} In Study 2 (HTN AMI), the CATE rises with age, from about zero below age $50$ to a small harm of ACEi at $70$ or older (about $+0.003$), and is larger among patients with a recorded cardiac arrhythmia ($+0.009$ versus $+0.001$), heart disease or spondylosis.

\section{Discussion}\label{sec:discussion}

We developed two methods for estimating treatment effect heterogeneity from federated health data networks: FedR, for uncensored outcomes, and FedRSurv, for right-censored outcomes. Both methods achieve federated estimation by aggregating two site-level summary statistics in a single round of communication and pointwise inference from a federated sandwich variance through a second round of communication. Both methods tracked their centralized counterparts closely in simulations, even when treatment positivity or censoring positivity was poorly satisfied. In two real-world studies, FedRSurv agreed closely with its centralized counterpart at the patient level and reached nearly the same population-level conclusions. The  proposed
methods enable quantifying treatment benefits and harms
across patients using a larger and more diverse population than a single
institution may provide. Such evidence could help inform
clinical guidelines and regulatory policies that account for differences across patients, and ultimately, lead to more personalized care.

The methods were designed for the operational realities of federated health
data networks, where it is a person rather than a machine at each site that executes a shared analytical pipeline locally and then shares the results.
FedR and FedRSurv
require two rounds of communication for estimation and inference, substantially reduce the communication burden and allow the work to be carried out asynchronously. Many federated CATE learners instead require repeated,
synchronized exchanges of gradients or model parameters during training,
which may be difficult to coordinate across health systems.\citep{vo2022bayesian,makhija2024federated} While our methods make exchange of analytical results across sites more practical, implementation still
requires coordination of study protocols, data standardization, phenotype definitions, and review of shared results.

Other communication-efficient methods for CATE estimation differ in how they represent and combine
treatment effect heterogeneity. Some fit CATE models separately at
each site and then combine them through weighted averaging.\citep{tan2022treebased,zhang2026minimax,li2026distributed} Our approaches instead estimate
a common network-level CATE, which allows sites to contribute even when they
cannot fit the CATE model independently and permits estimation to draw on the combined network population. Others estimate treatment effect heterogeneity indirectly through
low-dimensional heterogeneity parameters, individualized treatment rules, or a linear CATE function.\citep{zhao2026new,danieli2022preserving,kawamata2026estimation}

FedRSurv extends the approach to time-to-event outcomes, which are common in
longitudinal EHR studies and often subject to censoring. Moodie et al.\citep{moodie2022privacypreserving} also studied treatment effect heterogeneity
for censored outcomes using distributed regression. In contrast, FedRSurv is doubly robust to censoring and allows flexible machine learning
nuisance models while permitting $N^{-1/2}$ convergence of the CATE
estimator due to its Neyman orthogonality.
Other federated methods for time-to-event outcomes estimate population-level
hazard ratios\citep{ogierduterrail2025fedeca,li2025federatedb,huang2023covariate,shu2020inverse,schuemie2022combining}
or treatment-specific survival curves in a target population rather than estimating CATE directly.\citep{liu2026privacyprotected}

\paragraph{Limitations.} This work has several limitations. First, to check agreement between the federated and centralized estimates, we used care sites of one health system whose records are already centralized. Health data networks that span health systems add heterogeneity in data capture and patient population, which this evaluation did not test. Second, the methods assume shared covariate availability across sites, while in practice not all sites have the same covariates because of differences in EHR systems and institutional coding practices.  Third, local nuisance estimation degrades at small sites and the federation cost grows as sites have fewer events (Appendices~\ref{app:sim-extra} and~\ref{app:rw-results}). Finally, no patient-level data leave a site, but the shared matrices carry no formal privacy guarantee and could disclose information about individual patients when a site is small relative to the number of basis terms. Adding differential privacy or secure aggregation to the shared statistics would give formal privacy guarantees, at a cost in accuracy that remains to be quantified.\citep{ogierduterrail2025fedeca} 

\section{Conclusions}

FedR and FedRSurv estimate a CATE common to all sites from summary statistics shared without iterative communication. Small sites can contribute, and closed-form sandwich confidence intervals are available. In simulations and in two studies across 15 care sites, the federated estimates closely matched those from pooled data. The methods are more applicable to federated health data networks, in which each site runs a common analysis package and returns aggregate results.

\section*{Data Availability}
The simulation data can be regenerated with the open-source code. The EHR data used in this study contain protected health information and are not publicly available. Aggregated data to support the findings of this study can be made available upon a reasonable request from the corresponding authors.

\section*{Code Availability}
Code will be made publicly available at \url{https://github.com/causailab/federated_r_learner}.

\section*{Acknowledgments}
This work was supported by internal funding from the Washington University Transdisciplinary Institute in Applied Data Sciences (TRIADS) Seed Grant Program (PJ000030883) and the Washington University Here and Next Research Grant (PJ000030799). L.Z. was also supported by the NIH/National Institute of Diabetes and Digestive and Kidney Diseases (NIDDK) grant P30DK092950. N.L. was also supported by the National Science Foundation grant DMS-2418979 and the NIH/National Center for Advancing Translational Sciences (NCATS) grant UL1TR002345. The funders had no role in study design, data collection and analysis, decision to publish or preparation of the manuscript.

The authors used Claude Opus 5.5 (Anthropic) to write, debug, and document R code for the simulation studies and revise the manuscript. The authors designed the study and the methods, directed each task, reviewed and revised all AI-generated text and code, checked reported results against the analysis output, and take full responsibility for the content of the manuscript.

\section*{Author contributions}
\noindent Linying Zhang: Conceptualization, Methodology, Software, Formal analysis, Data curation, Resources, Funding acquisition, Project administration, Writing -- original draft, Writing -- review \& editing\\
Runyan Xin: Methodology, Software, Formal analysis, Investigation, Visualization,  Writing -- original draft\\
Yiqiao Jin: Methodology, Software, Formal analysis, Investigation, Visualization, Writing -- original draft, Writing -- review \& editing\\
Nan Lin: Conceptualization, Methodology, Supervision, Funding acquisition, Writing -- original draft, Writing -- review \& editing

\section*{Competing interests}
The authors declare no competing interests.

\bibliographystyle{bmj_vancouver}
\bibliography{references}

\clearpage
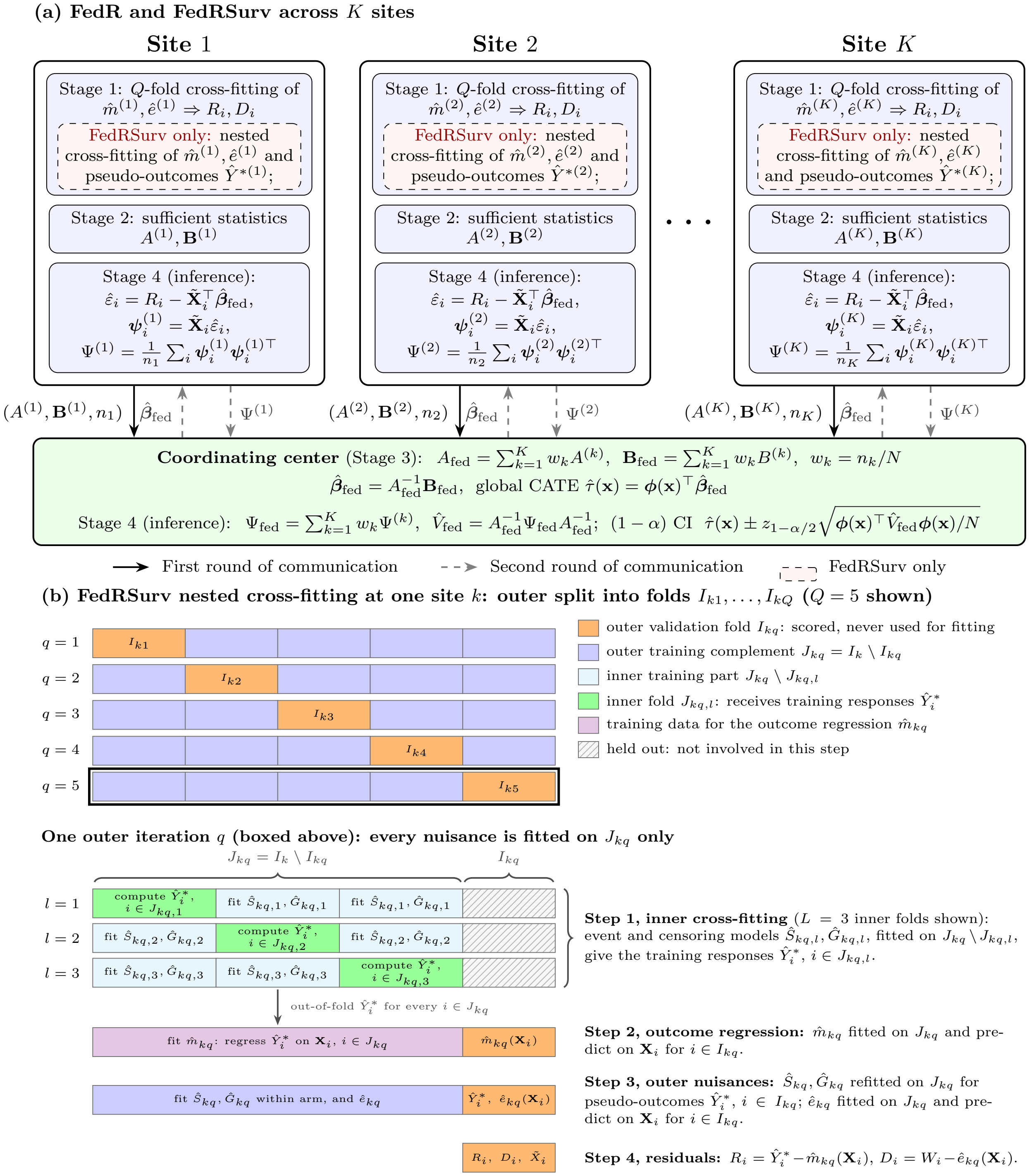
\begin{figure}[htbp]
\centering
\resizebox{\linewidth}{!}{%
\begin{tikzpicture}[
  font=\small,
  site/.style={draw, rounded corners, thick, align=flush center},
  stagehd/.style={text width=4.1cm, align=flush center, font=\scriptsize, inner sep=1.5pt},
  stage/.style={draw, rounded corners, fill=blue!6, text width=4.1cm, minimum height=0.6cm, align=flush center, font=\scriptsize, inner sep=3pt},
  stage0/.style={draw, dashed, rounded corners, fill=red!4, text width=3.85cm, align=flush center, font=\scriptsize, inner sep=2.5pt},
  coord/.style={draw, rounded corners, thick, fill=green!8, align=flush center, font=\scriptsize},
  arr/.style={-{Stealth[length=2.2mm]}, thick},
  dashedarr/.style={-{Stealth[length=2.2mm]}, thick, dashed, gray},
]
\def\ovsite#1#2#3{%
  \begin{scope}[shift={(#1,0)}]
  \node[stagehd, anchor=north] (h#3) at (0,0) {Stage 1: $Q$-fold cross-fitting of $\hat m^{(#2)},\hat e^{(#2)}$ $\Rightarrow R_i,D_i$};
  \node[stage0, below=0.03cm of h#3] (z#3) {\textcolor{red!55!black}{FedRSurv only:} nested cross-fitting of  $\hat m^{(#2)},\hat e^{(#2)}$ and pseudo-outcomes $\hat Y^{*(#2)}$;};
  \begin{scope}[on background layer]
    \node[draw, rounded corners, fill=blue!6, fit=(h#3)(z#3), inner sep=2.5pt] (st#3) {};
  \end{scope}
  \node[stage, below=0.15cm of st#3] (s#3) {Stage 2: sufficient statistics $A^{(#2)},\mbB^{(#2)}$};
  \node[stage, below=0.15cm of s#3] (v#3) {Stage 4 (inference): $\hat\varepsilon_i=R_i-\mbXt_i^\top\hat\mbbeta_{\mathrm{fed}}$, \ $\mbpsi_i^{(#2)}=\mbXt_i\hat\varepsilon_i$, \ $\Psi^{(#2)}=\frac{1}{n_{#2}}\sum_i\mbpsi_i^{(#2)}\mbpsi_i^{(#2)\top}$};
  \end{scope}
  \node[site, fit=(st#3)(s#3)(v#3), inner sep=0.2cm, label={[font=\bfseries\small]above:Site $#2$}] (site#3) {};}
\ovsite{0}{1}{1}
\ovsite{5.4}{2}{2}
\ovsite{11.6}{K}{K}
\node[font=\LARGE] at ($(site2.east)!0.5!(siteK.west)$) {$\cdots$};
\node[anchor=south west, inner sep=0pt, font=\fontsize{9}{11}\selectfont\bfseries] at ($(site1.north west)+(0,0.62)$) {(a) FedR and FedRSurv across $K$ sites};

\path let \p1=(site1.west), \p2=(siteK.east) in
  node[coord, minimum width=\x2-\x1, inner sep=4pt, anchor=north] (coord) at ($(site1.south)!0.5!(siteK.south)+(0,-0.85)$) {%
  \textbf{Coordinating center} (Stage 3): \ $A_{\mathrm{fed}}=\sum_{k=1}^K w_kA^{(k)}$, \ $\mbB_{\mathrm{fed}}=\sum_{k=1}^K w_kB^{(k)}$, \ $w_k=n_k/N$\\[2pt]
  $\hat\mbbeta_{\mathrm{fed}}=A_{\mathrm{fed}}^{-1}\mbB_{\mathrm{fed}}$, \ global CATE $\hat\tau(\mbx)=\mbphi(\mbx)^\top\hat\mbbeta_{\mathrm{fed}}$\\[3pt]
  Stage 4 (inference): \ $\Psi_{\mathrm{fed}}=\sum_{k=1}^K w_k\Psi^{(k)}$, \ $\hat V_{\mathrm{fed}}=A_{\mathrm{fed}}^{-1}\Psi_{\mathrm{fed}}A_{\mathrm{fed}}^{-1}$; \ $(1-\alpha)$ CI \ $\hat\tau(\mbx)\pm z_{1-\alpha/2}\sqrt{\mbphi(\mbx)^\top\hat V_{\mathrm{fed}}\mbphi(\mbx)/N}$};

\foreach \s in {1,2,K}{
  \coordinate (up\s) at ($(site\s.south)+(-0.75,0)$);
  \coordinate (dn\s) at ($(site\s.south)+(0.05,0)$);
  \coordinate (cv\s) at ($(site\s.south)+(0.85,0)$);
  \draw[arr] (up\s) -- node[left=1pt, font=\scriptsize] {$(A^{(\s)},\mbB^{(\s)},n_{\s})$} (up\s |- coord.north);
  \draw[dashedarr] (dn\s |- coord.north) -- node[left=0pt, font=\scriptsize, text=black!75] {$\hat\mbbeta_{\mathrm{fed}}$} (dn\s);
  \draw[dashedarr] (cv\s) -- node[right=0pt, font=\scriptsize, text=black!75] {$\Psi^{(\s)}$} (cv\s |- coord.north);
}

\node[below=0.22cm of coord, align=left, font=\scriptsize, inner sep=0pt] {%
  \tikz[baseline=-0.6ex]\draw[arr] (0,0) -- (0.6,0); \ First round of communication \qquad
  \tikz[baseline=-0.6ex]\draw[dashedarr] (0,0) -- (0.6,0); \ Second round of communication\qquad
  \tikz[baseline=-0.6ex]\node[draw, dashed, rounded corners=1pt, fill=red!4, minimum width=0.6cm, minimum height=0.22cm] {}; \ FedRSurv only};
\end{tikzpicture}}

\vspace{2pt}
\resizebox{\linewidth}{!}{
\colorlet{ncOutTrain}{blue!20}
\colorlet{ncOutVal}{orange!55}
\colorlet{ncInFit}{cyan!8}
\colorlet{ncInScore}{green!40}
\colorlet{ncMFit}{violet!22}
\begin{tikzpicture}[
  x=1cm, y=1cm, font=\fontsize{7}{8.5}\selectfont,
  note/.style={align=left, text width=7.5cm, anchor=west, inner sep=0pt, font=\fontsize{7}{8.5}\selectfont},
  ttl/.style={anchor=west, inner sep=0pt, font=\fontsize{9}{11}\selectfont\bfseries},
  sttl/.style={anchor=west, inner sep=0pt, font=\fontsize{8}{10}\selectfont\bfseries},
  brc/.style={decorate, decoration={brace, amplitude=4pt}, thick, black!70},
  flow/.style={-{Stealth[length=1.8mm]}, thick, black!70},
]
\def\cw{1.6}
\def\rh{0.5}
\def\nccell#1#2#3#4#5{%
  \draw[draw=black!55, fill=#4] (#1,#3) rectangle (#2,{#3-\rh});
  \node[font=\fontsize{5}{6}\selectfont, align=center, inner sep=0pt] at ({(#1+#2)/2},{#3-\rh/2}) {#5};}
\def\nchatch#1#2#3{%
  \fill[gray!6] (#1,#3) rectangle (#2,{#3-\rh});
  \fill[pattern=north east lines, pattern color=gray!55] (#1,#3) rectangle (#2,{#3-\rh});
  \draw[black!55] (#1,#3) rectangle (#2,{#3-\rh});}

\node[ttl] at (-0.9,0.55) {(b) FedRSurv nested cross-fitting at one site $k$: outer split into folds $I_{k1},\dots,I_{kQ}$ ($Q=5$ shown)};
\foreach \q in {1,...,5}{
  \pgfmathsetmacro{\yt}{-(\q-1)*0.62}
  \node[anchor=east] at (-0.08,{\yt-\rh/2}) {$q=\q$};
  \foreach \c in {1,...,5}{
    \pgfmathsetmacro{\xa}{(\c-1)*\cw}
    \pgfmathsetmacro{\xb}{\c*\cw}
    \ifnum\c=\q \nccell{\xa}{\xb}{\yt}{ncOutVal}{$I_{k\q}$}\else\nccell{\xa}{\xb}{\yt}{ncOutTrain}{}\fi
  }
}
\draw[very thick] (-0.06,-2.42) rectangle (8.06,-3.04);

\def\nclegend#1#2#3{%
  \draw[black!55, fill=#2] (8.4,{#1}) rectangle (8.75,{#1-0.28});
  \node[anchor=west, inner sep=0pt] at (8.88,{#1-0.14}) {#3};}
\nclegend{0.15}{ncOutVal}{outer validation fold $I_{kq}$: scored, never used for fitting}
\nclegend{-0.27}{ncOutTrain}{outer training complement $J_{kq}=I_k\setminus I_{kq}$}
\nclegend{-0.69}{ncInFit}{inner training part $J_{kq}\setminus J_{kq,l}$}
\nclegend{-1.11}{ncInScore}{inner fold $J_{kq,l}$: receives training responses $\hat Y^*_i$}
\nclegend{-1.53}{ncMFit}{training data for the outcome regression $\hat m_{kq}$}
\fill[gray!6] (8.4,-1.95) rectangle (8.75,-2.23);
\fill[pattern=north east lines, pattern color=gray!55] (8.4,-1.95) rectangle (8.75,-2.23);
\draw[black!55] (8.4,-1.95) rectangle (8.75,-2.23);
\node[anchor=west, inner sep=0pt] at (8.88,-2.09) {held out: not involved in this step};

\node[sttl] at (-0.9,-3.62) {One outer iteration $q$ (boxed above): every nuisance is fitted on $J_{kq}$ only};
\draw[brc] (0.03,-4.38) -- (6.37,-4.38) node[midway, above=4pt, font=\fontsize{7}{8.5}\selectfont] {$J_{kq}=I_k\setminus I_{kq}$};
\draw[brc] (6.43,-4.38) -- (7.97,-4.38) node[midway, above=4pt, font=\fontsize{7}{8.5}\selectfont] {$I_{kq}$};

\pgfmathsetmacro{\iw}{4*\cw/3}
\foreach \l in {1,2,3}{
  \pgfmathsetmacro{\yt}{-4.5-(\l-1)*0.6}
  \node[anchor=east] at (-0.08,{\yt-\rh/2}) {$l=\l$};
  \foreach \f in {1,2,3}{
    \pgfmathsetmacro{\xa}{(\f-1)*\iw}
    \pgfmathsetmacro{\xb}{\f*\iw}
    \ifnum\f=\l \nccell{\xa}{\xb}{\yt}{ncInScore}{compute $\hat Y^*_i$,\\ $i\in J_{kq,\l}$}\else\nccell{\xa}{\xb}{\yt}{ncInFit}{fit $\hat S_{kq,\l},\hat G_{kq,\l}$}\fi
  }
  \nchatch{6.4}{8}{\yt}
}
\draw[brc] (8.15,-4.5) -- (8.15,-6.2);
\node[note] at (8.5,-5.35) {\textbf{Step 1, inner cross-fitting} ($L=3$ inner folds shown): event and censoring models $\hat S_{kq,l},\hat G_{kq,l}$, fitted on $J_{kq}\setminus J_{kq,l}$, give the training responses $\hat Y^*_i$, $i\in J_{kq,l}$.};

\draw[flow] (3.2,-6.24) -- (3.2,-6.86) node[midway, right=2pt, font=\fontsize{5}{6}\selectfont] {out-of-fold $\hat Y^*_i$ for every $i\in J_{kq}$};

\nccell{0}{6.4}{-6.9}{ncMFit}{fit $\hat m_{kq}$: regress $\hat Y^*_i$ on $\mbX_i$, $i\in J_{kq}$}
\nccell{6.4}{8}{-6.9}{ncOutVal}{$\hat m_{kq}(\mbX_i)$}
\node[note] at (8.5,-7.15) {\textbf{Step 2, outcome regression:} $\hat m_{kq}$ fitted on $J_{kq}$ and predict on $\mbX_i$ for $i \in I_{kq}$.};

\nccell{0}{6.4}{-7.9}{ncOutTrain}{fit $\hat S_{kq},\hat G_{kq}$ within arm, and $\hat e_{kq}$}
\nccell{6.4}{8}{-7.9}{ncOutVal}{$\hat Y^*_i,\ \hat e_{kq}(\mbX_i)$}
\node[note] at (8.5,-8.15) {\textbf{Step 3, outer nuisances:} $\hat S_{kq},\hat G_{kq}$ refitted on $J_{kq}$ for pseudo-outcomes $\hat Y^*_i$, $i\in I_{kq}$; $\hat e_{kq}$ fitted on $J_{kq}$ and predict on $\mbX_i$ for $i \in I_{kq}$.};

\nccell{6.4}{8}{-8.9}{ncOutVal}{$R_i,\ D_i,\ \tilde X_i$}
\node[note] at (8.5,-9.15) {\textbf{Step 4, residuals:} $R_i=\hat Y^*_i-\hat m_{kq}(\mbX_i)$, $D_i=W_i-\hat e_{kq}(\mbX_i)$.};

\end{tikzpicture}}
\caption{Overview of FedR and FedRSurv. (a)~Each site sends its sufficient statistics $(A^{(k)},\mbB^{(k)},n_k)$ once, and the coordinating center solves for $\hat\mbbeta_{\mathrm{fed}}$ in closed form; no patient-level data leave a site. Confidence intervals take one more round (Stage~4, gray dashed), in which each site returns its score covariance $\Psi^{(k)}$. The red dashed box applies to FedRSurv only. (b)~FedRSurv's nested cross-fitting at one site ($Q=5$ outer and $L=3$ inner folds shown; the analyses use $Q=L=5$).}
\label{fig:overview}
\end{figure}
\clearpage
\clearpage
\begin{figure}[htbp]
\centering
\includegraphics[width=0.95\linewidth]{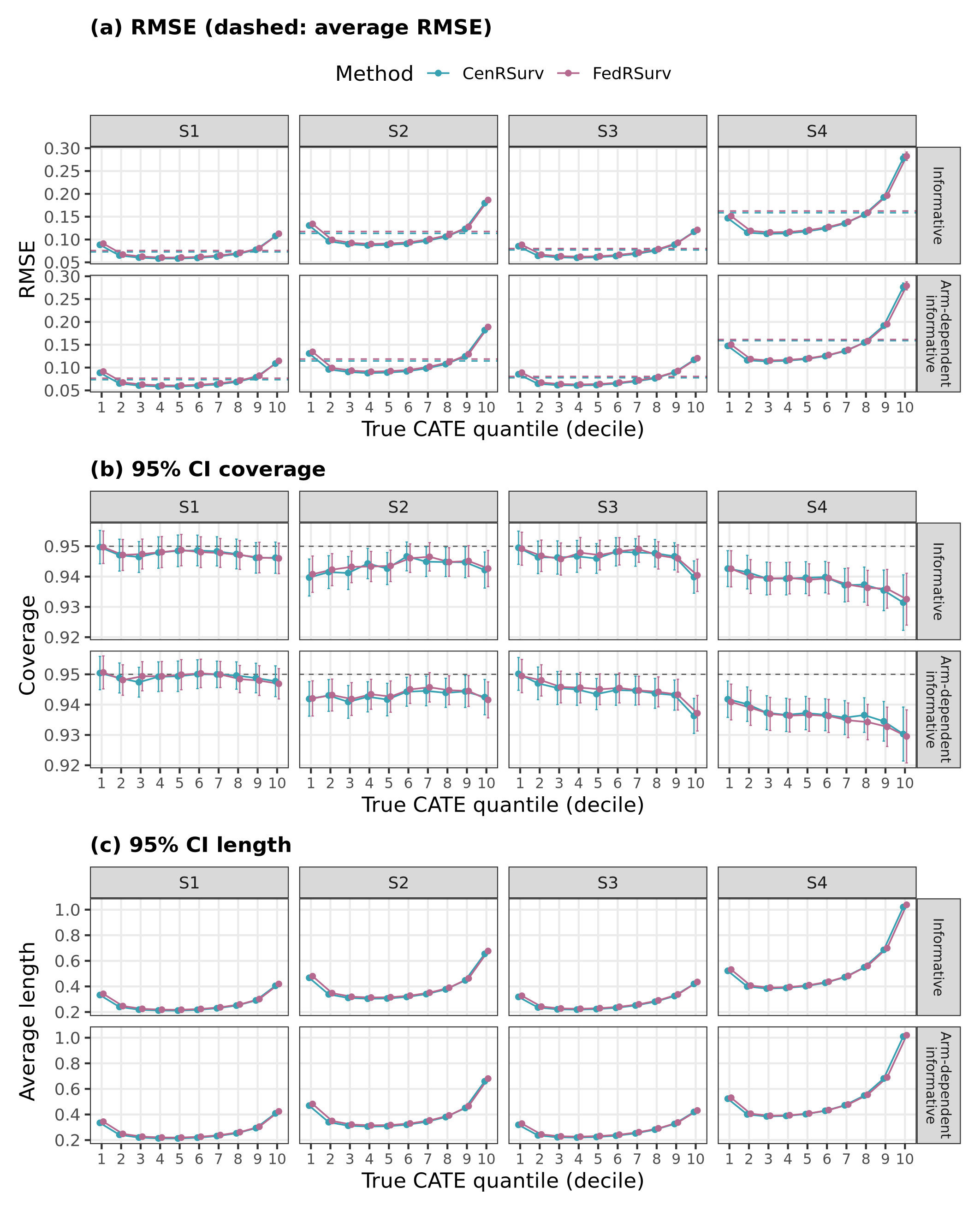}
\caption{FedRSurv versus CenRSurv in the censored-outcome simulation at $25\%$ censoring, by decile of the true CATE in scenarios S1--S4, under informative (top row of each part) and arm-dependent informative censoring (bottom row). (a)~CATE RMSE (dashed: whole test set). (b)~Coverage of pointwise 95\% sandwich confidence intervals (dashed: nominal level). (c)~Average interval length. Means with 95\% Monte Carlo intervals over 500 replications.}
\label{fig:sim_surv_main}
\end{figure}
\clearpage
\clearpage
\begin{figure}[htbp]
\centering
\includegraphics[width=\linewidth]{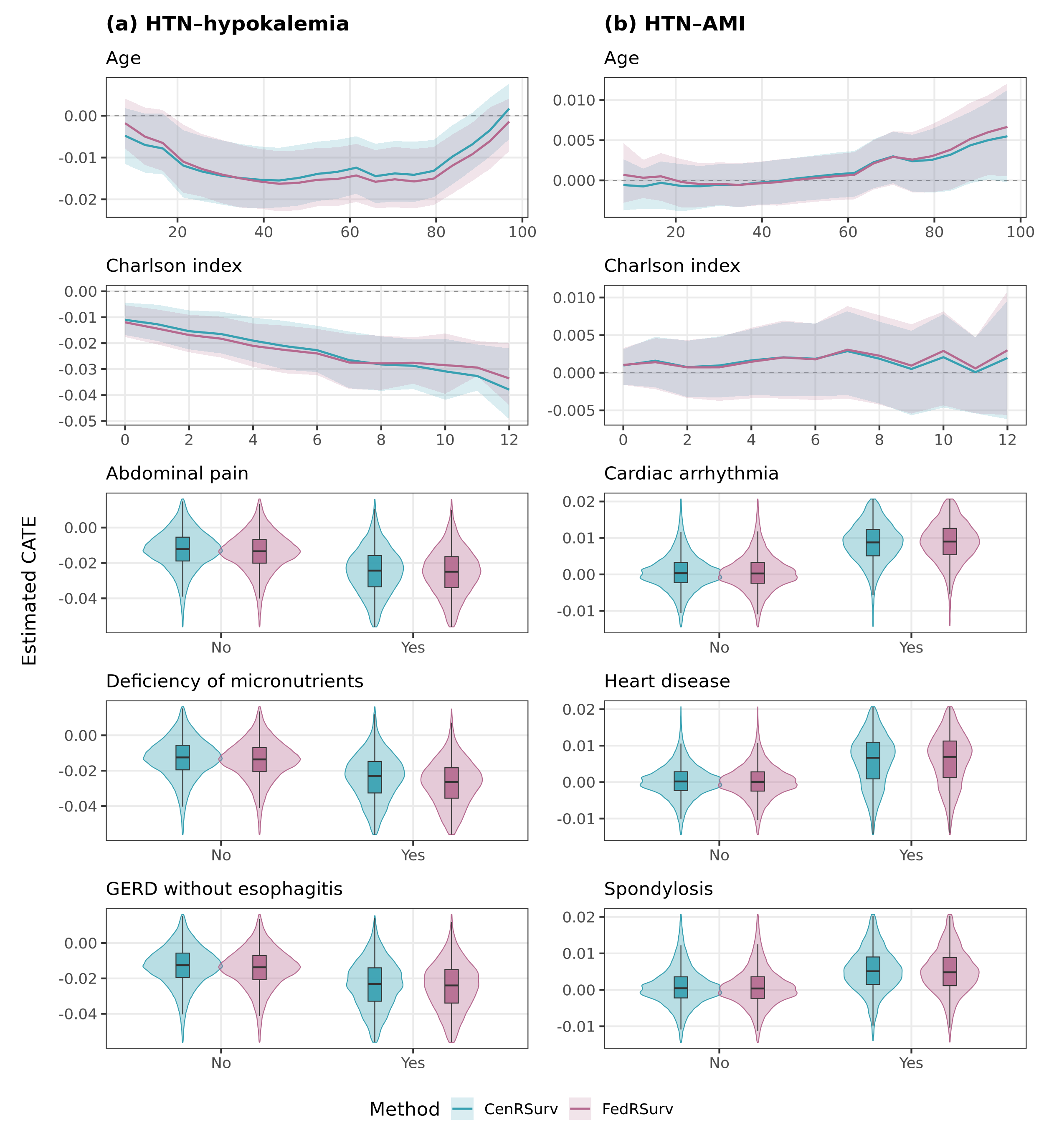}
\caption{Drivers of the estimated CATE in (a)~Study~1 (ACEi vs THZ, hypokalemia) and (b)~Study~2 (ACEi vs THZ, acute myocardial infarction). Top two rows: binned mean estimated CATE, with interquartile band, by age and Charlson index. Bottom three rows: estimated CATE among patients without (No) and with (Yes) each of the three binary covariates with the largest subgroup contrast.}
\label{fig:drivers}
\end{figure}

\newpage

\clearpage
\pagenumbering{arabic} 
\renewcommand{\thepage}{\texorpdfstring{\arabic{page}}{A\arabic{page}}}
\appendix
\setcounter{equation}{0}\setcounter{figure}{0}\setcounter{table}{0}
\newcommand{\sref}[1]{\hyperlink{suppref#1}{A#1}}
\newcommand{\suppcite}[1]{\textsuperscript{#1}}
\renewcommand{\theequation}{A\arabic{equation}}\renewcommand{\theHequation}{A\arabic{equation}}
\renewcommand{\thefigure}{A\arabic{figure}}\renewcommand{\theHfigure}{A\arabic{figure}}
\renewcommand{\thetable}{A\arabic{table}}\renewcommand{\theHtable}{A\arabic{table}}
\startcontents[appendix]
\startlist[appendix]{lof}
\startlist[appendix]{lot}

\begin{center}
{\large\bfseries Appendix\par}
\vspace{8pt}
{\bfseries \papertitle\par}
\vspace{6pt}
\paperauthors\par
\end{center}
\vspace{6pt}
\section*{Appendix contents}
\printcontents[appendix]{}{1}{\setcounter{tocdepth}{2}}

\subsection*{List of appendix figures}
\printlist[appendix]{lof}{}{}

\subsection*{List of appendix tables}
\printlist[appendix]{lot}{}{}
\clearpage

\section{Notation}\label{app:notation}

\autoref{tab:notation} lists the notation used in the main text and the appendices. A hat marks an estimate. A superscript $(k)$ marks a function, distribution or statistic at site $k$; subscripts $k$ and $kq$ are used only for scalars such as $n_k$ and $w_k$, for index sets, and for quantities fitted without outer fold $q$ at site $k$, such as $\hat e_{kq}$ (subscript $kq,l$: also without inner fold $l$). In \autoref{app:asymptotics}, where unsubscripted nuisance functions denote candidates, a subscript $0$ marks the truth.

{\small
\renewcommand{\arraystretch}{1.12}
\begin{longtable}{@{}>{\raggedright\arraybackslash}p{0.25\linewidth}>{\raggedright\arraybackslash}p{0.55\linewidth}l@{}}
\caption[Notation]{Notation. The last column gives the section or appendix where each symbol is first used.}\label{tab:notation}\\
\toprule
Symbol & Meaning & First used \\
\midrule
\endfirsthead
\multicolumn{3}{@{}l}{\textit{\autoref{tab:notation} (continued)}}\\
\toprule
Symbol & Meaning & First used \\
\midrule
\endhead
\bottomrule
\endfoot
\multicolumn{3}{@{}l}{\textit{Data and sites}}\\
$K$; $k$ & Number of sites; site index & 2.1 \\
$n_k$; $N=\sum_k n_k$ & Sample size at site $k$; total sample size & 2.1 \\
$i$ & Individual index & 2.1 \\
$\mbX$; $\mbx$; $\mathcal X_k$ & Covariate vector; a value of it (query point); covariate space at site $k$ & 2.1 \\
$d$; $x_j$ & Number of covariates; $j$th covariate & 2.5 \\
$W\in\{0,1\}$; $w$ & Treatment indicator; a value of it & 2.1 \\
$Y$; $Y(1)$, $Y(0)$ & Observed outcome; potential outcomes under treatment and control & 2.1 \\
$\Prob^{(k)}$; $\E^{(k)}$ & Distribution of the data at site $k$; expectation under it & 2.1; \ref{app:asymptotics} \\
\addlinespace
\multicolumn{3}{@{}l}{\textit{Estimand and nuisance functions}}\\
$\tau^{(k)}(\mbx)$; $\tau(\mbx)$ & CATE at site $k$; CATE common to all sites & 2.1 \\
$m^{(k)}(\mbx)$ & Outcome regression $\E[Y\mid\mbX=\mbx]$ at site $k$; for survival outcomes, the event risk $\Prob(T\le s_L\mid\mbX=\mbx)$ & 2.1, 2.4 \\
$e^{(k)}(\mbx)$ & Propensity score $\Prob(W=1\mid\mbX=\mbx)$ at site $k$ & 2.1 \\
$m_0^{(k)}$, $e_0^{(k)}$; $\mbbeta_0$ & True nuisance functions, where $m$ and $e$ denote candidates; true CATE coefficients & \ref{app:asymptotics} \\
$\hat m_{kq}$, $\hat e_{kq}$ & Nuisance estimates at site $k$ fitted without outer fold $q$ & \ref{app:algorithms} \\
\addlinespace
\multicolumn{3}{@{}l}{\textit{FedR estimation}}\\
$Q$; $q$ & Number of outer cross-fitting folds; outer fold index & 2.3 \\
$L$; $l$ & Number of inner cross-fitting folds; inner fold index & 2.4; \autoref{fig:overview} \\
$I_{k}$, $I_{kq}$, $J_{kq}$; $n_{kq}$ & Indices at site $k$, outer fold $q$ at site $k$, and all outer folds other than $q$ at site $k$; the size of outer fold $q$ at site $k$ & \ref{app:algorithms} \\
$J_{kq,l}$ & Indices at inner fold $l$ within the outer folds $J_{kq}$ at site $k$ & \ref{app:algorithms} \\
$\mathcal D_{kq}$ & Training data outside outer fold $q$ at site $k$ & \ref{app:asymptotics} \\
$R_i$; $D_i$ & Outcome residual $Y_i-\hat m(\mbX_i)$; treatment residual $W_i-\hat e(\mbX_i)$ & 2.3 \\
$\xi_i$ & Error in $R_i=D_i\tau(\mbX_i)+\xi_i$ with the true nuisance functions; $\mathcal N(0,1)$ in the simulations & 2.3 \\
$\mbphi(\mbx)$; $p$ & Basis for the CATE; its dimension & 2.3 \\
$\mbbeta$ & CATE coefficients, $\tau(\mbx)=\mbphi(\mbx)^\top\mbbeta$ & 2.3 \\
$\varepsilon_i$; $\hat\varepsilon_i$ & Error of the residualized working model; its fitted residual & 2.3; \ref{app:algorithms} \\
$\mbXt_i=D_i\mbphi(\mbX_i)$; $\tilde X^{(k)}$; $\mbR^{(k)}$ & Transformed covariate; its $n_k\times p$ matrix at site $k$; vector of outcome residuals & 2.3 \\
$\ell_k(\mbbeta)$; $\bar\ell(\mbbeta)$ & Least-squares objective at site $k$; pooled objective & 2.3; \ref{app:algorithms} \\
$A^{(k)}$, $\mbB^{(k)}$ & Sufficient statistics $n_k^{-1}\tilde X^{(k)\top}\tilde X^{(k)}$ and $n_k^{-1}\tilde X^{(k)\top}\mbR^{(k)}$ & 2.3 \\
$w_k=n_k/N$ & Sample-size weight of site $k$ & 2.3 \\
$A_{\mathrm{fed}}$, $\mbB_{\mathrm{fed}}$ & Weighted sums $\sum_kw_kA^{(k)}$ and $\sum_kw_kB^{(k)}$ & 2.3 \\
$\hat\mbbeta_{\mathrm{fed}}$ & Federated estimate $A_{\mathrm{fed}}^{-1}\mbB_{\mathrm{fed}}$ & 2.3 \\
$\hat\tau(\mbx)$ & Estimated CATE, $\mbphi(\mbx)^\top\hat\mbbeta_{\mathrm{fed}}$ & 2.3 \\
$\gamma$ ($\gamma_N$) & Ridge penalty added to $A_{\mathrm{fed}}$ in Stage~3 & 2.5 \\
\addlinespace
\multicolumn{3}{@{}l}{\textit{Inference}}\\
$\mbpsi_i^{(k)}(\mbbeta)$; $\mbpsi(O;\mbbeta,m,e)$ & Score of individual $i$ at site $k$; score of an observation $O$ as a function of the nuisance functions & 2.3; \ref{app:asymptotics} \\
$\Psi^{(k)}$; $\Psi_{\mathrm{fed}}$ & Empirical score covariance at site $k$; weighted sum $\sum_kw_k\Psi^{(k)}$ & 2.3 \\
$\hat V_{\mathrm{fed}}$ & Sandwich covariance $A_{\mathrm{fed}}^{-1}\Psi_{\mathrm{fed}}A_{\mathrm{fed}}^{-1}$ & 2.3 \\
$1-\alpha$; $z_{1-\alpha/2}$ & Confidence level; standard normal quantile & 2.3 \\
$\rho_k$ & Limit of $n_k/N$ & \ref{app:asymptotics} \\
$A_\infty$; $\Psi^{(k)}_\infty$, $\Psi_\infty$ & Limit of $A_{\mathrm{fed}}$; score covariance at site $k$ and its weighted sum, the limit of $\Psi_{\mathrm{fed}}$ & \ref{app:asymptotics} \\
$a_{e,kq}$, $a_{m,kq}$, $a_{\pi,kq}$, $a_{c,kq}$ & Estimation errors of $\hat e$, $\hat m$, $\hat\pi$ and $\hat\lambda_C$ fitted without fold $q$ at site $k$ & \ref{app:asymptotics} \\
$d_e$, $d_m$ & Deviations $e-e_0$ and $m-m_0$ of candidate nuisance functions & \ref{app:asymptotics} \\
$\nu$ & Moment exponent in Assumption~\ref{ass:regularity} & \ref{app:asymptotics} \\
$r_{kq}$ & Mean-square error of the cross-fitted score at $\mbbeta_0$ in outer fold $q$ at site $k$ & \ref{app:asymptotics} \\
\addlinespace
\multicolumn{3}{@{}l}{\textit{Survival outcomes}}\\
$T$; $T(1)$, $T(0)$ & Event time; potential event times & 2.1 \\
$C$ & Censoring time & 2.1 \\
$U=\min(T,C)$; $\Delta=\mathbf 1\{T\le C\}$ & Observed time; event indicator & 2.1 \\
$s_L$ & Horizon; $s_L=1$ in the simulations and $s_L=365$ days in the real-world studies & 2.1 \\
$s$ & Time & 2.1 \\
$Y=\mathbf{1}\{U \le s_L,\Delta=1\}$ & Observed event by horizon $s_L$ & 2.1 \\
$S(s\mid\mbx,w)$; $F=1-S$ & Event survival function; Event cumulative incidence, so that $F(s_L\mid\mbx,w)$ is the event cumulative incidence by the horizon in arm $w$ & 2.1 \\
$G(s\mid\mbx,w)$ & Censoring survival function; $G(s^-)$ is its left limit & 2.1 \\
$\Lambda_C$; $\lambda_C$ & Cumulative hazard and hazard of censoring & 2.1; \ref{app:asymptotics} \\
$S_0$, $F_0$, $G_0$, $\lambda_{C0}$ & True $S$, $F$, $G$ and $\lambda_C$ & \ref{app:asymptotics} \\
$\hat S_{kq}$, $\hat G_{kq}$; $\hat S_{kq,l}$, $\hat G_{kq,l}$ & Event and censoring survival estimates at site $k$ fitted without outer fold $q$; fitted also without inner fold $l$ & \autoref{fig:overview} \\
$Y^*$, $Y^*_{\mathrm{AIPCW}}$ & Censoring-corrected (AIPCW) pseudo-outcome & 2.4 \\
$\hat Y^*_i$ & Estimated pseudo-outcome of individual $i$: from $\hat S_{kq}$, $\hat G_{kq}$ for $i\in I_{kq}$, and from $\hat S_{kq,l}$, $\hat G_{kq,l}$ for the training responses, $i\in J_{kq,l}$ & \autoref{fig:overview} \\
$N_C(s)$; $M_C(s)$ & Counting process of observed censoring; censoring martingale & 2.4 \\
$\mbZ=(\mbX,W,k)$ & Covariates, treatment and site & \ref{app:asymptotics} \\
$\pi_0(s,\mbZ)$ & Conditional event risk $\Prob(T\le s_L\mid T>s,\mbZ)$ & \ref{app:asymptotics} \\
$b(\mbZ)$ & Conditional bias of the pseudo-outcome & \ref{app:asymptotics} \\
\addlinespace
\multicolumn{3}{@{}l}{\textit{Simulations}}\\
$\tau_{\mathrm{surv}}$ & True CATE for the censored outcome & 2.5 \\
$\sigma(\cdot)$ & Logistic function & 2.5 \\
$\mbmu^{(k)}$, $\Sigma^{(k)}$; $\Omega^{(k)}$ & Covariate mean and covariance at site $k$; random matrix used to build $\Sigma^{(k)}$ & \ref{app:sim} \\
$\kappa$ & Strength of covariate effects on treatment & \ref{app:sim} \\
$\lambda_0$; $\mbeta$; $\eta_W$ & Baseline censoring rate; covariate loadings and arm effect in the censoring hazard & \ref{app:sim} \\
\end{longtable}
}
\clearpage

\section{Additional details about FedR and FedRSurv}\label{app:algorithms}

This appendix derives why the R-learner residualization identifies the CATE $\tau$ and the quadratic reduction to sufficient statistics summarized in Section~\ref{sec:stage2}, and gives the complete FedR and FedRSurv procedures (Algorithms~\ref{alg:fedr} and~\ref{alg:fedrsurv}).

Here we show the quadratic reduction to sufficient statistics that are key in FedR and FedRSurv. For site $k$, the local R-learner's objective is
\[
\ell_k(\mbbeta)=\frac{1}{n_k}\sum_{i=1}^{n_k}\left\{R^{(k)}_i - \mbXt^{(k)\top}_i \mbbeta\right\}^2
=\frac{1}{n_k}\left(\mbR^{(k)}-\tilde X^{(k)}\mbbeta\right)^\top \left(\mbR^{(k)}-\tilde X^{(k)}\mbbeta\right).
\]
Expanding the quadratic form yields
\[
\ell_k(\mbbeta)=\mathrm{const}_k - 2\mbbeta^\top \mbB^{(k)} + \mbbeta^\top A^{(k)} \mbbeta,
\qquad
A^{(k)}=\frac{1}{n_k}\tilde X^{(k)\top} \tilde X^{(k)},
\quad
\mbB^{(k)}=\frac{1}{n_k}\tilde X^{(k)\top} \mbR^{(k)}.
\]
Pooling the $N=\sum_{k=1}^Kn_k$ residualized observations exactly recovers the same quadratic form: the pooled objective $\bar\ell(\mbbeta)=N^{-1}\sum_{k=1}^K\sum_{i=1}^{n_k}\{R_i^{(k)}-\mbXt_i^{(k)\top}\mbbeta\}^2$ equals the sample-size-weighted average of the local losses, $\bar\ell(\mbbeta)=\sum_{k=1}^K w_k\ell_k(\mbbeta)$ with $w_k=n_k/N$, since site $k$ contributes a $w_k$ share of the $N$ pooled terms. Substituting the local expansion,
\[
\begin{aligned}
\bar\ell(\mbbeta)
&= \sum_{k=1}^K w_k \ell_k(\mbbeta) \\
&= \mathrm{const} - 2\mbbeta^\top \sum_{k=1}^K w_k \mbB^{(k)}
   + \mbbeta^\top \left(\sum_{k=1}^K w_k A^{(k)}\right)\mbbeta \\
&= \mathrm{const} - 2\mbbeta^\top \mbB_{\mathrm{fed}}
   + \mbbeta^\top A_{\mathrm{fed}}\mbbeta.
\end{aligned}
\]
with $A_{\mathrm{fed}}=\sum_{k=1}^K w_kA^{(k)}$ and $\mbB_{\mathrm{fed}}=\sum_{k=1}^K w_kB^{(k)}$; unweighted summing ($w_k\equiv1$) would instead let a small site outvote a large one and would not recover the pooled loss. Taking the derivative of $\bar\ell(\mbbeta)$ with respect to $\mbbeta$ and setting it to zero,
\[
\frac{\partial \bar\ell(\mbbeta)}{\partial \mbbeta}
= -2\mbB_{\mathrm{fed}}+2A_{\mathrm{fed}}\mbbeta=0,
\]
gives the closed-form global solution $\hat\mbbeta_{\mathrm{fed}} = A_{\mathrm{fed}}^{-1} \mbB_{\mathrm{fed}}$.

\begin{algorithm}[htbp]
\caption{FedR: Federated R-learner}
\label{alg:fedr}
\begin{algorithmic}[1]
\Require $K$ sites, site $k$ holding $\{(\mbX_i^{(k)},W_i^{(k)},Y_i^{(k)})\}_{i=1}^{n_k}$; basis $\mbphi(\cdot)$; cross-fitting folds $Q$; \emph{(for Stage 4)} confidence level $1-\alpha$, query point $\mbx$
\Ensure Global CATE coefficient $\hat\mbbeta_{\mathrm{fed}}$ and CATE function $\hat\tau(\mbx)=\mbphi(\mbx)^\top\hat\mbbeta_{\mathrm{fed}}$; a $(1-\alpha)$ confidence interval for $\tau(\mbx)$
\Statex
\Statex \textit{-- executed independently and in parallel at each site $k=1,\ldots,K$ --}
\For{$k=1,\ldots,K$}
    \State \textbf{Stage 1 (local nuisance estimation).} Estimate $\hat m^{(k)}(\cdot),\hat e^{(k)}(\cdot)$ on site $k$'s data by $Q$-fold cross-fitting
    \State Form residuals $R_i^{(k)}\gets Y_i^{(k)}-\hat m^{(k)}(\mbX_i^{(k)})$, $D_i^{(k)}\gets W_i^{(k)}-\hat e^{(k)}(\mbX_i^{(k)})$, and $\mbXt_i^{(k)}\gets D_i^{(k)}\mbphi(\mbX_i^{(k)})$
    \State \textbf{Stage 2 (local sufficient statistics).} $A^{(k)}\gets \frac{1}{n_k}\tilde X^{(k)\top}\tilde X^{(k)}$, \quad $\mbB^{(k)}\gets \frac{1}{n_k}\tilde X^{(k)\top}\mbR^{(k)}$
    \State Transmit $(A^{(k)},\mbB^{(k)},n_k)$ to the coordinating center
\EndFor
\Statex
\Statex \textit{-- executed once at the coordinating center --}
\State \textbf{Stage 3 (global aggregation).} $w_k\gets n_k/N$, $N=\sum_{k=1}^Kn_k$; \quad $A_{\mathrm{fed}}\gets\sum_{k=1}^K w_kA^{(k)}$, \quad $\mbB_{\mathrm{fed}}\gets\sum_{k=1}^K w_kB^{(k)}$
\State $\hat\mbbeta_{\mathrm{fed}} \gets A_{\mathrm{fed}}^{-1}\mbB_{\mathrm{fed}}$
\State Broadcast the fitted $\hat\mbbeta_{\mathrm{fed}}$ to every site
\Statex
\State \textbf{Stage 4 (sandwich interval for the CATE)}
\For{$k=1,\ldots,K$}
    \State Form $\hat\varepsilon_i^{(k)}\gets R_i^{(k)}-\mbXt_i^{(k)\top}\hat\mbbeta_{\mathrm{fed}}$ and score $\mbpsi_i^{(k)}\gets \mbXt_i^{(k)}\hat\varepsilon_i^{(k)}$, $i=1,\ldots,n_k$
    \State $\Psi^{(k)}\gets \frac{1}{n_k}\sum_{i=1}^{n_k}\mbpsi_i^{(k)}\mbpsi_i^{(k)\top}$
    \State Transmit $\Psi^{(k)}$ to the coordinating center
\EndFor
\State \textbf{Coordinator:} $\Psi_{\mathrm{fed}}\gets\sum_{k=1}^K w_k\Psi^{(k)}$, \quad $\hat V_{\mathrm{fed}}\gets A_{\mathrm{fed}}^{-1}\Psi_{\mathrm{fed}}A_{\mathrm{fed}}^{-1}$
\State $\hat\tau(\mbx)\gets\mbphi(\mbx)^\top\hat\mbbeta_{\mathrm{fed}}$, \quad $\widehat{\mathrm{SE}}\{\hat\tau(\mbx)\}\gets\sqrt{\mbphi(\mbx)^\top\hat V_{\mathrm{fed}}\mbphi(\mbx)/N}$, \quad $N=\textstyle\sum_{k=1}^K n_k$
\State \textbf{Return} $\hat\tau(\mbx)\pm z_{1-\alpha/2}\widehat{\mathrm{SE}}\{\hat\tau(\mbx)\}$
\end{algorithmic}
\end{algorithm}

\begin{algorithm}[htbp]
\caption{FedRSurv: Federated R-learner for survival outcomes}
\label{alg:fedrsurv}
\begin{algorithmic}[1]
\Require $K$ sites, site $k$ holding $\{(\mbX_i^{(k)},W_i^{(k)},U_i^{(k)},\Delta_i^{(k)})\}_{i=1}^{n_k}$; horizon $s_L$; basis $\mbphi(\cdot)$; folds $Q$; \emph{(for Stage 4)} confidence level $1-\alpha$, query point $\mbx$
\Ensure Global CATE coefficient $\hat\mbbeta_{\mathrm{fed}}$ and CATE function $\hat\tau(\mbx)=\mbphi(\mbx)^\top\hat\mbbeta_{\mathrm{fed}}$, the estimated difference in cumulative incidence by horizon $s_L$; a $(1-\alpha)$ confidence interval for $\tau(\mbx)$
\Statex
\Statex \textit{-- executed independently and in parallel at each site $k=1,\ldots,K$ --}
\For{$k=1,\ldots,K$}
    \State Split local indices into outer folds $I_{k1},\ldots,I_{kQ}$
    \For{$q=1,\ldots,Q$}
        \State Set training indices $J_{kq}=I_k\setminus I_{kq}$
        \State Split $J_{kq}$ into inner folds; fit event/censoring models on each inner complement and compute held-out training responses by \eqref{eq:aipcw}
        \State Fit $\hat m_{kq}$ on $J_{kq}$ using these inner out-of-fold responses
        \State Fit $\hat S_{kq},\hat G_{kq}$ within arm and $\hat e_{kq}$ using $J_{kq}$ only
        \State For $i\in I_{kq}$ compute $\hat Y^*_i$ by \eqref{eq:aipcw}, $R_i=\hat Y^*_i-\hat m_{kq}(\mbX_i)$, $D_i=W_i-\hat e_{kq}(\mbX_i)$, $\mbXt_i=D_i\mbphi(\mbX_i)$
    \EndFor
    \State Retain all outer-fold residuals, including subjects censored before $s_L$
    \State \textbf{Stage 2 (local sufficient statistics).} $A^{(k)}\gets \frac{1}{n_k}\tilde X^{(k)\top}\tilde X^{(k)}$, \quad $\mbB^{(k)}\gets \frac{1}{n_k}\tilde X^{(k)\top}\mbR^{(k)}$
    \State Transmit $(A^{(k)},\mbB^{(k)},n_k)$ to the coordinating center
\EndFor
\Statex
\Statex \textit{-- executed once at the coordinating center --}
\State \textbf{Stage 3 (global aggregation).} $w_k\gets n_k/N$, $N=\sum_{k=1}^Kn_k$; \quad $A_{\mathrm{fed}}\gets\sum_{k=1}^K w_kA^{(k)}$, \quad $\mbB_{\mathrm{fed}}\gets\sum_{k=1}^K w_kB^{(k)}$
\State $\hat\mbbeta_{\mathrm{fed}} \gets A_{\mathrm{fed}}^{-1}\mbB_{\mathrm{fed}}$
\State Broadcast the fitted $\hat\mbbeta_{\mathrm{fed}}$ to every site
\Statex
\State \textbf{Stage 4 (sandwich interval for the CATE)}
\For{$k=1,\ldots,K$}
    \State Form $\hat\varepsilon_i^{(k)}\gets R_i^{(k)}-\mbXt_i^{(k)\top}\hat\mbbeta_{\mathrm{fed}}$ and score $\mbpsi_i^{(k)}\gets \mbXt_i^{(k)}\hat\varepsilon_i^{(k)}$, $i=1,\ldots,n_k$
    \State $\Psi^{(k)}\gets \frac{1}{n_k}\sum_{i=1}^{n_k}\mbpsi_i^{(k)}\mbpsi_i^{(k)\top}$
    \State Transmit $\Psi^{(k)}$ to the coordinating center
\EndFor
\State \textbf{Coordinator:} $\Psi_{\mathrm{fed}}\gets\sum_{k=1}^K w_k\Psi^{(k)}$, \quad $\hat V_{\mathrm{fed}}\gets A_{\mathrm{fed}}^{-1}\Psi_{\mathrm{fed}}A_{\mathrm{fed}}^{-1}$
\State $\hat\tau(\mbx)\gets\mbphi(\mbx)^\top\hat\mbbeta_{\mathrm{fed}}$, \quad $\widehat{\mathrm{SE}}\{\hat\tau(\mbx)\}\gets\sqrt{\mbphi(\mbx)^\top\hat V_{\mathrm{fed}}\mbphi(\mbx)/N}$, \quad $N=\textstyle\sum_{k=1}^K n_k$
\State \textbf{Return} $\hat\tau(\mbx)\pm z_{1-\alpha/2}\widehat{\mathrm{SE}}\{\hat\tau(\mbx)\}$
\end{algorithmic}
\end{algorithm}

\section{Asymptotic properties of FedR and FedRSurv}\label{app:asymptotics}

This appendix establishes the statistical properties of FedR and FedRSurv summarized in Sections~\ref{sec:fedr} and~\ref{sec:survival}. We show that the federated estimate $\hat\mbbeta_{\mathrm{fed}}$ is consistent and asymptotically normal at the rate $N^{-1/2}$, and that the Wald interval \eqref{eq:wald-ci} for $\tau(\mbx)$ has asymptotic coverage $1-\alpha$, even though the nuisance functions are estimated locally by methods that may converge more slowly. The proofs follow the orthogonal-score and cross-fitting arguments of double machine learning.\suppcite{\sref{1},\sref{2}} Section~\ref{app:assumptions} states the additional assumptions, Section~\ref{app:orthogonality} shows that the FedR score is Neyman orthogonal, Section~\ref{app:fedr-asymptotics} proves the asymptotic results for FedR, and Section~\ref{app:surv-bias} extends them to FedRSurv. In this appendix, $m$ and $e$ denote candidate nuisance functions, and a subscript $0$ marks the truth: $m_0^{(k)}$ and $e_0^{(k)}$ are the functions written $m^{(k)}$ and $e^{(k)}$ in Section~\ref{sec:notations}, and $\mbbeta_0$ is the true CATE coefficient vector.

\subsection{Assumptions}\label{app:assumptions}

Besides Assumptions~\ref{ass:common}--\ref{ass:cens-pos} of Sections~\ref{sec:notations} and~\ref{sec:identification}, here we specify a few additional technical assumptions needed for deriving the statistical properties of FedR and FedRSurv. 

Throughout, $I_{kq}$ denotes outer fold $q$ at site $k$ ($q=1,\ldots,Q$), of size $n_{kq}$, and $\mathcal D_{kq}$ the observations at site $k$ outside $I_{kq}$, on which every nuisance used for $I_{kq}$ is trained. 

\begin{assumption}[Correctly specified working basis]\label{ass:basis}
The basis dimension $p$ is fixed, and the common CATE of Assumption~\ref{ass:common} satisfies $\tau(\mbx)=\mbphi(\mbx)^\top\mbbeta_0$ for some $\mbbeta_0\in\mathbb R^p$.
\end{assumption}

\begin{assumption}[Regularity]\label{ass:regularity}
Patients are independent within and across sites; each site has a fixed distribution $\Prob^{(k)}$, with expectation $\E^{(k)}$. As $N\to\infty$, $K$ remains fixed and $n_k/N\to\rho_k>0$. The common basis satisfies $\max_k\E^{(k)}\|\mbphi(\mbX)\|^4<\infty$. The oracle score $\mbpsi_0$ of \eqref{eq:score} has a finite $(2+\nu)$th moment at every site for some $\nu>0$. The matrix
\begin{equation}\label{eq:A-infty}
A_\infty=\sum_k\rho_k\E^{(k)}[e_0^{(k)}(\mbX)\{1-e_0^{(k)}(\mbX)\}\mbphi(\mbX)\mbphi(\mbX)^\top]
\end{equation}
is positive definite. For a confidence interval at $\mbx$, the limiting variance $\mbphi(\mbx)^\top A_\infty^{-1}\Psi_\infty A_\infty^{-1}\mbphi(\mbx)$, with $\Psi_\infty$ defined in \eqref{eq:Psi-infty}, is strictly positive. 
\end{assumption}

Note that Assumption~\ref{ass:regularity} only requires the pooled matrix $A_\infty$ to be positive definite, so our algorithms can be applied to small sites where a single site's matrix is singular. 
The next assumption is on the estimation accuracy of nuisance function estimators. For a nuisance estimate $\hat f_{kq}$ trained on $\mathcal D_{kq}$, with truth $f_0^{(k)}$, let
\begin{equation}\label{eq:L4-norm}
\|\hat f_{kq}-f_0^{(k)}\|_{4}=\Big(\E^{(k)}\big[\{\hat f_{kq}(\mbX)-f_0^{(k)}(\mbX)\}^4\,\big|\,\mathcal D_{kq}\big]\Big)^{1/4},
\end{equation}
the root-mean-fourth-power prediction error at a new patient from site $k$. Write $a_{e,kq}=\|\hat e_{kq}-e_0^{(k)}\|_4$ and $a_{m,kq}=\|\hat m_{kq}-m_0^{(k)}\|_4$, and let $r_{kq}=\E^{(k)}[\|\hat\mbpsi_i^{(k)}-\mbpsi_{0,i}^{(k)}\|^2\mid\mathcal D_{kq}]$, $i\in I_{kq}$, be the mean-square difference between the cross-fitted score $\hat\mbpsi_i^{(k)}=\mbpsi(O_i;\mbbeta_0,\hat m_{kq},\hat e_{kq})$ and the oracle score $\mbpsi_{0,i}^{(k)}=\mbpsi(O_i;\mbbeta_0,m_0^{(k)},e_0^{(k)})$ of \eqref{eq:score}.

\begin{assumption}[Nuisance rates]\label{ass:rates}
The estimated propensities lie in $[0,1]$. For every site $k$ and outer fold $q$, $a_{e,kq}$, $a_{m,kq}$ and $r_{kq}$ converge to zero in probability, and
\begin{equation}\label{eq:product-rate}
\sqrt N\sum_{k=1}^K\sum_{q=1}^Q\frac{n_{kq}}{N}\big(a_{e,kq}a_{m,kq}+a_{e,kq}^2\big)=o_p(1).
\end{equation}
\end{assumption}

Assumption~\ref{ass:rates} specifies how accurately the local nuisance functions must be estimated. Because the FedR score is Neyman orthogonal (Theorem~\ref{thm:orthogonality}), nuisance errors bias $\hat\mbbeta_{\mathrm{fed}}$ only through products of errors \eqref{eq:bias-bound}. Condition \eqref{eq:product-rate} makes this bias negligible relative to the $N^{-1/2}$ sampling error, and $r_{kq}\to0$ makes the cross-fitted score asymptotically equivalent to the oracle score. Conditions of this type are standard for orthogonal scores with cross-fitting.\suppcite{\sref{1},\sref{2}} For example, \eqref{eq:product-rate} holds when each nuisance estimate converges faster than $n_k^{-1/4}$, a rate attainable by many machine-learning methods under structural conditions such as smoothness or sparsity.\suppcite{\sref{1}}

For FedRSurv, we need another rate condition on estimating the censoring distribution. Condition on $\mbZ=(\mbX,W,k)$. Write $S_0$ and $F_0=1-S_0$ for the true event survival function and cumulative incidence, and $\lambda_{C0}$ and $\hat\lambda_C$ for the true and estimated censoring hazards, with the corresponding censoring survival functions $G_0(s)=\exp\{-\int_0^s\lambda_{C0}(u)\,du\}$ and $\hat G(s)=\exp\{-\int_0^s\hat\lambda_C(u)\,du\}$. Let
\begin{equation}\label{eq:pi}
\pi_0(s,\mbZ)=\Prob(T\le s_L\mid T>s,\mbZ)=\frac{F_0(s_L\mid\mbZ)-F_0(s\mid\mbZ)}{S_0(s\mid\mbZ)},\qquad 0\le s\le s_L,
\end{equation}
be the conditional event risk, the probability of an event by $s_L$ among patients still event-free at $s$, and $\hat\pi(s,\mbZ)=1-\hat S(s_L\mid\mbZ)/\hat S(s\mid\mbZ)$ its estimate. Errors in these functions of time are measured as in \eqref{eq:L4-norm}, with the average taken also over $s\in[0,s_L]$:
\begin{equation}\label{eq:surv-errors}
a_{\pi,kq}=\|\hat\pi_{kq}-\pi_0^{(k)}\|_4,\qquad
a_{c,kq}=\|\hat\lambda_{C,kq}-\lambda_{C0}^{(k)}\|_4.
\end{equation}

\begin{assumption}[Survival nuisance rates]\label{ass:survival-nuisance}
Event and censoring times are continuous, and the true and estimated censoring distributions have hazards $\lambda_{C0}$ and $\hat\lambda_C$ on $[0,s_L]$. There is $\delta>0$ such that $G_0(s\mid\mbZ)\ge\delta$ and $\hat G(s\mid\mbZ)\ge\delta$ for $s\in[0,s_L]$. The errors $a_{\pi,kq}$ and $a_{c,kq}$ converge to zero in probability, and
\begin{equation}\label{eq:product-rate-surv}
\sqrt N\sum_{k=1}^K\sum_{q=1}^Q\frac{n_{kq}}{N}\,a_{\pi,kq}\,a_{c,kq}=o_p(1).
\end{equation}
\end{assumption}

As in FedR, the event-risk and censoring-hazard errors enter only through their product (Lemma~\ref{lem:transformation-bias}), so \eqref{eq:product-rate-surv} holds, for example, when each converges faster than $n_k^{-1/4}$. The lower bound $\delta$ keeps the inverse weights $1/\hat G$ in \eqref{eq:aipcw} bounded.

\subsection{Neyman orthogonality in FedR}\label{app:orthogonality}

When the nuisance functions $m$ and $e$ are estimated by nonparametric learners such as random forests, the estimates are less accurate than parametric ones and typically converge more slowly than the parametric rate $N^{-1/2}$. Neyman orthogonality of the FedR score guarantees that $\hat\mbbeta_{\mathrm{fed}}$ is nevertheless estimated accurately, at the parametric rate $N^{-1/2}$. This subsection establishes this property (Theorem~\ref{thm:orthogonality}), and Section~\ref{app:fedr-asymptotics} uses it to derive the asymptotic distribution of $\hat\mbbeta_{\mathrm{fed}}$.

Suppress site indices. For an observation $O=(\mbX,W,Y)$, $\hat\mbbeta_{\mathrm{fed}}$ solves the sample version of $\E[\mbpsi(O;\mbbeta,\hat m,\hat e)]=0$, with the score
\begin{equation}\label{eq:score}
\mbpsi(O;\mbbeta,m,e)=\mbphi(\mbX)\{W-e(\mbX)\}\big[Y-m(\mbX)-\{W-e(\mbX)\}\mbphi(\mbX)^\top\mbbeta\big],
\end{equation}
where, for survival outcomes, $Y$ is replaced by the pseudo-outcome $Y^*_{\mathrm{AIPCW}}$ of \eqref{eq:aipcw}. Let $\mbpsi_0=\mbpsi(O;\mbbeta_0,m_0,e_0)$ denote the score at $\mbbeta_0$ and the true nuisances.

The score is \emph{Neyman orthogonal} if the first derivative of its expectation at $\mbbeta_0$ with respect to $(m,e)$, taken at the truth, is zero.\suppcite{\sref{1}} Errors in the nuisance estimates then enter $\hat\mbbeta_{\mathrm{fed}}$ only through products of two errors, which are negligible under the rate conditions of Assumption~\ref{ass:rates}. Theorem~\ref{thm:orthogonality} gives the exact form of this second-order term, which is used in the bias bound \eqref{eq:bias-bound}.

\begin{theorem}[Neyman orthogonality]\label{thm:orthogonality}
Under Assumptions~\ref{ass:common}--\ref{ass:overlap} and~\ref{ass:basis}, with $d_e=e-e_0$ and $d_m=m-m_0$,
\begin{equation}\label{eq:orth-identity}
\E[\mbpsi(O;\mbbeta_0,m,e)\mid \mbX]=\mbphi(\mbX)\{d_e(\mbX)d_m(\mbX)-\tau(\mbX)d_e(\mbX)^2\}.
\end{equation}
Thus the score is Neyman-orthogonal in $m,e$ at their truths, and $\E[\mbpsi_0\mid\mbX]=0$.
\end{theorem}

\begin{proof}
Write $D_0=W-e_0(\mbX)$ and $\xi=Y-m_0(\mbX)-D_0\tau(\mbX)$. Under Assumptions~\ref{ass:consist}--\ref{ass:overlap}, $\E[Y\mid\mbX,W]=\E[Y\mid\mbX,W=0]+W\tau(\mbX)$, and averaging over $W$ given $\mbX$ gives $m_0(\mbX)=\E[Y\mid\mbX,W=0]+e_0(\mbX)\tau(\mbX)$; subtracting, $\E[Y\mid\mbX,W]=m_0(\mbX)+D_0\tau(\mbX)$, that is, $\E[\xi\mid\mbX,W]=0$. Since $D_0$ is a function of $(\mbX,W)$, the tower property gives $\E[D_0\xi\mid\mbX]=\E\{D_0\,\E[\xi\mid\mbX,W]\mid\mbX\}=0$ and, likewise, $\E[\xi\mid\mbX]=0$. Also $\E[D_0\mid\mbX]=e_0(\mbX)-e_0(\mbX)=0$. Since $\tau(\mbX)=\mbphi(\mbX)^\top\mbbeta_0$,
\[
W-e(\mbX)=D_0-d_e(\mbX),\qquad Y-m(\mbX)-\{W-e(\mbX)\}\tau(\mbX)=\xi-d_m(\mbX)+d_e(\mbX)\tau(\mbX) .
\]
Multiplying and taking conditional expectations given $\mbX$,
\begin{align*}
&\E\big[\{D_0-d_e(\mbX)\}\{\xi-d_m(\mbX)+d_e(\mbX)\tau(\mbX)\}\mid\mbX\big]\\
&\quad=\underbrace{\E[D_0\xi\mid\mbX]}_{=0}-\{d_m(\mbX)-d_e(\mbX)\tau(\mbX)\}\underbrace{\E[D_0\mid\mbX]}_{=0}-d_e(\mbX)\underbrace{\E[\xi\mid\mbX]}_{=0}\\
&\qquad+d_e(\mbX)d_m(\mbX)-d_e(\mbX)^2\tau(\mbX),
\end{align*}
which is \eqref{eq:orth-identity} after multiplying by $\mbphi(\mbX)$. Both terms on the right of \eqref{eq:orth-identity} are of second order in $(d_e,d_m)$, so their first derivatives at $d_e=d_m=0$ vanish.
\end{proof}

\subsection{Aggregation, consistency, and asymptotic normality}\label{app:fedr-asymptotics}

This subsection proves the large-sample properties of FedR summarized in Section~\ref{sec:fedr}. We first show that the federated estimate equals the estimate from pooled data. With the weights $w_k=n_k/N$ of Section~\ref{sec:fedr}, the aggregated statistics are averages over all $N$ patients,
\begin{equation}\label{eq:pooled-stats}
A_{\mathrm{fed}}=\sum_{k=1}^K\frac{n_k}{N}A^{(k)}=\frac1N\sum_{k=1}^K\sum_{i=1}^{n_k}\mbXt_i^{(k)}\mbXt_i^{(k)\top},\qquad
\mbB_{\mathrm{fed}}=\sum_{k=1}^K\frac{n_k}{N}\mbB^{(k)}=\frac1N\sum_{k=1}^K\sum_{i=1}^{n_k}\mbXt_i^{(k)}R_i^{(k)},
\end{equation}
so $\hat\mbbeta_{\mathrm{fed}}=A_{\mathrm{fed}}^{-1}\mbB_{\mathrm{fed}}$ minimizes $\sum_{k=1}^K\sum_{i=1}^{n_k}\{R_i^{(k)}-\mbXt_i^{(k)\top}\mbbeta\}^2$. That is, $\hat\mbbeta_{\mathrm{fed}}$ is exactly the least-squares estimate that a single analyst would obtain by stacking the residualized rows $(R_i^{(k)},\mbXt_i^{(k)})$ of all sites, although no site shares its rows.

Below we show that $\hat\mbbeta_{\mathrm{fed}}$ is consistent for $\mbbeta_0$ (Theorem~\ref{thm:consistency}) and asymptotically normal at the rate $N^{-1/2}$ (Theorem~\ref{thm:normality}), and that the Wald interval \eqref{eq:wald-ci} for $\tau(\mbx)$ has asymptotic coverage $1-\alpha$ (Corollary~\ref{cor:pointwise-sandwich}). The asymptotic variance involves the site and pooled oracle score covariances
\begin{equation}\label{eq:Psi-infty}
\Psi^{(k)}_\infty=\E^{(k)}[\mbpsi_0\mbpsi_0^\top],\qquad \Psi_\infty=\sum_k\rho_k\Psi^{(k)}_\infty .
\end{equation}
The proofs use three facts.

\emph{(F1) Exact expansion.} By \eqref{eq:pooled-stats} and $\mbXt_i^{(k)}(R_i^{(k)}-\mbXt_i^{(k)\top}\mbbeta_0)=\hat\mbpsi_i^{(k)}$,
\begin{equation}\label{eq:exact-expansion}
\hat\mbbeta_{\mathrm{fed}}-\mbbeta_0=A_{\mathrm{fed}}^{-1}(\mbB_{\mathrm{fed}}-A_{\mathrm{fed}}\mbbeta_0)=A_{\mathrm{fed}}^{-1}\,\frac1N\sum_{k=1}^K\sum_{i=1}^{n_k}\hat\mbpsi_i^{(k)} .
\end{equation}

\emph{(F2) Score decomposition.} Write $\Delta_i^{(k)}=\hat\mbpsi_i^{(k)}-\mbpsi_{0,i}^{(k)}$ and, for $i\in I_{kq}$, its conditional mean $b_{kq}=\E^{(k)}[\Delta_i^{(k)}\mid\mathcal D_{kq}]$. Then
\begin{equation}\label{eq:score-decomp}
\frac{1}{\sqrt N}\sum_{k,i}\hat\mbpsi_i^{(k)}
=\underbrace{\frac{1}{\sqrt N}\sum_{k,i}\mbpsi_{0,i}^{(k)}}_{T_1}
+\underbrace{\sqrt N\sum_{k,q}\frac{n_{kq}}{N}\,b_{kq}}_{T_2}
+\underbrace{\frac{1}{\sqrt N}\sum_{k,q}\sum_{i\in I_{kq}}\big(\Delta_i^{(k)}-b_{kq}\big)}_{T_3}.
\end{equation}

\emph{(F3) Bias bound.} Fix $i\in I_{kq}$ and write $d_e=\hat e_{kq}-e_0^{(k)}$ and $d_m=\hat m_{kq}-m_0^{(k)}$. Because observation $i$ is not in $\mathcal D_{kq}$, conditioning on $\mathcal D_{kq}$ fixes $\hat m_{kq}$ and $\hat e_{kq}$, and \eqref{eq:orth-identity} with $m=\hat m_{kq}$, $e=\hat e_{kq}$, together with $\E[\mbpsi_0\mid\mbX]=0$, gives
\[
b_{kq}=\E^{(k)}\big[\hat\mbpsi_i^{(k)}-\mbpsi_{0,i}^{(k)}\mid\mathcal D_{kq}\big]
=\E^{(k)}\big[\mbphi(\mbX)\{d_e(\mbX)d_m(\mbX)-\tau(\mbX)d_e(\mbX)^2\}\mid\mathcal D_{kq}\big].
\]
Conditioning on data $\mathcal D_{kq}$ at the $k$th site and using $|\tau|\le\|\mbphi\|\|\mbbeta_0\|$,
\begin{equation}\label{eq:bias-bound}
\begin{aligned}
\|b_{kq}\|
&\le\E\big[\|\mbphi\|\,|d_e|\,|d_m|\big]+\|\mbbeta_0\|\,\E\big[\|\mbphi\|^2d_e^2\big]\\
&\le\big(\E\|\mbphi\|^2\big)^{1/2}\big(\E d_e^4\big)^{1/4}\big(\E d_m^4\big)^{1/4}+\|\mbbeta_0\|\big(\E\|\mbphi\|^4\big)^{1/2}\big(\E d_e^4\big)^{1/2}\\
&=\big(\E\|\mbphi\|^2\big)^{1/2}a_{e,kq}a_{m,kq}+\|\mbbeta_0\|\big(\E\|\mbphi\|^4\big)^{1/2}a_{e,kq}^2\\
&\le c\,(a_{e,kq}a_{m,kq}+a_{e,kq}^2).
\end{aligned}
\end{equation}
The last inequality holds with $c=\max_k\max\{(\E^{(k)}\|\mbphi\|^2)^{1/2},\|\mbbeta_0\|(\E^{(k)}\|\mbphi\|^4)^{1/2}\}$, which is finite by Assumption~\ref{ass:regularity}.

\begin{theorem}[Consistency]\label{thm:consistency}
Under Assumptions~\ref{ass:common}--\ref{ass:overlap} and~\ref{ass:basis}--\ref{ass:rates}, $\hat\mbbeta_{\mathrm{fed}}\to_p\mbbeta_0$.
\end{theorem}

\begin{proof}
By \eqref{eq:exact-expansion}, $\hat\mbbeta_{\mathrm{fed}}-\mbbeta_0=A_{\mathrm{fed}}^{-1}N^{-1}\sum_{k,i}\hat\mbpsi_i^{(k)}$. We first prove that $A_{\mathrm{fed}}^{-1}\to_pA_\infty^{-1}$; next we prove that the average score $N^{-1}\sum_{k,i}\hat\mbpsi_i^{(k)}$ converges to zero; finally, we combine the two.

We begin with $A_{\mathrm{fed}}$. Write $\hat D_i=W_i-\hat e_{kq}(\mbX_i)=D_{0,i}-d_e(\mbX_i)$ for $i\in I_{kq}$. Then
\[
A_{\mathrm{fed}}=\frac1N\sum_{k,i}D_{0,i}^2\,\mbphi_i\mbphi_i^\top+\frac1N\sum_{k,i}\{d_e(\mbX_i)^2-2D_{0,i}d_e(\mbX_i)\}\mbphi_i\mbphi_i^\top .
\]
The first term converges to $A_\infty$ by the law of large numbers, since $\E[D_0^2\mid\mbX]=e_0(1-e_0)$, $|D_0|\le1$, $\E\|\mbphi\|^2<\infty$ and $n_k/N\to\rho_k$. For the second, $|d_e|\le1$, so its norm is at most $N^{-1}\sum_{k,i}3|d_e(\mbX_i)|\,\|\mbphi_i\|^2$, whose conditional expectation given $\mathcal D_{kq}$ within fold $(k,q)$ is at most $3(n_{kq}/N)\,a_{e,kq}(\E^{(k)}\|\mbphi\|^4)^{1/2}$ by the Cauchy--Schwarz inequality. This tends to zero in probability, so the second term is $o_p(1)$ by the conditional Markov inequality. Because $A_\infty$ is positive definite, $A_{\mathrm{fed}}^{-1}\to_pA_\infty^{-1}$.

Next, we show that $N^{-1}\sum_{k,i}\hat\mbpsi_i^{(k)}\to_p0$. Divide \eqref{eq:score-decomp} by $\sqrt N$. The term $T_1/\sqrt N\to_p0$ by the law of large numbers, since $\E[\mbpsi_0]=0$ by Theorem~\ref{thm:orthogonality}. By \eqref{eq:bias-bound}, $T_2/\sqrt N\le c\sum_{k,q}(a_{e,kq}a_{m,kq}+a_{e,kq}^2)\to_p0$. Conditional on $\mathcal D_{kq}$, the summands $\Delta_i^{(k)}-b_{kq}$, $i\in I_{kq}$, are independent with mean zero and second moment at most $r_{kq}$, so
\begin{equation}\label{eq:T3-variance}
\E\Big[\Big\|\frac{1}{\sqrt N}\sum_{i\in I_{kq}}(\Delta_i^{(k)}-b_{kq})\Big\|^2\,\Big|\,\mathcal D_{kq}\Big]\le\frac{n_{kq}}{N}\,r_{kq}\to_p0,
\end{equation}
and $T_3=o_p(1)$ by the conditional Chebyshev inequality over the finitely many folds; a fortiori $T_3/\sqrt N\to_p0$.

Finally, combining the two results with \eqref{eq:exact-expansion}, $\hat\mbbeta_{\mathrm{fed}}-\mbbeta_0=A_{\mathrm{fed}}^{-1}\,o_p(1)=o_p(1)$.
\end{proof}

\begin{theorem}[Asymptotic normality]\label{thm:normality}
Under the assumptions of Theorem~\ref{thm:consistency},
\[
\sqrt N(\hat\mbbeta_{\mathrm{fed}}-\mbbeta_0)=A_\infty^{-1}\frac{1}{\sqrt N}\sum_{k,i}\mbpsi_{0,i}^{(k)}+o_p(1)\to_d\mathcal N(0,A_\infty^{-1}\Psi_\infty A_\infty^{-1}).
\]
\end{theorem}

\begin{proof}
Multiply \eqref{eq:exact-expansion} by $\sqrt N$ and use \eqref{eq:score-decomp}:
\[
\sqrt N(\hat\mbbeta_{\mathrm{fed}}-\mbbeta_0)=A_{\mathrm{fed}}^{-1}(T_1+T_2+T_3).
\]
We first prove that the bias term $T_2$ and the fluctuation term $T_3$ are both $o_p(1)$; next we prove that the oracle term $T_1$ is asymptotically normal.

For the bias term, by \eqref{eq:bias-bound}, $\|T_2\|\le c\sqrt N\sum_{k,q}(n_{kq}/N)(a_{e,kq}a_{m,kq}+a_{e,kq}^2)$, which is $o_p(1)$ by \eqref{eq:product-rate}.

For the fluctuation term, $T_3=o_p(1)$ by \eqref{eq:T3-variance} with the conditional Chebyshev inequality, as in the proof of Theorem~\ref{thm:consistency}. Only the independence of the validation observations from $\mathcal D_{kq}$ is used; no independence between different folds' fitted nuisances is needed.

Next, we show that $T_1\to_d\mathcal N(0,\Psi_\infty)$. The oracle scores $\mbpsi_{0,i}^{(k)}$ are independent, have mean zero (Theorem~\ref{thm:orthogonality}), and have covariance $\sum_k(n_k/N)\Psi^{(k)}_\infty\to\Psi_\infty$. Their $(2+\nu)$th moments are bounded (Assumption~\ref{ass:regularity}), so the Lyapunov condition holds and the Lyapunov central limit theorem applies.

Finally, $A_{\mathrm{fed}}^{-1}\to_pA_\infty^{-1}$ by the proof of Theorem~\ref{thm:consistency}, so Slutsky's theorem gives $\sqrt N(\hat\mbbeta_{\mathrm{fed}}-\mbbeta_0)=A_\infty^{-1}T_1+o_p(1)\to_d\mathcal N(0,A_\infty^{-1}\Psi_\infty A_\infty^{-1})$.
\end{proof}

\begin{corollary}[Pointwise sandwich inference]\label{cor:pointwise-sandwich}\label{cor:sandwich}
Under Assumptions~\ref{ass:common}--\ref{ass:overlap} and~\ref{ass:basis}--\ref{ass:rates}, including positivity of the limiting variance at $\mbx$ (Assumption~\ref{ass:regularity}),
\[
\hat V_{\mathrm{fed}}=A_{\mathrm{fed}}^{-1}\Psi_{\mathrm{fed}}A_{\mathrm{fed}}^{-1}\to_pV_\infty=A_\infty^{-1}\Psi_\infty A_\infty^{-1},
\]
and the interval \eqref{eq:wald-ci} has asymptotic coverage $1-\alpha$ for $\tau(\mbx)$.
\end{corollary}

\begin{proof}
By definition, $\Psi_{\mathrm{fed}}=\sum_kw_k\Psi^{(k)}=N^{-1}\sum_{k,i}\mbpsi_i^{(k)}(\hat\mbbeta_{\mathrm{fed}})\mbpsi_i^{(k)}(\hat\mbbeta_{\mathrm{fed}})^\top$, and
\[
\mbpsi_i^{(k)}(\hat\mbbeta_{\mathrm{fed}})=\hat\mbpsi_i^{(k)}-\mbXt_i^{(k)}\mbXt_i^{(k)\top}(\hat\mbbeta_{\mathrm{fed}}-\mbbeta_0)=\mbpsi_{0,i}^{(k)}+\Delta_i^{(k)}-\mbXt_i^{(k)}\mbXt_i^{(k)\top}(\hat\mbbeta_{\mathrm{fed}}-\mbbeta_0).
\]
We compare each piece with $N^{-1}\sum_{k,i}\mbpsi_{0,i}^{(k)}\mbpsi_{0,i}^{(k)\top}$, which converges to $\Psi_\infty$ by the law of large numbers.
\begin{enumerate}
\item[(a)] Score error: $N^{-1}\sum_{k,i}\|\Delta_i^{(k)}\|^2\to_p0$, because its conditional mean given the training data is $\sum_{k,q}(n_{kq}/N)r_{kq}\to_p0$. By the Cauchy--Schwarz inequality,
\[
\frac1N\sum_{k,i}\|\Delta_i^{(k)}\|\,\|\mbpsi_{0,i}^{(k)}\|\le\Big(\frac1N\sum_{k,i}\|\Delta_i^{(k)}\|^2\Big)^{1/2}\Big(\frac1N\sum_{k,i}\|\mbpsi_{0,i}^{(k)}\|^2\Big)^{1/2}\to_p0.
\] Hence $N^{-1}\sum_{k,i}\hat\mbpsi_i^{(k)}\hat\mbpsi_i^{(k)\top}-N^{-1}\sum_{k,i}\mbpsi_{0,i}^{(k)}\mbpsi_{0,i}^{(k)\top}\to_p0$.
\item[(b)] Coefficient error: write $\mb{\delta}=\hat\mbbeta_{\mathrm{fed}}-\mbbeta_0$ and $M_i=\mbXt_i^{(k)}\mbXt_i^{(k)\top}$, suppressing $k$ in $M_i$. Expanding the outer product,
\[
\mbpsi_i^{(k)}(\hat\mbbeta_{\mathrm{fed}})\mbpsi_i^{(k)}(\hat\mbbeta_{\mathrm{fed}})^\top
=\hat\mbpsi_i^{(k)}\hat\mbpsi_i^{(k)\top}-\hat\mbpsi_i^{(k)}\mb{\delta}^\top M_i-M_i\mb{\delta}\,\hat\mbpsi_i^{(k)\top}+M_i\mb{\delta}\mb{\delta}^\top M_i .
\]
The first term was handled in (a). Since $|\hat D_i|\le1$, the Frobenius norm satisfies $\|M_i\|_F=\|\mbXt_i^{(k)}\|^2\le\|\mbphi_i\|^2$. Hence, in the Frobenius norm, the average over all $N$ patients of the last three terms is bounded by
\[
2\|\mb{\delta}\|\Big(\frac1N\sum_{k,i}\|\hat\mbpsi_i^{(k)}\|^2\Big)^{1/2}\Big(\frac1N\sum_{k,i}\|\mbphi_i\|^4\Big)^{1/2}+\|\mb{\delta}\|^2\,\frac1N\sum_{k,i}\|\mbphi_i\|^4 ,
\]
using the Cauchy--Schwarz inequality for the two middle terms. Here $N^{-1}\sum_{k,i}\|\hat\mbpsi_i^{(k)}\|^2\le2N^{-1}\sum_{k,i}\|\mbpsi_{0,i}^{(k)}\|^2+2N^{-1}\sum_{k,i}\|\Delta_i^{(k)}\|^2=O_p(1)$ by the law of large numbers and (a), and $N^{-1}\sum_{k,i}\|\mbphi_i\|^4=O_p(1)$ by the law of large numbers and $\max_k\E^{(k)}\|\mbphi(\mbX)\|^4<\infty$ (Assumption~\ref{ass:regularity}). Moreover, $\|\mb{\delta}\|\to_p0$ by Theorem~\ref{thm:consistency}, so the bound is $o_p(1)$.
\end{enumerate}

Next, $\hat V_{\mathrm{fed}}=A_{\mathrm{fed}}^{-1}\Psi_{\mathrm{fed}}A_{\mathrm{fed}}^{-1}\to_pV_\infty$ follows from $\Psi_{\mathrm{fed}}\to_p\Psi_\infty$, $A_{\mathrm{fed}}^{-1}\to_pA_\infty^{-1}$ (proof of Theorem~\ref{thm:consistency}), and continuity of matrix multiplication.

Finally, for the coverage, by Assumption~\ref{ass:basis}, $\tau(\mbx)=\mbphi(\mbx)^\top\mbbeta_0$, so $\sqrt N\{\hat\tau(\mbx)-\tau(\mbx)\}=\mbphi(\mbx)^\top\sqrt N(\hat\mbbeta_{\mathrm{fed}}-\mbbeta_0)\to_d\mathcal N\{0,\sigma^2(\mbx)\}$ with $\sigma^2(\mbx)=\mbphi(\mbx)^\top V_\infty\mbphi(\mbx)>0$, by Theorem~\ref{thm:normality}. Since $\hat V_{\mathrm{fed}}\to_pV_\infty$, $N\,\widehat{\mathrm{SE}}\{\hat\tau(\mbx)\}^2=\mbphi(\mbx)^\top\hat V_{\mathrm{fed}}\mbphi(\mbx)\to_p\sigma^2(\mbx)$. By Slutsky's theorem,
\[
\frac{\hat\tau(\mbx)-\tau(\mbx)}{\widehat{\mathrm{SE}}\{\hat\tau(\mbx)\}}\to_d\mathcal N(0,1),
\]
so $\Prob\big[\tau(\mbx)\in\hat\tau(\mbx)\pm z_{1-\alpha/2}\widehat{\mathrm{SE}}\{\hat\tau(\mbx)\}\big]\to1-\alpha$.
\end{proof}

\subsection{Extension to FedRSurv}\label{app:surv-bias}

FedRSurv differs from FedR only in that the outcome $Y$ is replaced by the pseudo-outcome $\hat Y^*$, which is computed from estimated event and censoring models. The proofs in Section~\ref{app:fedr-asymptotics} use the nuisance estimates only through the bias bound \eqref{eq:bias-bound} and the score error $r_{kq}$, so extending them requires controlling the additional bias of $\hat Y^*$. Lemma~\ref{lem:transformation-bias} gives this bias exactly, Theorem~\ref{thm:orthogonality-surv} combines it with Theorem~\ref{thm:orthogonality} to show that the FedRSurv score is Neyman orthogonal, and Theorem~\ref{thm:fedrsurv-inference} uses this to bound the bias of the survival score and concludes that the results for FedR hold for FedRSurv.

We use the notation of \eqref{eq:pi}--\eqref{eq:surv-errors} and condition on $\mbZ$ and the outer-fold training data $\mathcal D_{kq}$.

\begin{lemma}[Transformation bias]\label{lem:transformation-bias}\label{lem:dr-orth}
Under Assumptions~\ref{ass:cens-indep} and~\ref{ass:survival-nuisance}, the AIPCW transformation in \eqref{eq:aipcw} satisfies
\begin{align}
b(\mbZ) &:= \E[\hat Y^*\mid \mbZ,\mathcal D_{kq}]-F_0(s_L\mid \mbZ)\nonumber\\
&= \int_0^{s_L}S_0(s\mid \mbZ)\frac{G_0(s\mid \mbZ)}{\hat G(s\mid \mbZ)}\{\pi_0(s,\mbZ)-\hat\pi(s,\mbZ)\}\{\hat\lambda_C(s\mid \mbZ)-\lambda_{C0}(s\mid \mbZ)\}\,ds.\label{eq:transformation-bias}
\end{align}
In particular $b=0$ if either $\hat\pi=\pi_0$ or $\hat\lambda_C=\lambda_{C0}$ on $[0,s_L]$.
\end{lemma}

\begin{proof}
Theorem~1 of Sandqvist\suppcite{\sref{3}} shows that, under coarsening at random and positivity, the conditional bias of a doubly robust censoring-unbiased transformation is an integral of the product of the outcome-regression error and the censoring-hazard error. We apply it with baseline covariates $\mbZ$, full-data process $(\mbZ,\mathbf 1\{T\le s\})_{s\ge0}$ with history $\mathcal H_s=(\mbZ,\mathbf 1\{T\le u\},u\le s)$, outcome $\mathbf 1\{T\le s_L\}$, horizon $s_L$, and candidate event and censoring distributions $\hat S$ and $\hat G$, which are fixed given $\mathcal D_{kq}$. Assumptions~\ref{ass:cens-indep} and~\ref{ass:survival-nuisance} imply the coarsening-at-random and positivity conditions of that theorem, and the transformation in that theorem reduces to \eqref{eq:aipcw}. The bias formula of that theorem then reads
\[
b(\mbZ)=\E\Big[\int_0^{s_L}\big\{\Prob(T\le s_L\mid\mathcal H_s)-\hat\Prob(T\le s_L\mid\mathcal H_s)\big\}\big\{\hat\gamma(s)-\gamma_0(s)\big\}\frac{\Prob(C\ge s\mid T,\mbZ)}{\hat G(s)}\,ds\,\Big|\,\mbZ\Big],
\]
where $\gamma_0(s)=\mathbf 1\{T>s\}\lambda_{C0}(s)$ and $\hat\gamma(s)=\mathbf 1\{T>s\}\hat\lambda_C(s)$ are the true and candidate censoring hazards given $(T,\mbZ)$. On $\{T\le s\}$, $\gamma_0(s)=\hat\gamma(s)=0$, so the integrand is zero; on $\{T>s\}$, $\Prob(T\le s_L\mid\mathcal H_s)=\pi_0(s)$, $\hat\Prob(T\le s_L\mid\mathcal H_s)=\hat\pi(s)$ and $\Prob(C\ge s\mid T,\mbZ)=G_0(s)$. Hence
\begin{align*}
b(\mbZ)&=\E\Big[\int_0^{s_L}\mathbf 1\{T>s\}\{\pi_0(s)-\hat\pi(s)\}\{\hat\lambda_C(s)-\lambda_{C0}(s)\}\frac{G_0(s)}{\hat G(s)}\,ds\,\Big|\,\mbZ\Big]\\
&=\int_0^{s_L}\E[\mathbf 1\{T>s\}\mid\mbZ]\,\frac{G_0(s)}{\hat G(s)}\{\pi_0(s)-\hat\pi(s)\}\{\hat\lambda_C(s)-\lambda_{C0}(s)\}\,ds\\
&=\int_0^{s_L}S_0(s)\frac{G_0(s)}{\hat G(s)}\{\pi_0(s)-\hat\pi(s)\}\{\hat\lambda_C(s)-\lambda_{C0}(s)\}\,ds,
\end{align*}
which is \eqref{eq:transformation-bias}.
\end{proof}

\begin{theorem}[Neyman orthogonality for FedRSurv]\label{thm:orthogonality-surv}
Let $Y^*(S,G)$ denote the pseudo-outcome \eqref{eq:aipcw} computed from candidate event and censoring distributions $S$ and $G$, and define the FedRSurv score $\mbpsi(O;\mbbeta,m,e,S,G)$ as \eqref{eq:score} with $Y=Y^*(S,G)$. Let $\pi$ and $\lambda_C$ be the conditional event risk and censoring hazard corresponding to $S$ and $G$, and suppose that $(S,G)$ satisfies the conditions that Assumption~\ref{ass:survival-nuisance} imposes on $(\hat S,\hat G)$. Under Assumption~\ref{ass:common}, Assumptions~\ref{ass:consist}--\ref{ass:overlap} with $T^{(k)}(w)$ in place of $Y^{(k)}(w)$, Assumptions~\ref{ass:cens-indep}--\ref{ass:cens-pos}, Assumption~\ref{ass:basis} and Assumption~\ref{ass:survival-nuisance}, with $d_e=e-e_0$, $d_m=m-m_0$, $d_\pi=\pi_0-\pi$ and $d_c=\lambda_C-\lambda_{C0}$,
\begin{equation}\label{eq:surv-identity}
\E[\mbpsi(O;\mbbeta_0,m,e,S,G)\mid\mbX]=\mbphi(\mbX)\big[d_ed_m-\tau d_e^2+\E\{(W-e)\,b(\mbZ)\mid\mbX\}\big],
\end{equation}
where $b(\mbZ)=\int_0^{s_L}S_0(G_0/G)\,d_\pi d_c\,ds$ is the transformation bias \eqref{eq:transformation-bias} with $(\hat S,\hat G)=(S,G)$. Thus the FedRSurv score is Neyman orthogonal in $m,e,\pi,\lambda_C$ at their truths, and $\E[\mbpsi_0\mid\mbX]=0$ for the oracle score $\mbpsi_0=\mbpsi(O;\mbbeta_0,m_0,e_0,S_0,G_0)$.
\end{theorem}

\begin{proof}
Write $Y^*_0=Y^*(S_0,G_0)$ and $Y^*=Y^*(S,G)$. Then
\[
\mbpsi(O;\mbbeta_0,m,e,S,G)=\underbrace{\mbpsi(O;\mbbeta_0,m,e,S_0,G_0)}_{I_1}
+\underbrace{\mbphi(\mbX)\{W-e(\mbX)\}(Y^*-Y^*_0)}_{I_2}.
\]
For $I_1$, \eqref{eq:transformation-bias} with $(\hat S,\hat G)=(S_0,G_0)$ gives $\E[Y^*_0\mid\mbZ]=F_0(s_L\mid\mbZ)$, and $F_0(s_L\mid\mbX,1)-F_0(s_L\mid\mbX,0)=\tau(\mbX)$ by Section~\ref{sec:identification}. Thus $Y^*_0$ has the properties of $Y$ used in Theorem~\ref{thm:orthogonality}, and \eqref{eq:orth-identity} gives $\E[I_1\mid\mbX]=\mbphi(\mbX)\{d_ed_m-\tau d_e^2\}$. For $I_2$, $W-e(\mbX)$ is a function of $\mbZ$ and $\E[Y^*-Y^*_0\mid\mbZ]=b(\mbZ)$ by \eqref{eq:transformation-bias}, so $\E[I_2\mid\mbX]=\mbphi(\mbX)\E\{(W-e)\,b(\mbZ)\mid\mbX\}$. Adding the two gives \eqref{eq:surv-identity}. At the truth, $d_e=d_m=d_\pi=d_c=0$, so $\E[\mbpsi_0\mid\mbX]=0$. Each term on the right of \eqref{eq:surv-identity} is of second order in $(d_e,d_m,d_\pi,d_c)$, so its first derivatives at the truth vanish.
\end{proof}

\noindent\emph{Remark.} In practice, Theorem~\ref{thm:orthogonality-surv} allows each site to estimate the propensity score, outcome regression, event model and censoring model with flexible learners, such as random survival forests, that converge more slowly than $N^{-1/2}$. Errors in these estimates affect $\hat\mbbeta_{\mathrm{fed}}$ only through the products $d_ed_m$, $d_e^2$ and $d_\pi d_c$ in \eqref{eq:surv-identity}, so their effect is negligible when, for example, each estimate converges faster than $n_k^{-1/4}$ (Assumptions~\ref{ass:rates} and~\ref{ass:survival-nuisance}). Moreover, since $b(\mbZ)=0$ when either the event model or the censoring model is correct, the pseudo-outcome remains unbiased if one of the two is misspecified. Theorem~\ref{thm:fedrsurv-inference} uses this to show that FedRSurv attains the same $N^{-1/2}$ rate and valid Wald intervals as FedR.

\begin{theorem}[FedRSurv inference]\label{thm:fedrsurv-inference}\label{thm:normality-surv}
Under Assumption~\ref{ass:common}, Assumptions~\ref{ass:consist}--\ref{ass:overlap} with $T^{(k)}(w)$ in place of $Y^{(k)}(w)$, Assumptions~\ref{ass:cens-indep}--\ref{ass:cens-pos}, Assumptions~\ref{ass:basis}--\ref{ass:rates} with the pseudo-outcome $Y^*_{\mathrm{AIPCW}}$ in place of $Y$, and Assumption~\ref{ass:survival-nuisance}, the conclusions of Theorems~\ref{thm:consistency} and~\ref{thm:normality} and Corollary~\ref{cor:pointwise-sandwich} hold for FedRSurv, with $\mbpsi_0$ the oracle survival score, that is, \eqref{eq:score} with $Y^*_{\mathrm{AIPCW}}$ computed from the true $S_0$ and $G_0$.
\end{theorem}

\begin{proof}
As in the proof of Theorem~\ref{thm:normality}, $\sqrt N(\hat\mbbeta_{\mathrm{fed}}-\mbbeta_0)=A_{\mathrm{fed}}^{-1}(T_1+T_2+T_3)$, now with $\mbpsi_0$ the oracle survival score and $\hat\mbpsi_i^{(k)}=\mbpsi(O_i;\mbbeta_0,\hat m_{kq},\hat e_{kq},\hat S_{kq},\hat G_{kq})$ for $i\in I_{kq}$. The only term that differs from FedR is the bias term $T_2=\sqrt N\sum_{k,q}(n_{kq}/N)\,b_{kq}$, with $b_{kq}=\E^{(k)}[\hat\mbpsi_i^{(k)}-\mbpsi_{0,i}^{(k)}\mid\mathcal D_{kq}]$. In FedR, $b_{kq}$ depends only on the errors of $\hat m_{kq}$ and $\hat e_{kq}$ and is bounded by \eqref{eq:bias-bound}. In FedRSurv, $\hat\mbpsi_i^{(k)}$ also depends on $\hat S_{kq}$ and $\hat G_{kq}$ through the pseudo-outcome, so $b_{kq}$ contains an additional term, and we derive a new bound for it. Write $\E$ for $\E^{(k)}[\,\cdot\mid\mathcal D_{kq}]$, and $d_e,d_m,d_\pi,d_c$ for the errors of the estimates from $\mathcal D_{kq}$, which are fixed given $\mathcal D_{kq}$. By \eqref{eq:surv-identity} and $\E[\mbpsi_0\mid\mbX]=0$,
\[
b_{kq}=\E\big[\mbphi(\mbX)\{d_ed_m-\tau d_e^2\}\big]+\E\big[\mbphi(\mbX)(W-\hat e)\,b(\mbZ)\big].
\]
The first term is bounded by \eqref{eq:bias-bound}. For the second, $|W-\hat e|\le1$, $S_0\le1$ and $G_0/\hat G\le1/\delta$ (Assumption~\ref{ass:survival-nuisance}), so
\begin{align*}
\big\|\E[\mbphi(\mbX)(W-\hat e)\,b(\mbZ)]\big\|
&\le\delta^{-1}\,\E\Big[\|\mbphi\|\int_0^{s_L}|d_\pi d_c|\,ds\Big]\\
&\le\delta^{-1}\big(\E\|\mbphi\|^2\big)^{1/2}\Big(\E\Big[\Big(\int_0^{s_L}|d_\pi d_c|\,ds\Big)^2\Big]\Big)^{1/2}\\
&\le\delta^{-1}\big(\E\|\mbphi\|^2\big)^{1/2}\Big(s_L\,\E\int_0^{s_L}d_\pi^2d_c^2\,ds\Big)^{1/2}\\
&\le\delta^{-1}\big(\E\|\mbphi\|^2\big)^{1/2}s_L^{1/2}\Big(\E\int_0^{s_L}d_\pi^4\,ds\Big)^{1/4}\Big(\E\int_0^{s_L}d_c^4\,ds\Big)^{1/4}\\
&=\delta^{-1}s_L\big(\E\|\mbphi\|^2\big)^{1/2}a_{\pi,kq}a_{c,kq},
\end{align*}
using the Cauchy--Schwarz inequality in $(\mbX,W)$, in $s$, and in $(\mbX,W,s)$, and $\E\int_0^{s_L}d^4\,ds=s_La^4$ from \eqref{eq:surv-errors}. Adding the two bounds,
\begin{equation}\label{eq:surv-bias-bound}
\|b_{kq}\|\le c\,(a_{e,kq}a_{m,kq}+a_{e,kq}^2+a_{\pi,kq}a_{c,kq})
\end{equation}
for a constant $c$ depending only on $\delta$, $s_L$, the moments in Assumption~\ref{ass:regularity} and $\mbbeta_0$. Hence
\[
\|T_2\|\le c\sqrt N\sum_{k,q}\frac{n_{kq}}{N}\big(a_{e,kq}a_{m,kq}+a_{e,kq}^2+a_{\pi,kq}a_{c,kq}\big)=o_p(1)
\]
by \eqref{eq:product-rate} and \eqref{eq:product-rate-surv}. The remaining steps of the proofs of Theorems~\ref{thm:consistency}--\ref{thm:normality} and Corollary~\ref{cor:pointwise-sandwich} do not involve the nuisance estimates except through $r_{kq}\to_p0$: $T_3=o_p(1)$ by \eqref{eq:T3-variance}, $T_1\to_d\mathcal N(0,\Psi_\infty)$, $A_{\mathrm{fed}}\to_pA_\infty$ and $\Psi_{\mathrm{fed}}\to_p\Psi_\infty$, where Assumptions~\ref{ass:regularity}--\ref{ass:rates} now apply to the pseudo-outcome.
\end{proof}

\section{Additional details about the simulations}\label{app:sim}

This appendix gives the full specification of the simulation with a continuous outcome (\autoref{app:sim-spec-cont}) and with a censored outcome (\autoref{app:sim-spec-surv}), and additional results (\autoref{app:sim-extra}).

\subsection{Full specification of the simulation with a continuous outcome}\label{app:sim-spec-cont}

\paragraph{1.~Sites and covariates.} There are $K=6$ sites with $n_k=1{,}000$ patients each and $d=5$ covariates.
\begin{itemize}
\item Without covariate shift (S1, S2): $\mbX^{(k)}_i \sim \mathcal{N}_d(\mathbf{0}, I_d)$.
\item With covariate shift (S3, S4): $\mbX^{(k)}_i \sim \mathcal{N}_d(\mbmu^{(k)}, \Sigma^{(k)})$, where
\[
\mbmu^{(k)} \sim \mathcal{N}_d\!\left(0.4(k-3.5)\mathbf{1}_d,\ 0.4^2 I_d\right),\qquad
\Sigma^{(k)} = I_d + \tfrac{0.2}{d}\,\Omega^{(k)}\Omega^{(k)\top},\qquad
\Omega^{(k)}_{jl}\overset{\mathrm{iid}}{\sim}\mathcal{N}(0,1).
\]
The pair $(\mbmu^{(k)},\Sigma^{(k)})$ is drawn anew in every replication.
\end{itemize}

\paragraph{2.~Treatment.}
\[
W_i \mid \mbX_i \sim \mathrm{Bernoulli}\{e(\mbX_i)\},\qquad e(\mbx) = \sigma\{\kappa\,(0.5x_1 + 0.2x_2)\},
\]
with $\kappa = 0.70$ for good overlap (S1, S3) and $\kappa = 3.50$ for poor overlap (S2, S4). The intercept is $0$, so the arms are balanced overall and poor overlap puts equal mass in both propensity tails.  Under covariate shift, the two end sites have more patients with propensities near $0$ or $1$.

\paragraph{3.~CATE.}
\[
\tau(\mbx) = x_1x_2 + 2(x_3-0.5)^2 + x_4 + 0.5x_5.
\]
The CATE is nonlinear in $\mbx$ but lies in the span of the second-order polynomial basis with interactions, $\mbphi(\mbx) = \big(1,\ x_1,\dots,x_d,\ x_1^2,\dots,x_d^2,\ \{x_jx_l\}_{j<l}\big)^\top$ with $p = 21$ terms, so the CATE model with polynomial basis is correctly specified.

\paragraph{4.~Outcome.}
\[
Y_i = m(\mbX_i) + \{W_i - e(\mbX_i)\}\,\tau(\mbX_i) + \xi_i,\qquad \xi_i\sim\mathcal{N}(0,1),
\]
\[
m(\mbx) = 0.6x_1 - 0.5x_2 + 0.4x_3 - 0.3x_4 + 0.2x_5.
\]

\paragraph{5.~Observed data.}
\[
\mathcal{O}_i = (\mbX_i, W_i, Y_i).
\]

\subsection{Full specification of the simulation with a censored outcome}\label{app:sim-spec-surv}

\paragraph{1.~Sites and covariates.} As in \autoref{app:sim-spec-cont}, part~1, except that under covariate shift the pair $(\mbmu^{(k)},\Sigma^{(k)})$ is drawn once per site and held fixed across replications, so that the censoring calibration of part~5 holds in every replication.

\paragraph{2.~Treatment.} As in \autoref{app:sim-spec-cont}, part~2.

\paragraph{3.~Risk by the horizon, and the CATE.} The horizon is $s_L=1$.
\[
F(1\mid\mbx,0) = \sigma(-0.40 + 0.30x_1 + 0.20x_3 - 0.15x_5),
\]
\[
\tau^*(\mbx) = 0.045\,x_1x_2 + 0.020\,(x_3-0.5)^2 + 0.040\,x_4 + 0.025\,x_5,
\]
\[
F(1\mid\mbx,1) = \min\big[\max\{F(1\mid\mbx,0)+\tau^*(\mbx),\ 0.02\},\ 0.98\big].
\]
The estimand is $\tau_{\mathrm{surv}}(\mbx) = F(1\mid\mbx,1) - F(1\mid\mbx,0)$. It equals $\tau^*(\mbx)$ except where the clip binds, which happens only in the far tails. The polynomial $\tau^*$ has the form of the continuous-outcome CATE with smaller coefficients, which keep the risks inside $[0,1]$, and it lies in the span of the same basis $\mbphi$. Specifying the risk directly, rather than a hazard, makes the estimand known in closed form whatever the censoring mechanism.

\paragraph{4.~Event times.}
\[
B_i \mid \mbX_i, W_i \sim \mathrm{Bernoulli}\{F(1\mid\mbX_i,W_i)\},\qquad
T_i = \begin{cases} \mathrm{Uniform}(0,1), & B_i = 1,\\ 1 + \mathrm{Exp}(1), & B_i = 0.\end{cases}
\]
This gives $\Prob(T\le 1\mid\mbx,w) = F(1\mid\mbx,w)$ exactly, and $S(s\mid\mbx,w) = 1 - F(1\mid\mbx,w)\,s$ for $s\in[0,1]$. The hazard on $[0,1]$, $F(1\mid\mbx,w)/\{1-F(1\mid\mbx,w)\,s\}$, is not proportional across $\mbx$.

\paragraph{5.~Censoring.} Censoring times are drawn independently of $T$ given $(\mbX, W)$:
\[
C_i \mid \mbX_i, W_i \sim \mathrm{Exp}\{\lambda_0 \exp(\ell_i)\},\qquad
\ell_i = \begin{cases}
0, & \text{uninformative},\\
\mbX_i^\top\mbeta, & \text{informative},\\
\mbX_i^\top\mbeta + \eta_W W_i, & \text{arm-dependent informative},
\end{cases}
\]
with $\mbeta = (0,0,0.27,0.21,0)^\top$ and $\eta_W = 0.8$. Informative censoring loads on $x_3$ and $x_4$, the covariates that drive $\tau^*$, so a censoring model that ignores covariates is misspecified where the treatment effect is heterogeneous. The arm effect $\eta_W$ represents treatment-related dropout, for instance discontinuation due to side effects.
The baseline rate $\lambda_0$ solves
\[
\Prob(\Delta=0,\ U<1) = c,\qquad c\in\{0.05,\ 0.25,\ 0.50\},
\]
separately for each scenario, mechanism and target rate, by root-finding on $6\times 8{,}000$ pooled patients. The realised rates are within $0.6$ percentage points of the target. With the censoring rate held fixed, differences between mechanisms reflect informativeness, not data loss.

\paragraph{6.~Observed data.}
\[
U_i = \min(T_i, C_i),\qquad \Delta_i = \mathbf{1}\{T_i \le C_i\},\qquad \mathcal{O}_i = (\mbX_i, W_i, U_i, \Delta_i).
\]

\paragraph{7.~Nuisance fitting and small-site stabilizers.} 
CenRSurv fits $\hat S$, $\hat G$ and $\hat e$ on the pooled training data; FedRSurv fits all three within each site. Both methods are fitted with nested cross-fitting (\autoref{fig:overview}(b)) with $Q=5$ outer folds and $L=5$ inner folds. The difference is that CenRSurv splits the pooled training data (i.e., site-agnostic)while the FedRSurv performs nested cross-fitting within each site. 

Two stabilizers apply to small local samples, in the inner and outer fits alike and to CenRSurv and FedRSurv alike. First, the censoring survival $\hat G$ is floored at $0.05$ before the censoring hazard of the augmentation is derived from it, so truncation and augmentation use the same $\hat G$. Second, on the Cox path, an event or censoring model whose training data contain fewer than $10$ events per covariate is replaced by the arm-level Kaplan--Meier curve.

\subsection{Simulation study: additional results}\label{app:sim-extra}

\begin{figure}[htbp]
\centering
\includegraphics[width=\linewidth,height=0.87\textheight,keepaspectratio]{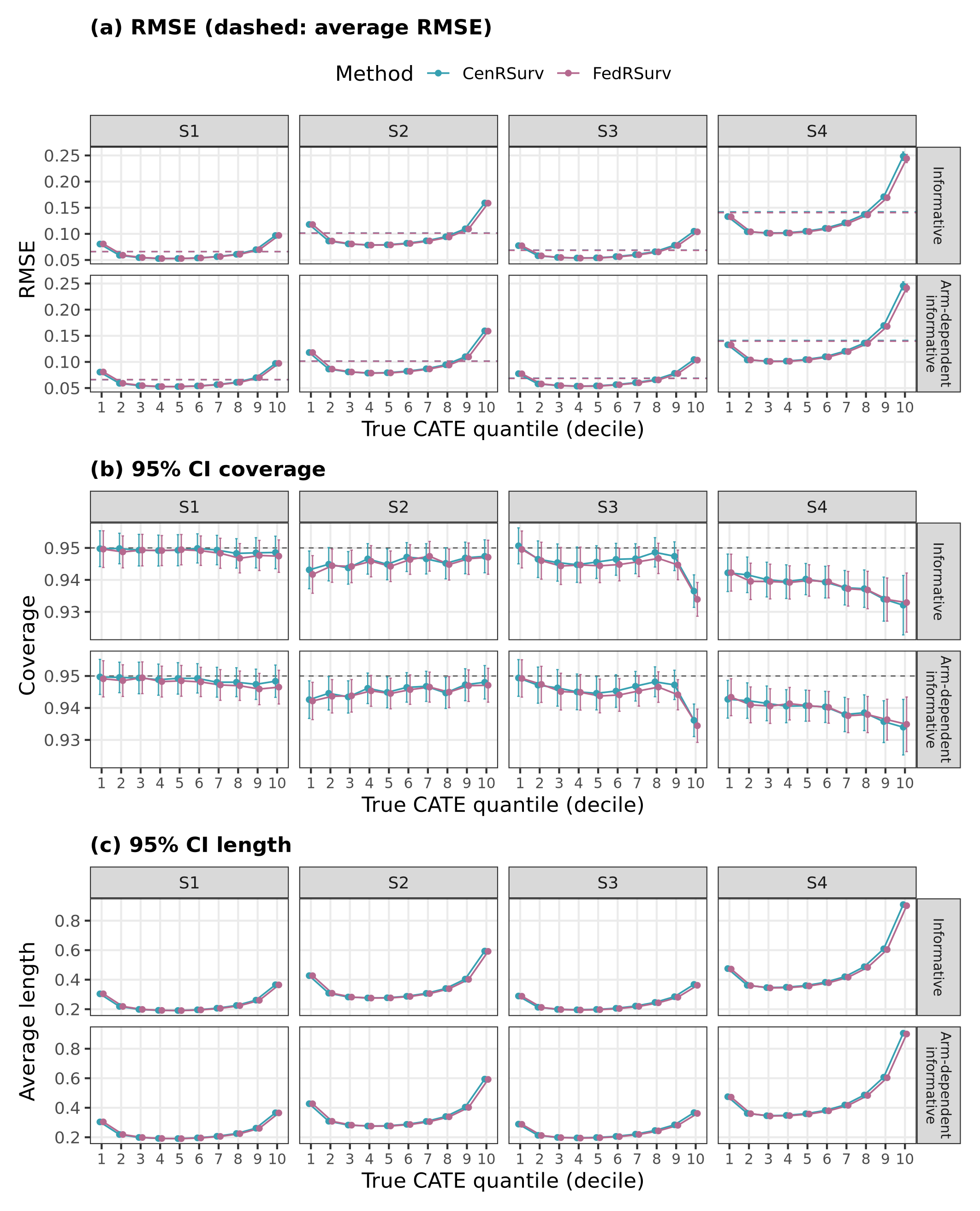}
\caption[FedRSurv versus CenRSurv at the $5\%$ target censoring rate]{FedRSurv versus CenRSurv in the censored-outcome simulation at $5\%$ censoring, by decile of the true CATE in scenarios S1--S4, under informative (top row of each part) and arm-dependent informative censoring (bottom row). (a)~CATE RMSE (dashed: whole test set). (b)~Coverage of pointwise 95\% sandwich confidence intervals (dashed: nominal level). (c)~Average interval length. Means with 95\% Monte Carlo intervals over 500 replications.}
\label{fig:sim_surv_main_05}
\end{figure}

\begin{figure}[htbp]
\centering
\includegraphics[width=\linewidth,height=0.845\textheight,keepaspectratio]{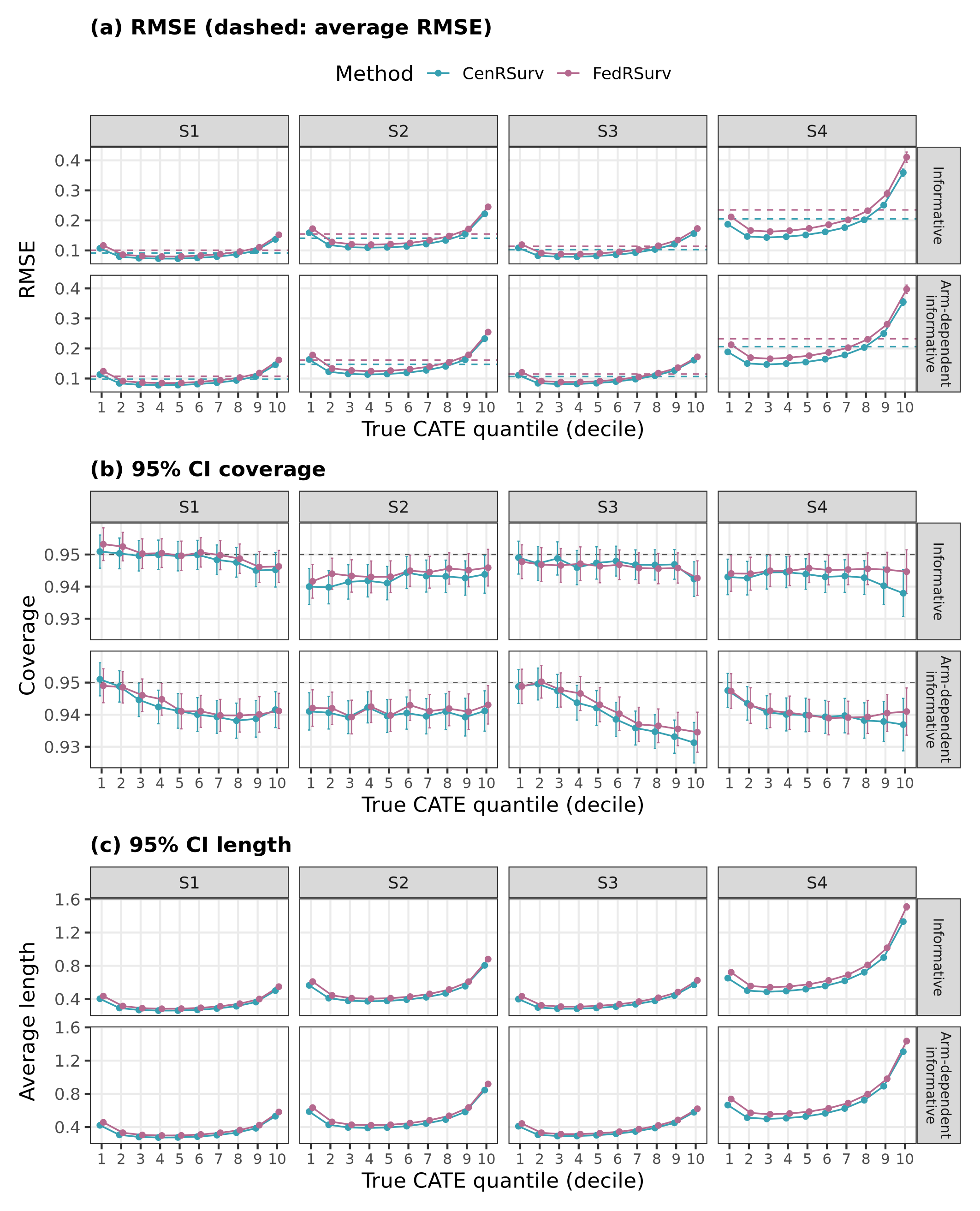}
\caption[FedRSurv versus CenRSurv at the $50\%$ target censoring rate]{FedRSurv versus CenRSurv in the censored-outcome simulation at $50\%$ censoring, by decile of the true CATE in scenarios S1--S4, under informative (top row of each part) and arm-dependent informative censoring (bottom row). (a)~CATE RMSE (dashed: whole test set). (b)~Coverage of pointwise 95\% sandwich confidence intervals (dashed: nominal level). (c)~Average interval length. Means with 95\% Monte Carlo intervals over 500 replications.}
\label{fig:sim_surv_main_50}
\end{figure}

\begin{figure}[htbp]
\centering
\includegraphics[width=\linewidth]{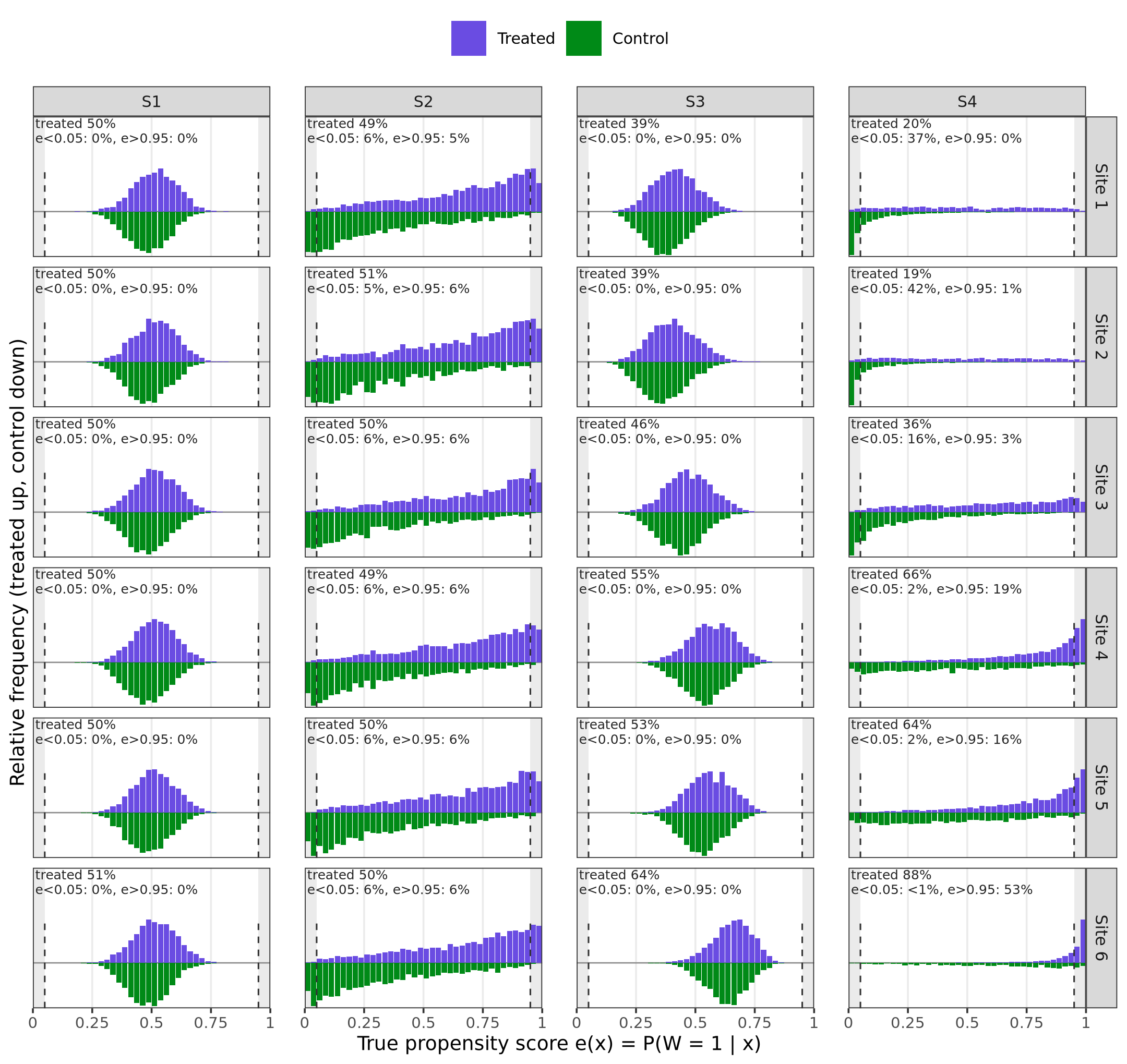}
\caption[Treatment positivity by site and scenario]{True propensity score $e(\mbx)$ in the simulation, by site (rows) and scenario (columns), for $5{,}000$ patients per site: treated patients upward, control downward. Dashed lines and shading mark $e(\mbx)<0.05$ and $e(\mbx)>0.95$; each panel gives the share treated and the shares beyond each line. Treatment assignment does not depend on censoring, so the figure applies at every censoring rate.}
\label{fig:trt_positivity}
\end{figure}

\begin{figure}[htbp]
\centering
\includegraphics[width=\linewidth,height=0.825\textheight,keepaspectratio]{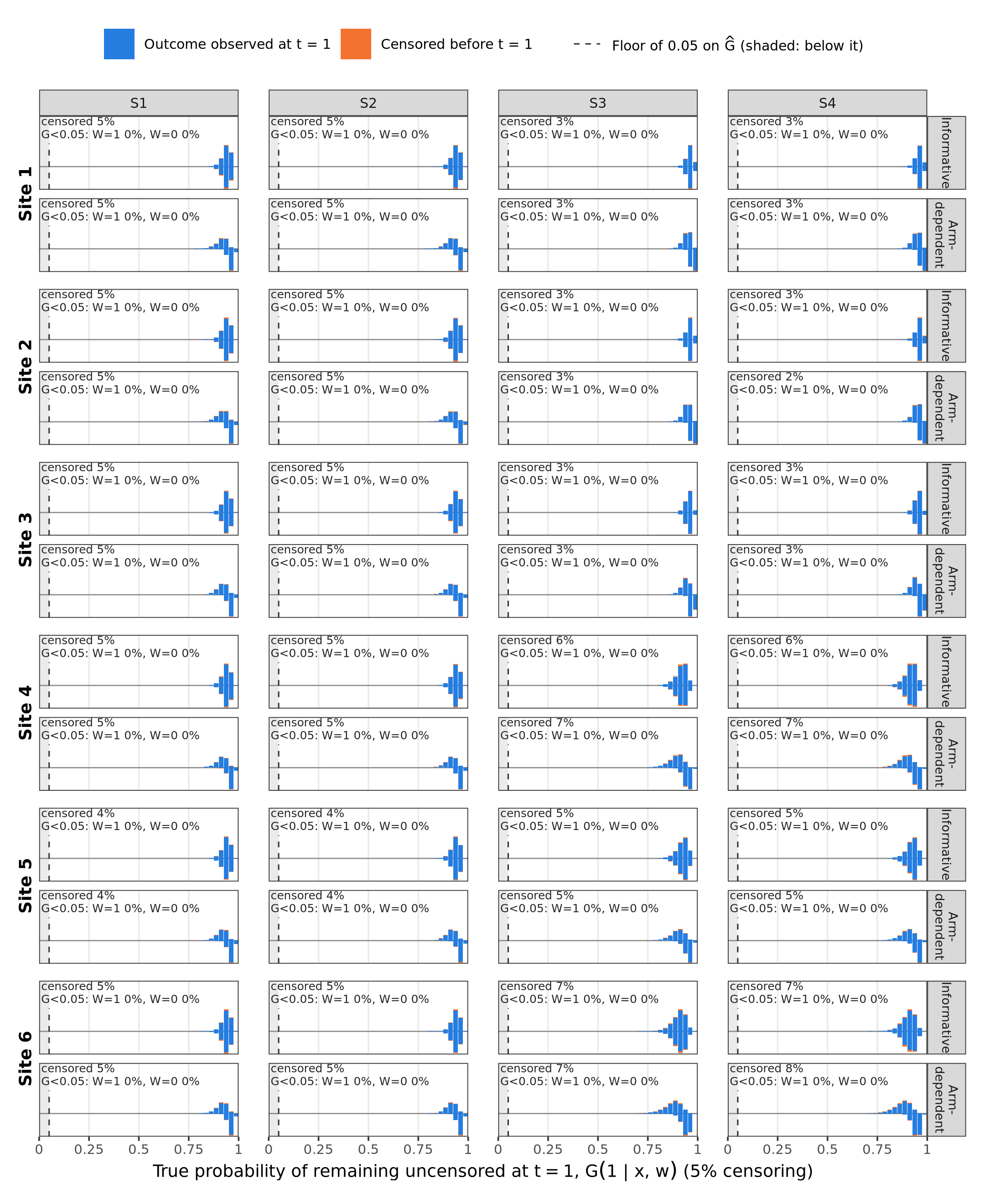}
\caption[Censoring positivity by site and scenario, $5\%$ censoring]{True probability of remaining uncensored to the horizon, $G(1\mid\mbx,w)$, in the simulation at $5\%$ censoring, by site and scenario, for $5{,}000$ patients per site: treated upward, control downward, split by whether the outcome at the horizon is observed. Each site has two rows: informative (top) and arm-dependent informative censoring (bottom); uninformative censoring, under which $G$ is constant, is omitted. Dashed line and shading: the floor of $0.05$ on $\hat G$. Each panel gives the site's censoring rate and the share of each arm ($W=1$, treated; $W=0$, control) below the floor.}
\label{fig:cens_positivity_05}
\end{figure}

\begin{figure}[htbp]
\centering
\includegraphics[width=\linewidth,height=0.825\textheight,keepaspectratio]{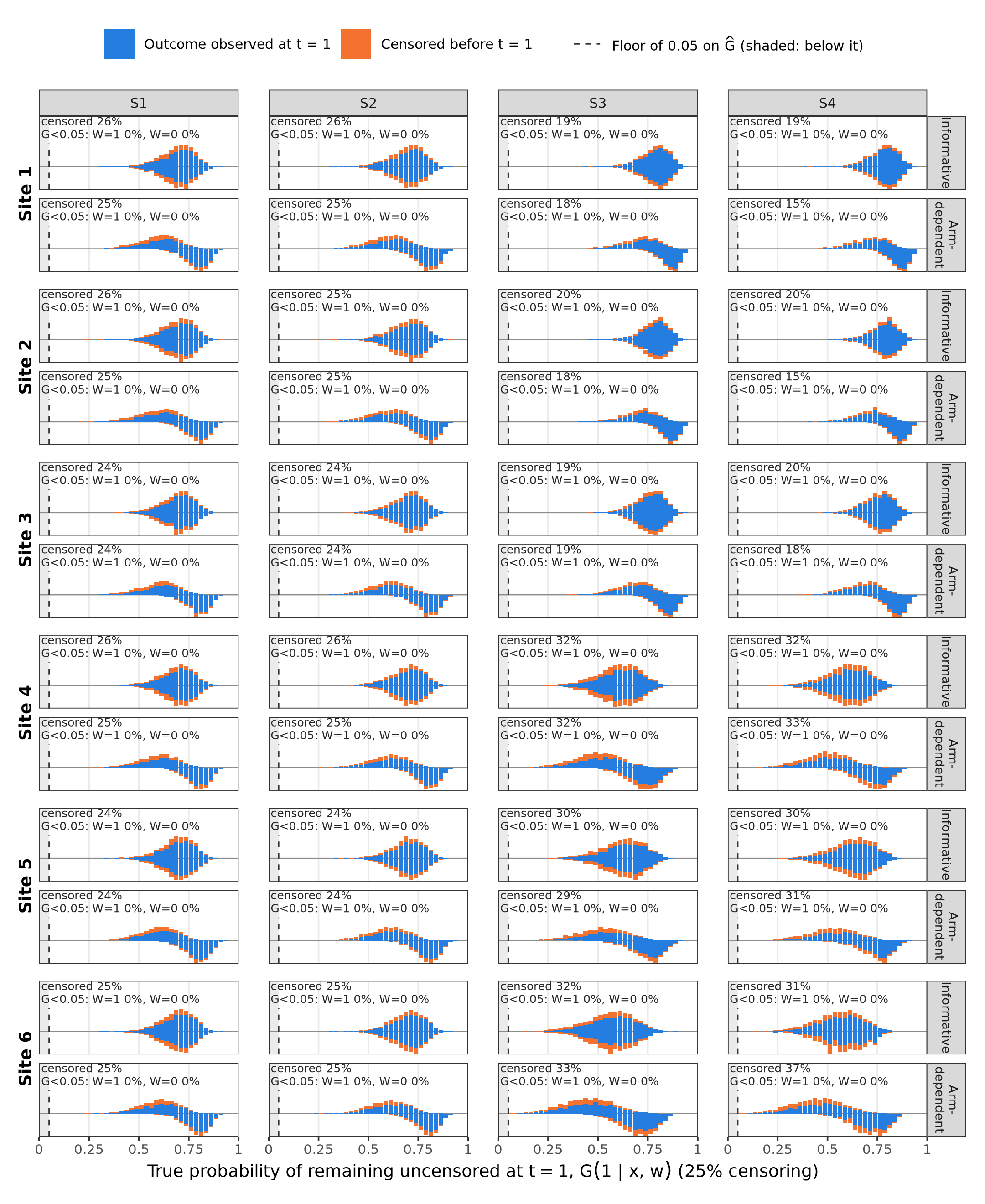}
\caption[Censoring positivity by site and scenario, $25\%$ censoring]{True probability of remaining uncensored to the horizon, $G(1\mid\mbx,w)$, in the simulation at $25\%$ censoring, by site and scenario, for $5{,}000$ patients per site: treated upward, control downward, split by whether the outcome at the horizon is observed. Each site has two rows: informative (top) and arm-dependent informative censoring (bottom); uninformative censoring, under which $G$ is constant, is omitted. Dashed line and shading: the floor of $0.05$ on $\hat G$. Each panel gives the site's censoring rate and the share of each arm ($W=1$, treated; $W=0$, control) below the floor.}
\label{fig:cens_positivity_25}
\end{figure}

\begin{figure}[htbp]
\centering
\includegraphics[width=\linewidth,height=0.825\textheight,keepaspectratio]{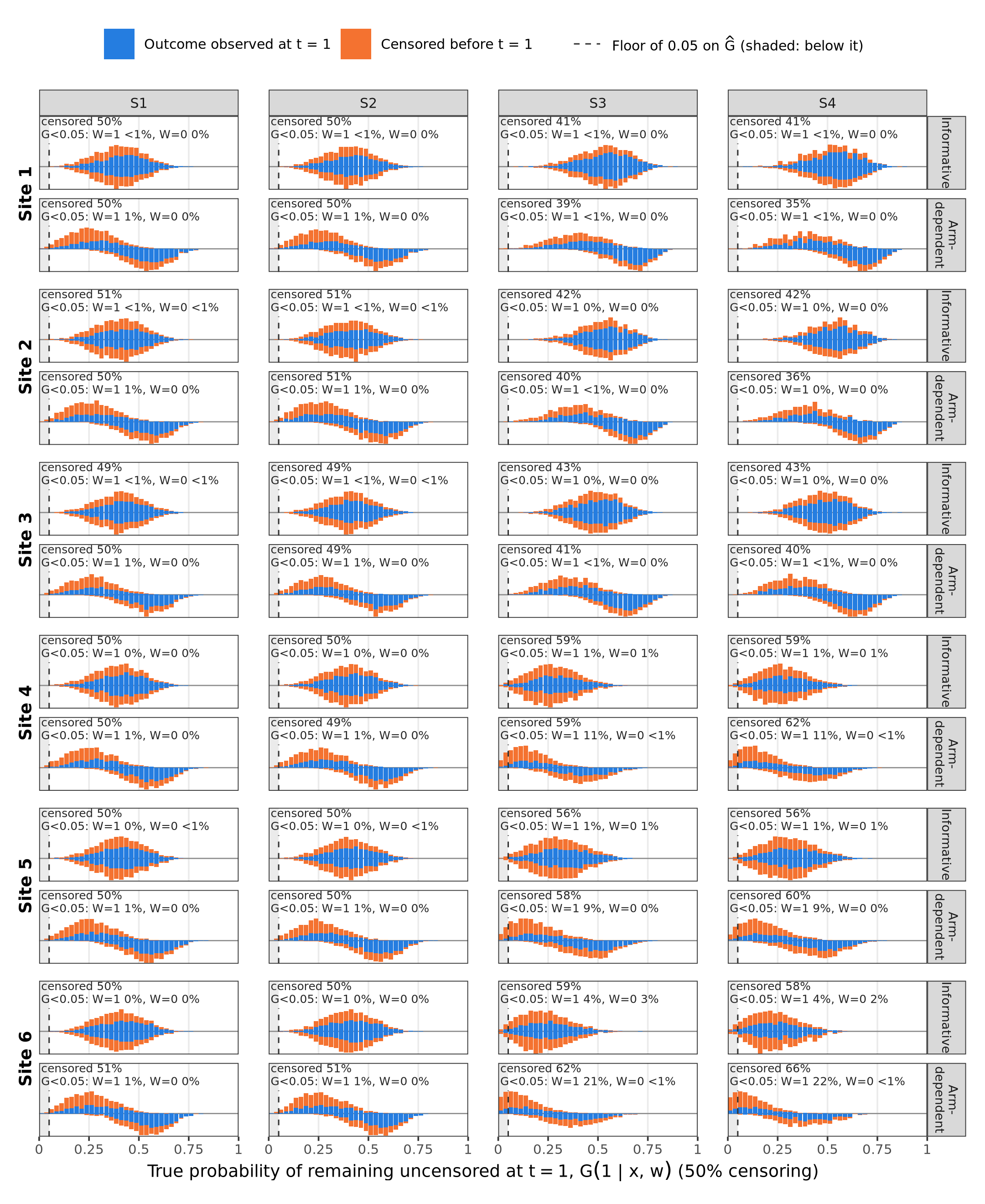}
\caption[Censoring positivity by site and scenario, $50\%$ censoring]{True probability of remaining uncensored to the horizon, $G(1\mid\mbx,w)$, in the simulation at $50\%$ censoring, by site and scenario, for $5{,}000$ patients per site: treated upward, control downward, split by whether the outcome at the horizon is observed. Each site has two rows: informative (top) and arm-dependent informative censoring (bottom); uninformative censoring, under which $G$ is constant, is omitted. Dashed line and shading: the floor of $0.05$ on $\hat G$. Each panel gives the site's censoring rate and the share of each arm ($W=1$, treated; $W=0$, control) below the floor.}
\label{fig:cens_positivity_50}
\end{figure}

This section gives the linear-nuisance censored-outcome results at the $5\%$ and $50\%$ target censoring rates (Figures~\ref{fig:sim_surv_main_05}, \ref{fig:sim_surv_main_50}), laid out as \autoref{fig:sim_surv_main} is at $25\%$, and treatment and censoring positivity by site at every rate (Figures~\ref{fig:trt_positivity}--\ref{fig:cens_positivity_50}). \autoref{tab:sim_fed_vs_cen} reports, for every simulation setting, each estimator's mean CATE RMSE and the length and coverage of its pointwise intervals over the Monte Carlo replications, each with its federated/centralized ratio, the numbers behind the ratios quoted in the Results.

\begin{sidewaystable}
\centering
\renewcommand{\arraystretch}{0.92}
\setlength{\defaultaddspace}{1.5pt}
\scriptsize
\caption[Federated versus centralized estimators in the simulations]{Federated versus centralized estimators in the simulations: whole-test-set CATE RMSE, and average length and coverage of pointwise 95\% sandwich confidence intervals, each with its federated/centralized ratio. Entries are means (Monte Carlo standard errors) over $500$ replications; standard errors of ratios are delta-method, paired by replication.}
\label{tab:sim_fed_vs_cen}
\setlength{\tabcolsep}{4.5pt}
\begin{tabular}{lccccccccc}
\toprule
 & \multicolumn{3}{c}{CATE RMSE} & \multicolumn{3}{c}{95\% interval length} & \multicolumn{3}{c}{95\% interval coverage} \\
\cmidrule(lr){2-4}\cmidrule(lr){5-7}\cmidrule(lr){8-10}
& Centralized & Federated & Ratio & Centralized & Federated & Ratio & Centralized & Federated & Ratio \\
\midrule
\multicolumn{10}{l}{\textit{Continuous outcome: FedR versus CenR}} \\
S1 & 0.138\,(0.001) & 0.152\,(0.001) & 1.101\,(0.005) & 0.486\,(0.001) & 0.517\,(0.001) & 1.062\,(0.001) & 0.946\,(0.002) & 0.939\,(0.002) & 0.992\,(0.001) \\
S2 & 0.213\,(0.002) & 0.229\,(0.002) & 1.074\,(0.004) & 0.713\,(0.001) & 0.746\,(0.002) & 1.045\,(0.001) & 0.941\,(0.002) & 0.934\,(0.002) & 0.993\,(0.001) \\
S3 & 0.142\,(0.001) & 0.165\,(0.001) & 1.160\,(0.007) & 0.510\,(0.001) & 0.565\,(0.001) & 1.106\,(0.002) & 0.950\,(0.002) & 0.940\,(0.002) & 0.989\,(0.002) \\
S4 & 0.287\,(0.003) & 0.321\,(0.003) & 1.119\,(0.007) & 0.948\,(0.003) & 1.027\,(0.004) & 1.083\,(0.002) & 0.941\,(0.002) & 0.930\,(0.002) & 0.988\,(0.001) \\
\addlinespace
\multicolumn{10}{l}{\textit{Censored outcome, 5\% censoring, uninformative: FedRSurv versus CenRSurv}} \\
S1 & 0.066\,($<$0.001) & 0.066\,($<$0.001) & 1.003\,(0.002) & 0.236\,($<$0.001) & 0.236\,($<$0.001) & 1.000\,($<$0.001) & 0.949\,(0.002) & 0.948\,(0.002) & 1.000\,($<$0.001) \\
S2 & 0.102\,(0.001) & 0.101\,(0.001) & 1.000\,(0.002) & 0.350\,($<$0.001) & 0.350\,(0.001) & 0.999\,($<$0.001) & 0.945\,(0.002) & 0.945\,(0.002) & 1.000\,($<$0.001) \\
S3 & 0.069\,($<$0.001) & 0.068\,($<$0.001) & 0.995\,(0.002) & 0.241\,($<$0.001) & 0.240\,($<$0.001) & 0.993\,($<$0.001) & 0.947\,(0.002) & 0.945\,(0.002) & 0.999\,(0.001) \\
S4 & 0.141\,(0.002) & 0.140\,(0.002) & 0.991\,(0.003) & 0.469\,(0.001) & 0.466\,(0.001) & 0.994\,(0.001) & 0.939\,(0.002) & 0.939\,(0.002) & 1.000\,(0.001) \\
\addlinespace
\multicolumn{10}{l}{\textit{Censored outcome, 5\% censoring, informative: FedRSurv versus CenRSurv}} \\
S1 & 0.066\,($<$0.001) & 0.066\,($<$0.001) & 1.001\,(0.002) & 0.236\,($<$0.001) & 0.235\,($<$0.001) & 0.998\,($<$0.001) & 0.949\,(0.002) & 0.949\,(0.002) & 0.999\,($<$0.001) \\
S2 & 0.102\,(0.001) & 0.101\,(0.001) & 0.997\,(0.002) & 0.350\,($<$0.001) & 0.349\,(0.001) & 0.997\,($<$0.001) & 0.946\,(0.002) & 0.945\,(0.002) & 1.000\,($<$0.001) \\
S3 & 0.069\,($<$0.001) & 0.068\,($<$0.001) & 0.994\,(0.002) & 0.242\,($<$0.001) & 0.240\,($<$0.001) & 0.990\,($<$0.001) & 0.946\,(0.002) & 0.944\,(0.002) & 0.999\,(0.001) \\
S4 & 0.142\,(0.002) & 0.141\,(0.002) & 0.990\,(0.003) & 0.470\,(0.001) & 0.466\,(0.001) & 0.992\,(0.001) & 0.938\,(0.002) & 0.938\,(0.002) & 1.000\,(0.001) \\
\addlinespace
\multicolumn{10}{l}{\textit{Censored outcome, 5\% censoring, arm-dependent informative: FedRSurv versus CenRSurv}} \\
S1 & 0.066\,($<$0.001) & 0.066\,($<$0.001) & 1.002\,(0.002) & 0.236\,($<$0.001) & 0.235\,($<$0.001) & 0.997\,($<$0.001) & 0.949\,(0.002) & 0.948\,(0.002) & 0.999\,($<$0.001) \\
S2 & 0.102\,(0.001) & 0.101\,(0.001) & 0.997\,(0.002) & 0.351\,($<$0.001) & 0.349\,(0.001) & 0.997\,($<$0.001) & 0.945\,(0.002) & 0.945\,(0.002) & 1.000\,($<$0.001) \\
S3 & 0.069\,($<$0.001) & 0.068\,($<$0.001) & 0.994\,(0.002) & 0.242\,($<$0.001) & 0.240\,($<$0.001) & 0.991\,($<$0.001) & 0.946\,(0.002) & 0.944\,(0.002) & 0.999\,(0.001) \\
S4 & 0.141\,(0.002) & 0.140\,(0.002) & 0.991\,(0.003) & 0.469\,(0.001) & 0.466\,(0.001) & 0.994\,(0.001) & 0.939\,(0.002) & 0.939\,(0.002) & 1.000\,(0.001) \\
\addlinespace
\multicolumn{10}{l}{\textit{Censored outcome, 25\% censoring, uninformative: FedRSurv versus CenRSurv}} \\
S1 & 0.072\,(0.001) & 0.073\,(0.001) & 1.022\,(0.002) & 0.257\,($<$0.001) & 0.262\,($<$0.001) & 1.017\,($<$0.001) & 0.948\,(0.002) & 0.948\,(0.002) & 1.000\,(0.001) \\
S2 & 0.112\,(0.001) & 0.114\,(0.001) & 1.020\,(0.003) & 0.382\,(0.001) & 0.388\,(0.001) & 1.017\,(0.001) & 0.944\,(0.002) & 0.943\,(0.002) & 1.000\,(0.001) \\
S3 & 0.075\,(0.001) & 0.076\,($<$0.001) & 1.012\,(0.002) & 0.264\,($<$0.001) & 0.267\,($<$0.001) & 1.010\,($<$0.001) & 0.946\,(0.002) & 0.946\,(0.002) & 1.000\,(0.001) \\
S4 & 0.155\,(0.002) & 0.157\,(0.002) & 1.013\,(0.004) & 0.512\,(0.001) & 0.517\,(0.001) & 1.010\,(0.001) & 0.937\,(0.002) & 0.937\,(0.002) & 0.999\,(0.001) \\
\addlinespace
\multicolumn{10}{l}{\textit{Censored outcome, 25\% censoring, informative: FedRSurv versus CenRSurv}} \\
S1 & 0.073\,(0.001) & 0.076\,(0.001) & 1.040\,(0.004) & 0.261\,($<$0.001) & 0.269\,(0.001) & 1.032\,(0.002) & 0.948\,(0.002) & 0.948\,(0.002) & 1.000\,(0.001) \\
S2 & 0.113\,(0.001) & 0.118\,(0.001) & 1.035\,(0.004) & 0.386\,(0.001) & 0.398\,(0.001) & 1.032\,(0.002) & 0.943\,(0.002) & 0.944\,(0.002) & 1.001\,(0.001) \\
S3 & 0.077\,(0.001) & 0.080\,(0.001) & 1.040\,(0.004) & 0.272\,($<$0.001) & 0.282\,(0.001) & 1.034\,(0.002) & 0.947\,(0.002) & 0.947\,(0.002) & 1.000\,(0.001) \\
S4 & 0.159\,(0.002) & 0.162\,(0.002) & 1.024\,(0.005) & 0.525\,(0.001) & 0.535\,(0.002) & 1.020\,(0.002) & 0.938\,(0.002) & 0.938\,(0.002) & 1.000\,(0.001) \\
\addlinespace
\multicolumn{10}{l}{\textit{Censored outcome, 25\% censoring, arm-dependent informative: FedRSurv versus CenRSurv}} \\
S1 & 0.074\,(0.001) & 0.077\,(0.001) & 1.042\,(0.004) & 0.263\,($<$0.001) & 0.272\,(0.001) & 1.033\,(0.002) & 0.949\,(0.002) & 0.949\,(0.002) & 1.000\,(0.001) \\
S2 & 0.115\,(0.001) & 0.119\,(0.001) & 1.036\,(0.004) & 0.389\,(0.001) & 0.401\,(0.001) & 1.031\,(0.002) & 0.943\,(0.002) & 0.943\,(0.002) & 1.001\,(0.001) \\
S3 & 0.078\,(0.001) & 0.081\,(0.001) & 1.037\,(0.004) & 0.274\,($<$0.001) & 0.283\,(0.001) & 1.033\,(0.002) & 0.944\,(0.002) & 0.945\,(0.002) & 1.001\,(0.001) \\
S4 & 0.159\,(0.002) & 0.161\,(0.002) & 1.016\,(0.004) & 0.524\,(0.001) & 0.531\,(0.001) & 1.013\,(0.001) & 0.937\,(0.002) & 0.936\,(0.002) & 0.999\,(0.001) \\
\addlinespace
\multicolumn{10}{l}{\textit{Censored outcome, 50\% censoring, uninformative: FedRSurv versus CenRSurv}} \\
S1 & 0.085\,(0.001) & 0.090\,(0.001) & 1.056\,(0.003) & 0.304\,($<$0.001) & 0.318\,($<$0.001) & 1.047\,(0.001) & 0.950\,(0.002) & 0.949\,(0.002) & 0.999\,(0.001) \\
S2 & 0.132\,(0.001) & 0.140\,(0.001) & 1.058\,(0.005) & 0.450\,(0.001) & 0.473\,(0.001) & 1.052\,(0.002) & 0.944\,(0.002) & 0.944\,(0.002) & 1.001\,(0.001) \\
S3 & 0.088\,(0.001) & 0.093\,(0.001) & 1.048\,(0.003) & 0.314\,($<$0.001) & 0.328\,(0.001) & 1.044\,(0.001) & 0.946\,(0.002) & 0.947\,(0.002) & 1.001\,(0.001) \\
S4 & 0.181\,(0.002) & 0.198\,(0.002) & 1.093\,(0.008) & 0.606\,(0.002) & 0.652\,(0.003) & 1.077\,(0.003) & 0.941\,(0.002) & 0.940\,(0.002) & 0.999\,(0.001) \\
\addlinespace
\multicolumn{10}{l}{\textit{Censored outcome, 50\% censoring, informative: FedRSurv versus CenRSurv}} \\
S1 & 0.091\,(0.001) & 0.101\,(0.001) & 1.103\,(0.006) & 0.322\,(0.001) & 0.350\,(0.001) & 1.089\,(0.003) & 0.949\,(0.002) & 0.950\,(0.002) & 1.001\,(0.001) \\
S2 & 0.141\,(0.001) & 0.155\,(0.002) & 1.100\,(0.009) & 0.474\,(0.001) & 0.517\,(0.003) & 1.089\,(0.005) & 0.942\,(0.002) & 0.944\,(0.002) & 1.002\,(0.001) \\
S3 & 0.103\,(0.001) & 0.114\,(0.001) & 1.110\,(0.007) & 0.359\,(0.001) & 0.392\,(0.002) & 1.091\,(0.004) & 0.947\,(0.002) & 0.946\,(0.002) & 0.999\,(0.001) \\
S4 & 0.205\,(0.003) & 0.235\,(0.004) & 1.145\,(0.016) & 0.678\,(0.003) & 0.760\,(0.007) & 1.120\,(0.009) & 0.943\,(0.002) & 0.945\,(0.002) & 1.003\,(0.001) \\
\addlinespace
\multicolumn{10}{l}{\textit{Censored outcome, 50\% censoring, arm-dependent informative: FedRSurv versus CenRSurv}} \\
S1 & 0.098\,(0.001) & 0.108\,(0.001) & 1.100\,(0.006) & 0.340\,(0.001) & 0.370\,(0.001) & 1.090\,(0.003) & 0.943\,(0.002) & 0.943\,(0.002) & 1.001\,(0.001) \\
S2 & 0.147\,(0.001) & 0.161\,(0.002) & 1.096\,(0.007) & 0.497\,(0.002) & 0.539\,(0.003) & 1.086\,(0.004) & 0.940\,(0.002) & 0.942\,(0.002) & 1.001\,(0.001) \\
S3 & 0.107\,(0.001) & 0.115\,(0.001) & 1.077\,(0.006) & 0.369\,(0.001) & 0.398\,(0.002) & 1.078\,(0.003) & 0.941\,(0.002) & 0.942\,(0.002) & 1.002\,(0.001) \\
S4 & 0.206\,(0.003) & 0.232\,(0.003) & 1.128\,(0.011) & 0.683\,(0.003) & 0.754\,(0.005) & 1.105\,(0.006) & 0.940\,(0.002) & 0.941\,(0.002) & 1.001\,(0.001) \\
\bottomrule
\end{tabular}
\end{sidewaystable}

\paragraph{Censoring rate.} Figures~\ref{fig:sim_surv_main_05} and~\ref{fig:sim_surv_main_50} repeat \autoref{fig:sim_surv_main} at target censoring rates of $5\%$ and $50\%$. At $5\%$ local and pooled nuisances are interchangeable: CenRSurv's RMSE ranges from $0.066$ (S1) to $0.142$ (S4), the FedRSurv/CenRSurv RMSE ratio is $0.99$--$1.00$ under both mechanisms (\autoref{tab:sim_fed_vs_cen}) and $0.98$--$1.00$ in every decile, and the two estimators' intervals have the same length to within $1\%$. At $50\%$, CenRSurv's RMSE ranges from $0.091$ (S1) to $0.205$ (S4) and FedRSurv's is $1.08$--$1.14$ times it, as each site's event and censoring models rest on fewer events; this is the small-site limitation noted in the Discussion (Section~\ref{sec:discussion}). As at $25\%$, the ratio does not widen toward the extreme deciles, varying by at most $0.04$ across deciles within a scenario, and FedRSurv's intervals are $8\%$--$12\%$ wider. Decile-averaged pointwise coverage stays within $0.94$--$0.95$ for both estimators at both rates, and no decile falls below $0.931$.

\paragraph{Positivity by site.} Figures~\ref{fig:trt_positivity}--\ref{fig:cens_positivity_50} show both positivity conditions at every site, in every scenario and at every target rate, computed from the data-generating mechanism for $5{,}000$ patients per site. Treatment assignment does not involve censoring, so a single figure (\autoref{fig:trt_positivity}) serves every rate. Under good overlap (S1, S3) every true propensity score lies within $[0.13, 0.88]$. Under poor overlap without covariate shift (S2), $5\%$--$6\%$ of each site's patients have $e(\mbx)<0.05$ and as many have $e(\mbx)>0.95$. With covariate shift (S4) the problem concentrates at the outer sites: $37\%$ and $42\%$ of patients at sites 1 and 2 have $e(\mbx)<0.05$, and only $20\%$ and $19\%$ are treated, while at site 6, $53\%$ have $e(\mbx)>0.95$ and $88\%$ are treated. These are true scores; the estimators truncate the estimated score to $[0.01, 0.99]$. Censoring positivity holds in practice at the two lower rates: among these patients, the smallest $G(1\mid\mbx,w)$ is $0.65$ at $5\%$ (\autoref{fig:cens_positivity_05}) and $0.07$ at $25\%$ (\autoref{fig:cens_positivity_25}), so no patient falls below the floor of $0.05$. At $50\%$ (\autoref{fig:cens_positivity_50}), informative censoring puts at most $4\%$ of either arm below the floor at any site, all of it at sites 4--6 in S3 and S4. Arm-dependent censoring puts about $1\%$ of the treated arm below the floor at every site in S1 and S2, and $9\%$--$22\%$ of the treated arm at sites 4--6 in S3 and S4; the control arm stays at or below $0.2\%$ throughout. The two conditions are therefore weakest at different sites: in S4, treatment positivity is weakest at sites 1, 2 and 6, and censoring positivity at sites 4--6, where most patients are treated. Because censoring positivity can fail at some sites and hold at others, we recommend reporting the realised censoring rate by treatment arm, the effective sample size in the minority arm after censoring, and the distribution of $\hat G(s_L\mid\mbx,w)$ by arm, as in \autoref{fig:cens_positivity_50}---which each site can compute and share as a histogram without patient-level data---alongside any AIPCW-based estimate when censoring is heavy and plausibly informative.

\clearpage
\section{Additional details about the real-world studies}\label{app:rw}

This appendix gives the implementation details of the real-world studies summarized in Section~\ref{sec:ehr} (\autoref{app:rw-design}) and treatment and censoring positivity by site and the handling of censored patients (\autoref{app:rw-results}).

\subsection{Real-world studies: implementation details}\label{app:rw-design}

\paragraph{Covariates.} Covariates were extracted with the LEGEND study packages, which use the standard OHDSI covariate definitions, and were not curated by hand.  Binary covariates indicate demographic categories (sex, race, ethnicity, 5-year age group, index year and index month) and the presence of drug exposures (at the ingredient and ATC-class levels), conditions (at several levels of the SNOMED hierarchy), measurements, measurement results relative to the normal range, observations and procedures. Each clinical covariate is recorded over two windows ending on the day of treatment initiation and the preceding $365$ days and the preceding $30$ days. The continuous covariates are age and four comorbidity indices: the Charlson index (Romano adaptation), CHADS$_2$, CHA$_2$DS$_2$-VASc and the Diabetes Comorbidity Severity Index. A covariate not recorded for a patient is set to $0$. Sites with fewer than $300$ patients were excluded. We kept all continuous covariates and every binary covariate recorded for at least $5\%$ of the patients in the pooled cohort. In the hypertension cohort, $1{,}609$ of the $61{,}592$ binary covariates recorded for at least one patient met this threshold: $1{,}045$ drug, $360$ measurement, $144$ condition, $32$ demographic, $25$ observation and $3$ procedure covariates. All of these covariates enter the nuisance models.

\paragraph{CATE basis.} Conditions recorded in the preceding $365$ days are mapped from their most specific SNOMED concepts to ICD-10-CM codes, through the nearest mapped ancestor when no direct mapping exists, and truncated to three-character categories. Categories recorded for at least $5\%$ of patients enter individually; the remaining categories are pooled into one indicator per WHO ICD-10 block and then per ICD-10-CM chapter, each kept if recorded for at least $5\%$. Sex, race, ethnicity and recorded smoking and alcohol use (the finding and each recorded answer) enter as indicators, at the same 5\% threshold. The five continuous covariates and their squares also enter the basis. Drug exposures, procedures and the other observations enter the nuisance models only. The basis has $p=78$ terms: $54$ for conditions and $24$ for the other covariates and the intercept.

\paragraph{Model fitting.} Both FedRSurv and CenRSurv were fitted with nested cross-fitting using $Q=5$ outer and $L=5$ inner folds. The censoring survival function $\hat G$ is floored at $0.05$, as in the simulations. The same basis columns are used at every site, so all $A^{(k)}$ have the same dimension and can be summed. The Stage~3 ridge is $\gamma=10^{-6}\cdot\mathrm{mean}(\mathrm{diag}\,A_{\mathrm{fed}})$, as in the censored-outcome simulation. The penalty shrinks the estimates very little: the effective number of parameters, $\mathrm{tr}\{A_{\mathrm{fed}}(A_{\mathrm{fed}}+\gamma I)^{-1}\}$, is $76$ of $78$ in both studies.

\paragraph{Average treatment effect estimation.} The ATE reported in Section~\ref{sec:rw-results} is the estimated CATE averaged over the $N$ patients of a study, $\widehat{\mathrm{ATE}}=N^{-1}\sum_{k=1}^{K}\sum_{i=1}^{n_k}\mbphi(\mbX_i^{(k)})^\top\hat\mbbeta_{\mathrm{fed}}=\bar\mbphi^\top\hat\mbbeta_{\mathrm{fed}}$ with $\bar\mbphi=N^{-1}\sum_{k=1}^{K}\sum_{i=1}^{n_k}\mbphi(\mbX_i^{(k)})$, and its 95\% CI is $\widehat{\mathrm{ATE}}\pm z_{0.975}\,\widehat{\mathrm{SE}}$ with the influence-function standard error
\[
\widehat{\mathrm{SE}}=\Big[N^{-2}\sum_{k=1}^{K}\sum_{i=1}^{n_k}\big\{\bar\mbphi^\top A_{\mathrm{fed}}^{-1}\mbpsi_i^{(k)}(\hat\mbbeta_{\mathrm{fed}})+\mbphi(\mbX_i^{(k)})^\top\hat\mbbeta_{\mathrm{fed}}-\widehat{\mathrm{ATE}}\big\}^2\Big]^{1/2}.
\]

CenRSurv's interval is computed in the same way from the pooled fit. These ATE estimates require additional patient-level information unavailable to the coordinating center in a real federated study. They are therefore reported solely for method-evaluation purposes.

\paragraph{Ranking of effect heterogeneity drivers.} Age and the Charlson index were chosen in advance for the top two rows of \autoref{fig:drivers}; the binary covariates in the bottom three rows were ranked by how much the estimated CATE differs between patients who carry them and those who do not. For each binary covariate $X_j$ with at least $200$ patients in each group, we computed the contrast: the mean of $\hat\tau(\mbX_i)$ over patients with $X_j=1$ minus its mean over patients with $X_j=0$, and ranked the covariates by $|\hat\delta_j|$. The ranking used the CenRSurv estimates, and the same covariates are shown for FedRSurv. Note that the ranking and the subgroup distributions in \autoref{fig:drivers} require the estimated CATE of individual patients, which the coordinating center does not have; obtaining them in a real federated study would require additional summaries from each site and additional rounds of communication. They are therefore reported solely for method-evaluation purposes.

\subsection{Real-world studies: additional results}\label{app:rw-results}

\begin{figure}[htbp]
\centering
\includegraphics[width=\linewidth]{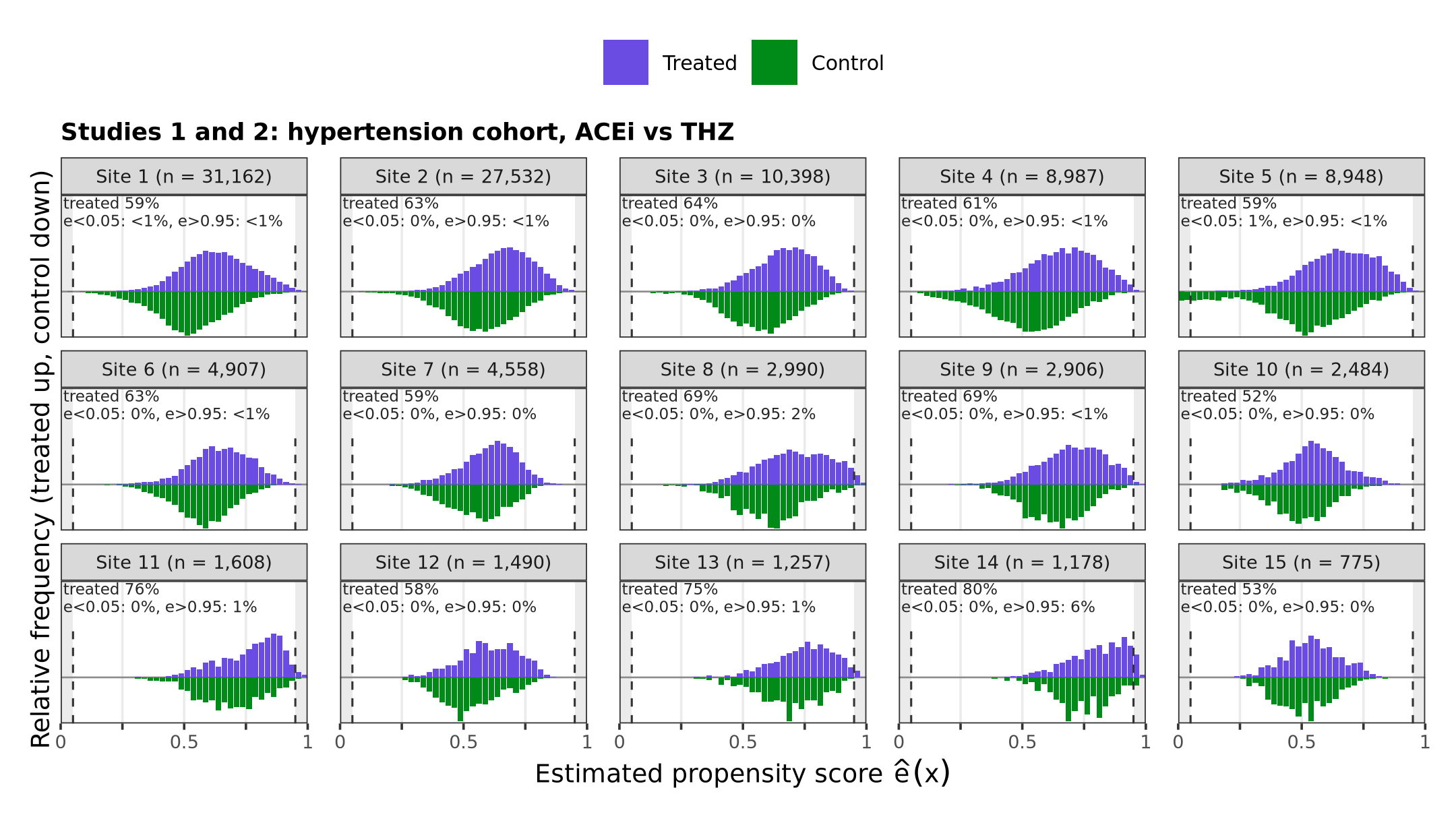}
\caption[Treatment positivity by site in the real-world studies]{Estimated propensity score $\hat e(\mbx)$ by site in the real-world studies (FedRSurv's local, cross-fitted estimates): treated patients (ACEi) upward, control (THZ) downward. Dashed lines and shading mark $\hat e(\mbx)<0.05$ and $\hat e(\mbx)>0.95$; each panel gives the share treated and the shares beyond each line. Studies~1 and~2 share a cohort and are shown once.}
\label{fig:trt_positivity_ehr}
\end{figure}

\begin{figure}[htbp]
\centering
\includegraphics[width=\linewidth,height=0.845\textheight,keepaspectratio]{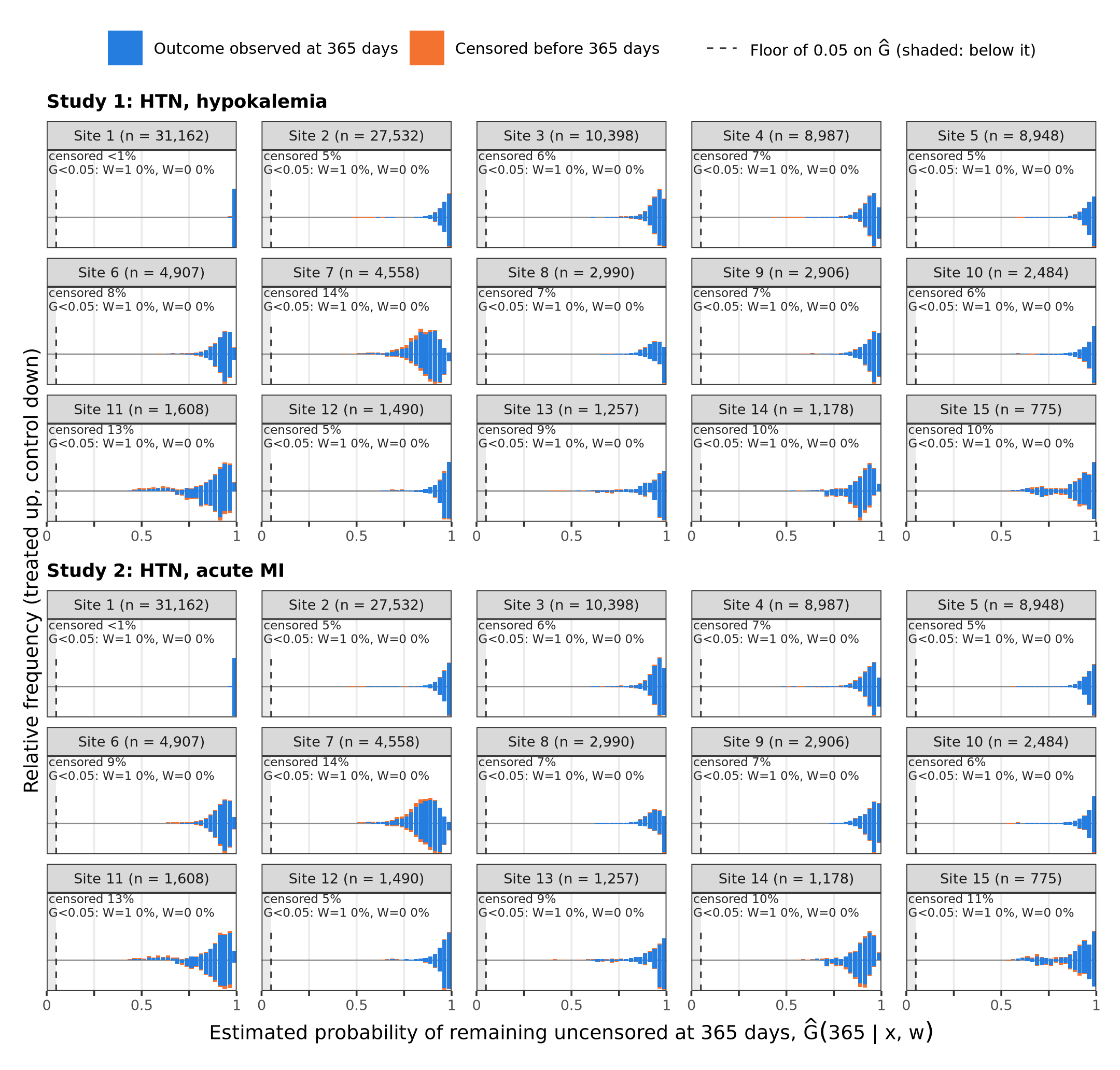}
\caption[Censoring positivity by site in the real-world studies]{Estimated probability of remaining uncensored to the 365-day horizon, $\hat G(365\mid\mbx,w)$, by site in the real-world studies (FedRSurv's local, cross-fitted estimates): treated upward, control downward, split by whether the outcome at the horizon is observed. Dashed line and shading: the floor of $0.05$ on $\hat G$. Each panel gives the share of the site's patients censored before the horizon and the share of each arm ($W=1$, treated; $W=0$, control) below the floor.}
\label{fig:cens_positivity_ehr}
\end{figure}

\paragraph{Positivity by site.} Figures~\ref{fig:trt_positivity_ehr} and~\ref{fig:cens_positivity_ehr} show treatment and censoring positivity at every site of the two studies, laid out as Figures~\ref{fig:trt_positivity} and~\ref{fig:cens_positivity_05} are for the simulation, using FedRSurv's local, cross-fitted estimates $\hat e(\mbx)$ and $\hat G(365\mid\mbx,w)$. Treatment overlap is good at every site. In the hypertension cohort the share initiating ACEi ranges from $52\%$ to $80\%$ across sites; at most $1.2\%$ of a site's patients have $\hat e(\mbx)<0.05$, and at most $5.6\%$ have $\hat e(\mbx)>0.95$, the latter at the site with the largest share treated. Censoring positivity holds with a wide margin: $0.5\%$ to $13.7\%$ of a site's patients are censored before the horizon, the smallest $\hat G(365\mid\mbx,w)$ at any site is $0.28$, and no patient approaches the floor of $0.05$.

\paragraph{Censored patients.} Study~1, with $4.9\%$ of patients censored before the horizon, shows how FedRSurv uses patients whose status at the horizon is unknown. The augmentation term behaves as theory requires---its mean is $-2.4\times10^{-4}$ against a standard deviation of $0.0065$ (centralized), consistent with the martingale property---and it is non-zero for $99.1\%$ of patients. Of the $5{,}401$ patients censored before the horizon, $4{,}969$ receive a non-zero pseudo-outcome ($4{,}944$ under FedRSurv), which carries an estimate of their remaining risk at the time they were censored into $A^{(k)}$ and $\mbB^{(k)}$. A binary analysis would instead discard these patients, over-representing those observed long enough to experience an event.

\section*{Supplementary references}
{\small\setlength{\parindent}{0pt}\setlength{\parskip}{3pt}
\newcommand{\suppitem}[2]{\hangindent=2.2em\hangafter=1\makebox[2.2em][l]{\hypertarget{suppref#1}{A#1.}}#2\par}
\suppitem{1}{Chernozhukov V, Chetverikov D, Demirer M, et~al. Double/debiased machine learning for treatment and structural parameters. \emph{Econom J} 2018;21:C1--C68.}
\suppitem{2}{Nie X, Wager S. Quasi-oracle estimation of heterogeneous treatment effects. \emph{Biometrika} 2021;108:299--319.}
\suppitem{3}{Sandqvist OL. A doubly robust learner for regression and inference with right-censored outcomes. \emph{Scand J Stat} 2026;53:1176--88.}
}

\end{document}